\documentclass[twocolumn,twocolappendix,nofootinbib,iop]{openjournal}

\pdfoutput=1
\usepackage{amsmath,amssymb}
\usepackage[T1]{fontenc}
\usepackage{apjfonts}
\usepackage[utf8]{inputenc}
\usepackage[colorlinks,allcolors=blue]{hyperref}
\usepackage{natbib}

\usepackage{multirow}
\usepackage{graphicx}
\usepackage{amsfonts}
\usepackage{amsmath,amssymb}
\usepackage{slashed}
\usepackage{url}
\usepackage{comment}
\usepackage{enumitem}
\usepackage{color}
\usepackage{cancel}
\usepackage{dsfont}
\usepackage{xcolor}
\usepackage{tikz}
\usetikzlibrary{arrows.meta,calc,positioning}

\begin{document}

\journalinfo{The Open Journal of Astrophysics}
\submitted{Version \today}

\title{\large Synthetic Gaia DR4 Catalogs from Hydrodynamical Simulations}

\author{
  {\large The ClearPotential Collaboration:}\\[0.8ex]
  Matthew~R.~Buckley$^{1}$,
  Sam~Cheng-Tse~Huang$^{1}$,
  Hancheng~Li$^{1}$,
  Sofia~Palacios~Schweitzer$^{1}$,
  Yujin~Park$^{1}$,
  Rafael~W.~Porto$^{1}$,
  Garima~Prabhakar$^{1}$,
  Eric~Putney$^{1}$,
  David~Shih$^{1}$
  \\[1.5ex] {\normalfont\itshape With} \\[1.5ex]
  Alyson~Brooks$^{2}$,
  Sung~Hak~Lim$^{3}$,
  Claire~Riggs$^{2}$
}

\affiliation{%
  \rule{0pt}{3.2ex}
  $^{1}$NHETC, Department of Physics and Astronomy, Rutgers University, Piscataway, NJ 08854, USA\\
  $^{2}$Department of Physics and Astronomy, Rutgers University, Piscataway, NJ 08854, USA\\
  $^{3}$Particle Theory and Cosmology Group, Center for Theoretical Physics of the Universe,
Institute for Basic Science (IBS), Yuseong-gu, Daejeon 34126, Republic of Korea\\
}


\begin{abstract}
We present a complete pipeline for turning cosmological $N$-body simulations of Milky Way-like galaxies into realistic {\it Gaia} DR4 mock catalogs. Our pipeline consists of two main components: 
\textsc{GalaxyFlow2.0}, which uses conditional flow matching (CFM) to learn the joint distribution of stellar phase space, age and metallicity starting from star particles of the cosmological simulation; and \textsc{StarBrush}, which generates a self-consistent mass and evolutionary history for each star, adding dust extinction from a smoothed map of Milky Way dust, and finally smearing each observable by the expected errors of  {\em Gaia} DR4. By upsampling star particles with  \textsc{GalaxyFlow2.0}, and then painting on stellar features observed by {\it Gaia} with \textsc{StarBrush}, we create a population of synthetic stars that faithfully reproduce the kinematics, ages, and metallicities of the star particles in cosmological simulations. We demonstrate this pipeline on two simulated galaxies, $N$-Body Shop's \texttt{h277} and FIRE-2's \texttt{m12i}. The resulting {\it Gaia} mock catalogs will be made publicly available, as well as the pipeline, which can be applied to other simulations and telescope parameters.

\end{abstract}

\maketitle

\section{Introduction} \label{sec:introduction}

The {\em Gaia}  Space Telescope was launched in December 2013, and took observations from July 2014 until January 2025.
It has observed billions of stars in our Milky Way galaxy, measuring their positions, motions, and photometric properties. The previous data releases from the \citet{2016A&A...595A...2G,2018A&A...616A...1G,2021A&A...649A...1G,2023A&A...674A...1G} have greatly improved our understanding of Galactic dynamics (see, e.g.,~\citet{2019ApJ...874....3N,2020A&A...636A..75O,2021A&A...649A...9G,2022MNRAS.514..689B,2023A&A...674A..37G,2024MNRAS.533.3395Z,2024MNRAS.528..693O,2025ApJ...987...81F,2025JCAP...01..021L}) and led to the discovery of new structures within the Milky Way (for example, \citet{2018Natur.561..360A,2018MNRAS.478..611B,2018A&A...616A..11G,2018Natur.563...85H,2018ApJ...863..113H,2018MNRAS.477.4063M,2018MNRAS.478.3862M,2021ApJ...914..123I,2024MNRAS.529.4745S,2023A&A...674A..38G,2025ApJ...995...15C,2025arXiv250908064H,2025NewAR.10001713B,2026ApJS..283...60C}). 

Very recently, {\em Gaia}'s fourth data release (DR4)  \citep{gaiacollaboration2026gaiadatarelease4} was made public and includes data from the first 5.5 years of operations. As in previous data releases, DR4 includes the angular position, parallax $\varpi$, proper motion $(\mu_{\alpha*},\mu_\delta)$, and mean magnitudes $G$, $G_{BP}$ and $G_{RP}$ for every source with observed magnitude $G \leq 21$.
For bright sources $G_{\rm RVS}\leq 16$ with effective temperatures corresponding to $G_{BP}-G_{RP} \gtrsim 0.5$, the spectrometer of {\em Gaia} is capable of measuring an RVS line-of-sight velocity \citep{Gaia:2016zol,2023A&A...674A...5K}. 
With its improved measurements and more refined error model, {\it Gaia} DR4 will doubtless continue to reveal new aspects of our Galaxy's dynamics.

To realize the full astrophysical potential of the {\em Gaia} datasets, it is essential to have equally rich and sophisticated simulations, where new data analysis techniques (especially those employing modern machine learning) can be developed and benchmarked and sources of systematic uncertainties quantified and understood. Despite the self-evident need for  {\it Gaia} mock catalogs, this area is surprisingly underdeveloped. Given {\em Gaia}'s unique ability to measure both position and velocity of our stellar neighbors, a realistic {\it Gaia} mock catalog must likewise contain realistic and self-consistent distributions of position/velocity phase space. Currently there are only a small handful of {\it Gaia} mock catalogs, employing two general approaches to the problem of sampling stellar phase space. 

In the first approach, synthetic stars are sampled from analytic models of the Milky Way. As an example, using the \texttt{Galaxia} code \citep{2011ApJ...730....3S,2018PASP..130g4101R} sampled stars from the Besan\c{c}on model \citep{2003A&A...409..523R} for a mock catalog for {\it Gaia} DR2. These models can be fine-tuned to match our knowledge of the Milky Way itself; however, the underlying distributions are completely smooth and are not the end result of the evolution (both in and out of equilibrium) of populations of stars moving in a dynamic potential. 

The second approach starts with a cosmological $N$-body hydrodynamical simulation of a Milky Way-like spiral galaxy and up-samples the simulation-level ``star particles'' (each with a mass of $10^{3}$--$10^{4}\,M_\odot$) to create a smooth population of individual synthetic stars with positions, velocities, and stellar properties inherited from the dynamically self-consistent simulation. Examples of this approach to upsampling are \citet{2011ApJ...730....3S,2015MNRAS.446.2274L}, \textsc{Aurigaia} \citep{2018MNRAS.481.1726G} (using Auriga \citep{2017MNRAS.467..179G} simulations), and \textsc{Ananke} \citep{sandersonSyntheticGaiaSurveys2020a,nguyenSyntheticGaiaDR32023} (using FIRE-2 \citep{2016ApJ...827L..23W,2018MNRAS.480..800H}).

Both approaches to realistic {\em Gaia} simulations have drawbacks. The analytic models are not self-consistent between the stellar populations and the underlying potential, meaning that the phase space distribution of stars is not even an approximate solution of the Collisionless Boltzmann Equation. Meanwhile, the simulation-based approaches are dynamically consistent, but the adaptive kernel smoothing used to upsample the stars from the star particles results in artifacts in the dataset which can be detected by modern machine learning classifiers \citep{2024MNRAS.533..143L}.

In \citet{2024MNRAS.533..143L}, a subset of the authors of this work proposed the \textsc{GalaxyFlow} algorithm, a new approach for generating self-consistent realistic synthetic {\em Gaia} mock datasets from $N$-body simulations using normalizing flows \citep{2015arXiv150505770J,Kobyzev:2019ydm,papamakarios2021normalizing}, powerful machine learning algorithms that can both learn the underlying phase space from data and generate new samples drawn from that distribution. That previous work demonstrated the ability of flows to generate synthetic stars based on flows trained on $N$-body simulations which lack the clustering artifacts present in other approaches, as measured by state-of-the-art classifier algorithms. However, that initial proof-of-concept work focused on stellar phase space only and did not include stellar properties such as age, metallicity, stellar mass, and temperature, and so was not a complete method to generate a mock {\em Gaia} dataset.

In this work, we bring the \textsc{GalaxyFlow} concept to fruition and present a complete algorithm to generate full mock {\em Gaia} DR4 catalogs starting from star particles of $N$-body hydrodynamical simulations. Our algorithm consists of two main steps: 
\begin{enumerate}
\item First, we use a significantly upgraded \textsc{GalaxyFlow2.0} that employs more cutting edge generative modeling techniques -- conditional flow matching (CFM) \citep{2022arXiv221002747L,2022arXiv220903003L,2022arXiv220915571A,2023arXiv230200482T} -- to directly learn the joint distribution of stellar phase space (three spatial components, three velocity components) and stellar features (age and two metallicities $[{\rm M/H}]$, $[{\rm Fe/H}]$) from the star particles of a hydrodynamical galaxy simulation. 

\item After selecting a mock Solar location for observations, we generate new stars from the joint distribution. We then paint on realistic stellar properties (mass, temperature, magnitudes in different passbands) using the initial mass function and isochrones, rejecting stars whose sampled mass would result in lifetimes shorter than the sampled age. Finally, we add realistic dust extinction (using dust maps derived from the Milky Way, rather than the simulations themselves), and expected DR4 measurement errors. While these steps are all standard in the astrophysical community and are heavily adapted in particular from \textsc{Ananke} and \textsc{Galaxia}, here we organize them into a modular, standalone package that takes stars as inputs in phase space and age and metallicity and outputs stars with full, realistic {\it Gaia} DR4 photometry. We release this package publicly and call it \textsc{StarBrush}.

\end{enumerate}

Our work contains one more innovation, motivated by computational efficiency. A full Milky Way-like galaxy would require generating $\sim 10^{11}$ stars, which would technically be possible with our conditional flow matching model. However, in this work our main interest is in generating mock catalogs for {\it Gaia} DR4, and most such stars would be too faint to be seen by {\em Gaia} at the assumed observation position, as they would be outside the telescope's apparent magnitude range of $3 \leq G_{\rm obs} \leq 21$. Here we improve the computational efficiency of \textsc{GalaxyFlow2.0} by more than an order of magnitude by including an (optional) machine learning step that estimates the probability (in the latent space of the CFM model) that a generated star will be visible to {\em Gaia} and rejecting distant and dim stars before the expensive step of the generative model is incurred.

\begin{figure*}[tp]
    \centering
    \includegraphics{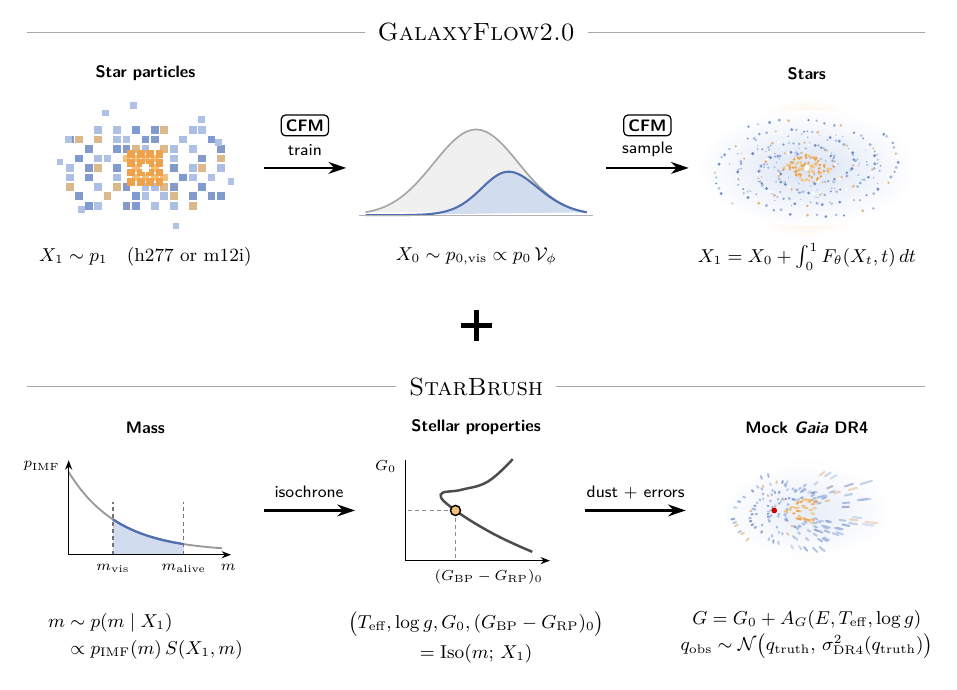}
    \caption{Schematic pipeline of our upsampling procedure. Top: \textsc{GalaxyFlow2.0}, a conditional flow matching model trained on the simulation's star particles. Stars are generated by integrating the flow from a latent Gaussian reweighted by a learned visibility function. Bottom: \textsc{StarBrush} samples initial star masses from the IMF between the visibility limit $m_\text{vis}$ and the lifetime limit $m_\text{alive}$, reads the stellar properties off the isochrone, applies dust extinction and adds measurement errors. Together, both methods produce a mock {\em Gaia} DR4 catalog. }
    \label{fig:pipeline}
\end{figure*}

Our full pipeline for generating {\it Gaia} mock catalogs is shown in Fig.~\ref{fig:pipeline}.

We demonstrate the \textsc{GalaxyFlow2.0} and \textsc{StarBrush} pipeline on two state-of-the-art hydrosims: \texttt{h277}, generated by the $N$-Body Shop \citep{2012ApJ...761...71Z,2012ApJ...758L..23L}; and \texttt{m12i} simulated by the Feedback in Realistic Environments (FIRE) Collaboration \citep{2016ApJ...827L..23W,2018MNRAS.480..800H}. Our synthetic {\em Gaia} datasets, each consisting of between 2.6 and 4.8 billion stars, respectively, will be publicly available, as will the entire code pipeline of our method for anyone to use to upsample any set of simulated star particles.

The outline of our paper is as follows. In Section~\ref{sec:simulations} we describe the $N$-Body and FIRE simulations that provide the Milky Way-like galaxies that are the basis of our catalogs. The \textsc{GalaxyFlow} algorithm and training is discussed in Section~\ref{sec:flowmatching}, and the upsampling in Section~\ref{sec:upsampling}. Section~\ref{sec:realism} describes the \textsc{StarBrush} algorithm, starting with the isochrone sampling (Section~\ref{sec:evolution}), the addition of dust (Section~\ref{sec:dust}), the {\em Gaia} DR4 observables and measurement-error model (Section~\ref{sec:errors}), and the composition of the final datasets. We present results in Sec.~\ref{sec:results}. The simulations and code are publicly available, details and format are discussed in Sec.~\ref{sec:availability}.

\section{Hydrodynamical {\em N}-Body Simulations} \label{sec:simulations}

\begin{figure*}[tp]
\centering
    \includegraphics[width=0.46\textwidth]{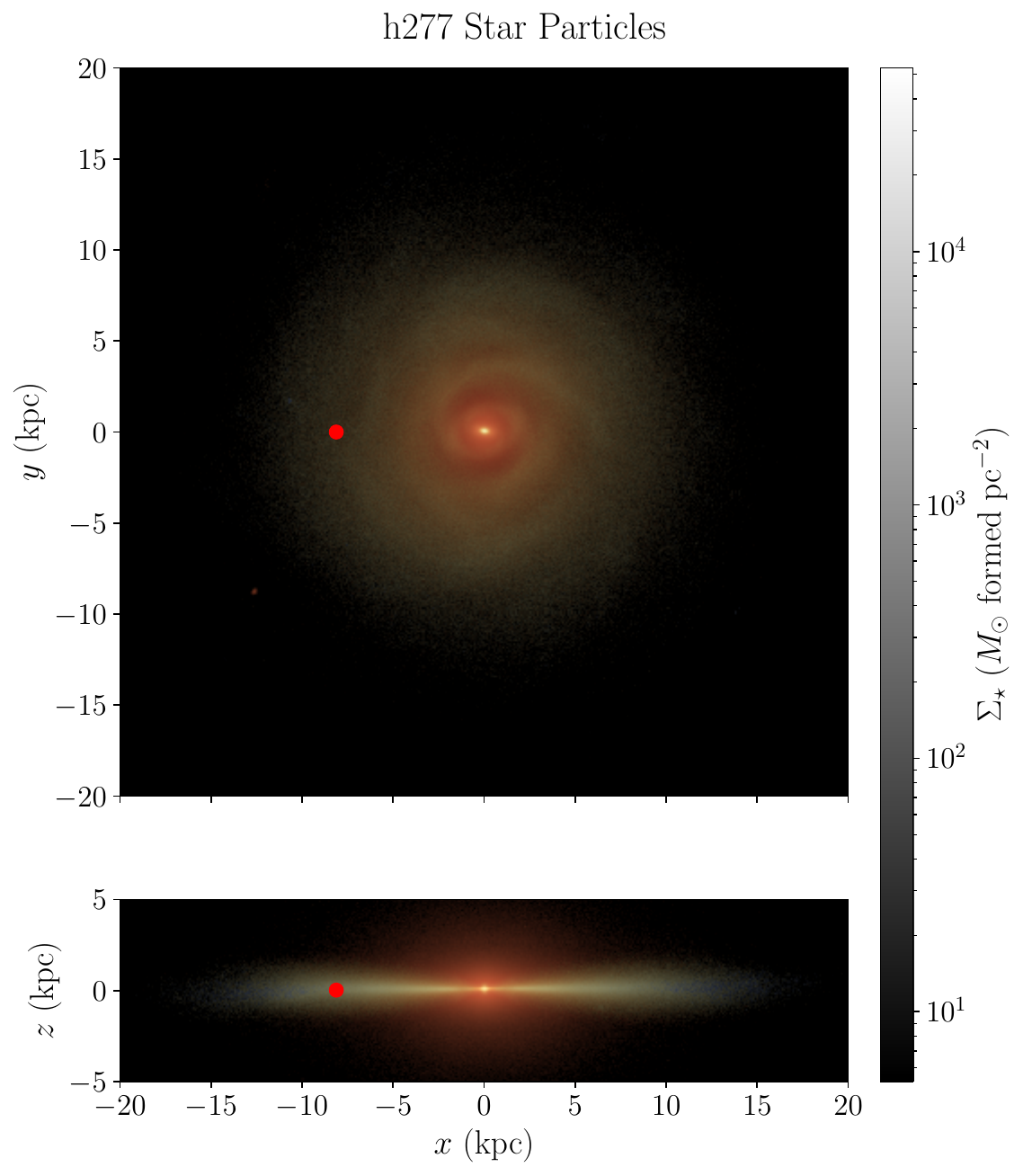}\includegraphics[width=0.46\textwidth]{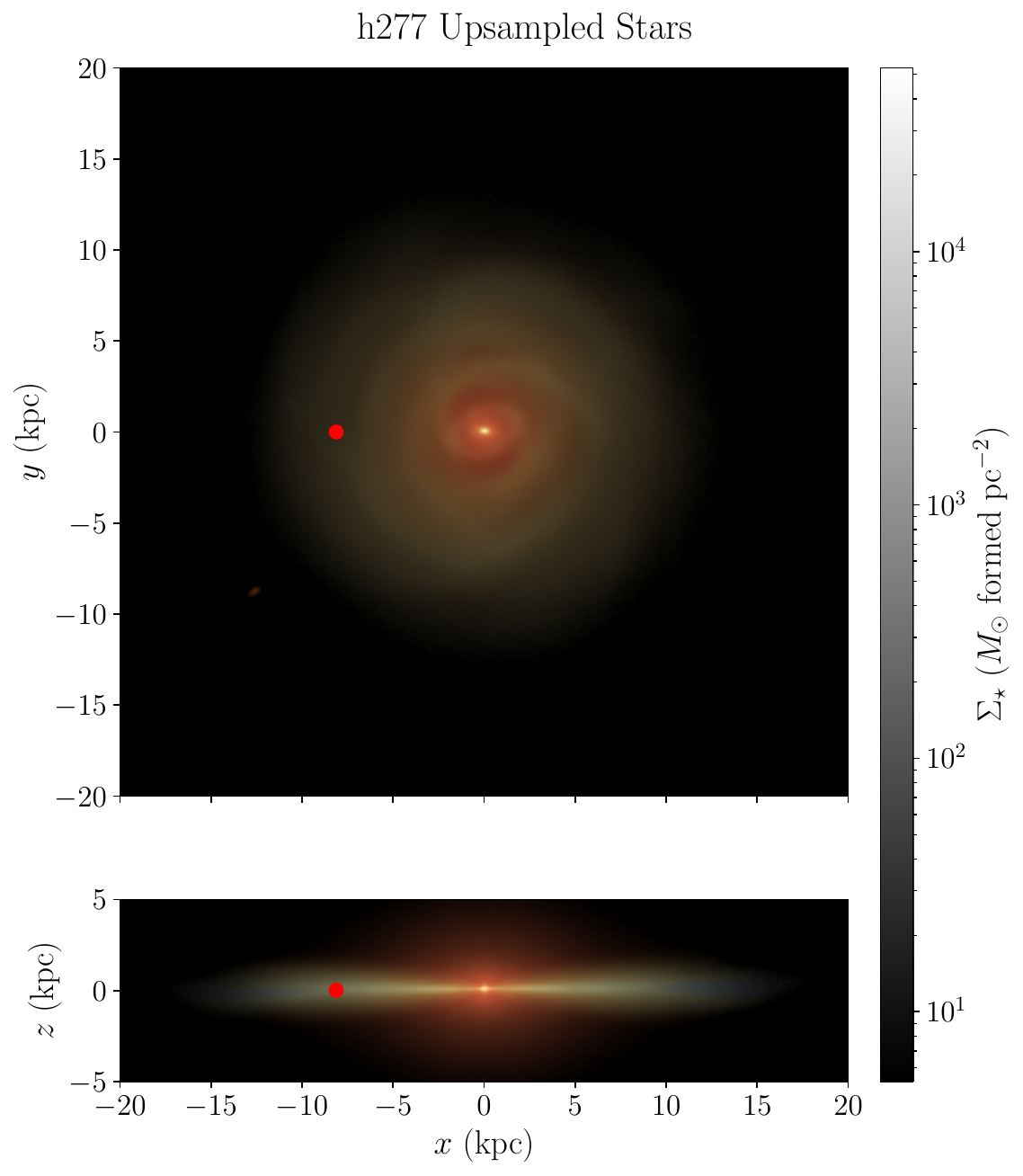}

    \includegraphics[width=0.46\textwidth]{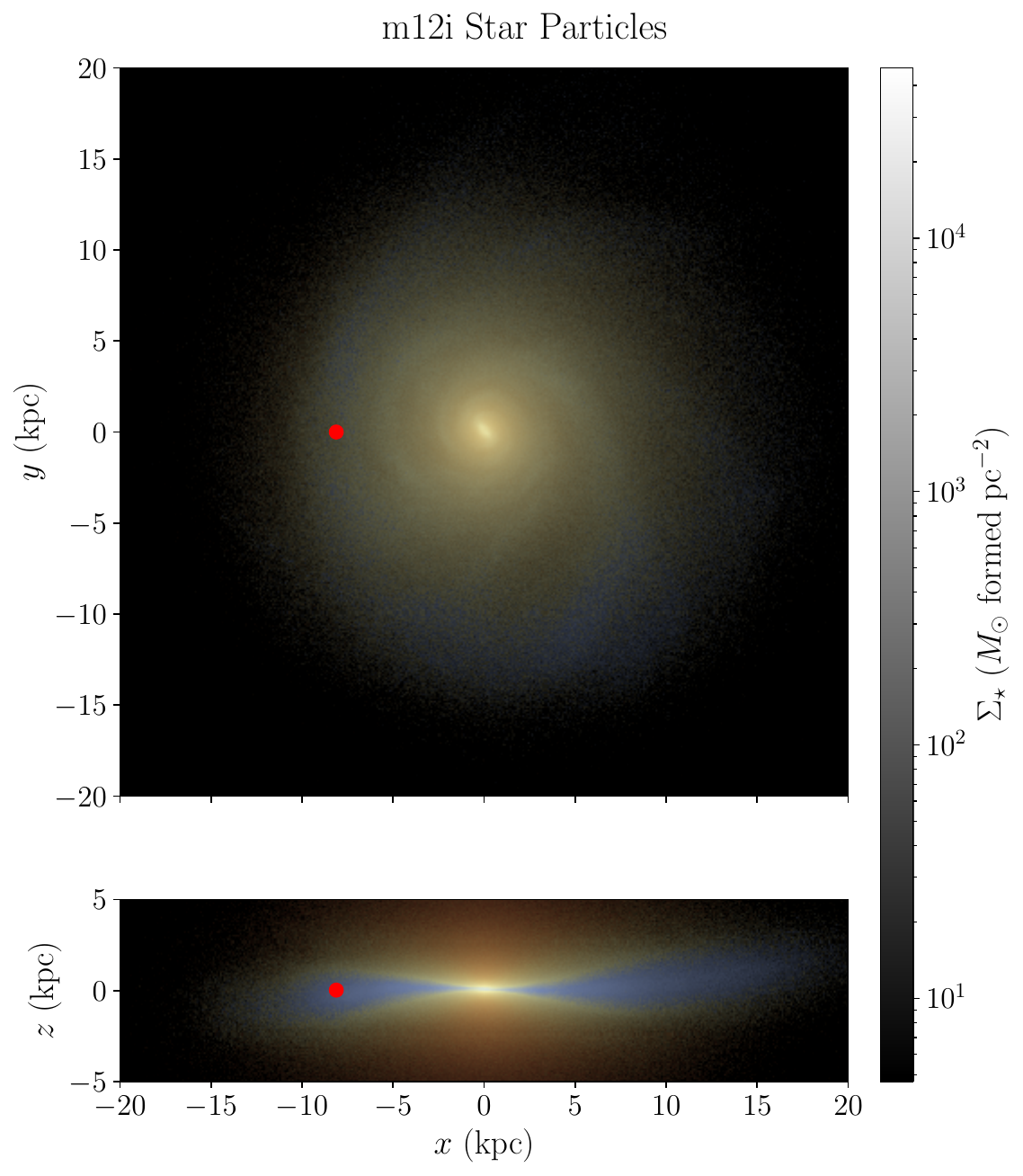}\includegraphics[width=0.46\textwidth]{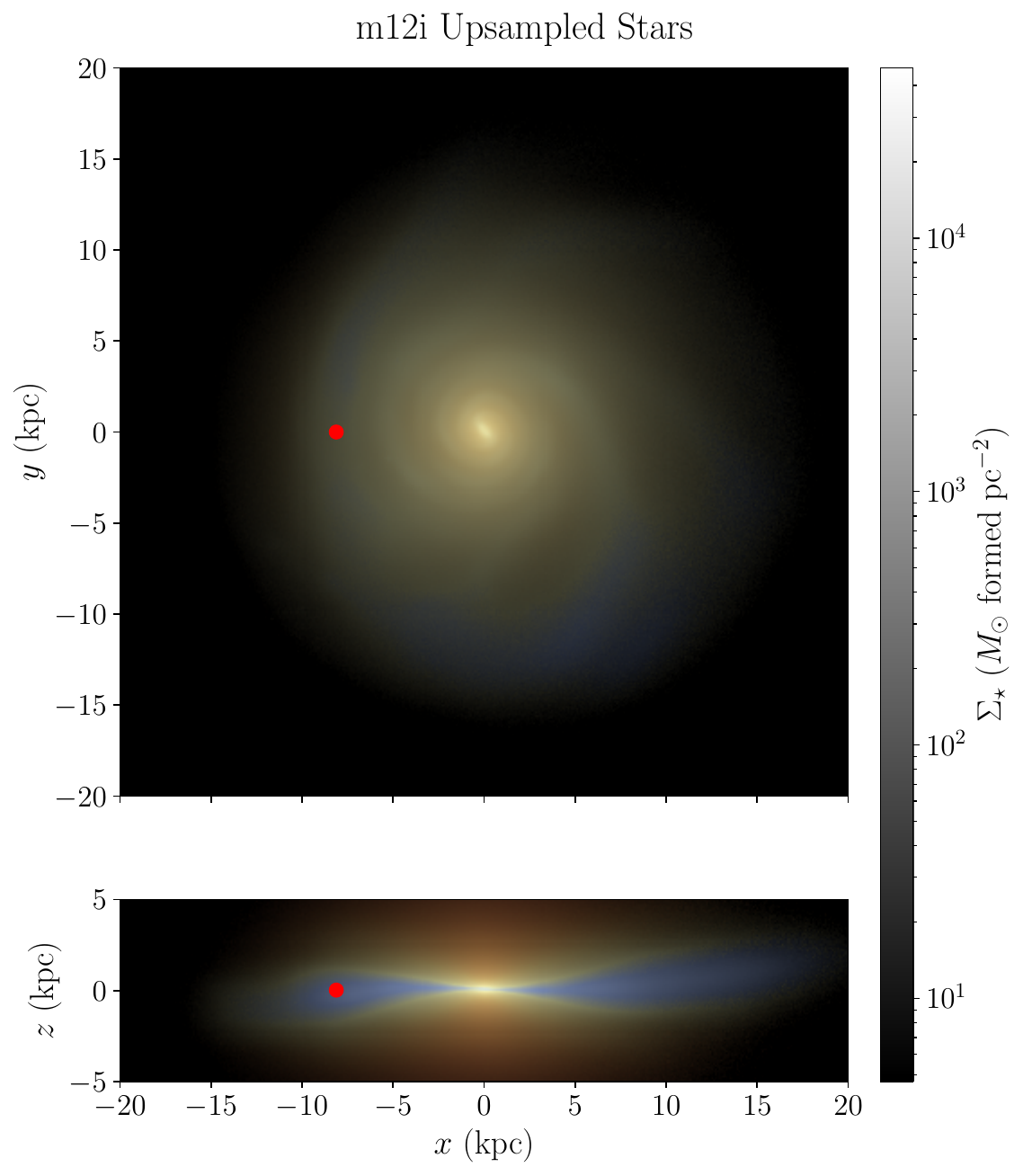}
    
\caption{Projected stellar surface mass density in the face-on and edge-on planes of the simulated galaxy \texttt{h277} (top) and \texttt{m12i} (bottom) for the star particles of the simulated galaxy (left panels) and the upsampled stars without dust extinction or measurement errors (right panels). In these and other figures in this paper, the plotted intensity is the stellar mass per pixel (for star particles) or star mass per pixel (for upsampled stars). The color is the mass-weighted mean stellar age (red old stars and blue younger stars). The color scheme is normalized the same for both galaxies and across all plots. The red dot indicates the assumed Solar location.
}\label{fig:nbody_mass_density}
\end{figure*}

\begin{figure*}[tp]
\centering
    \includegraphics[width=0.46\textwidth]{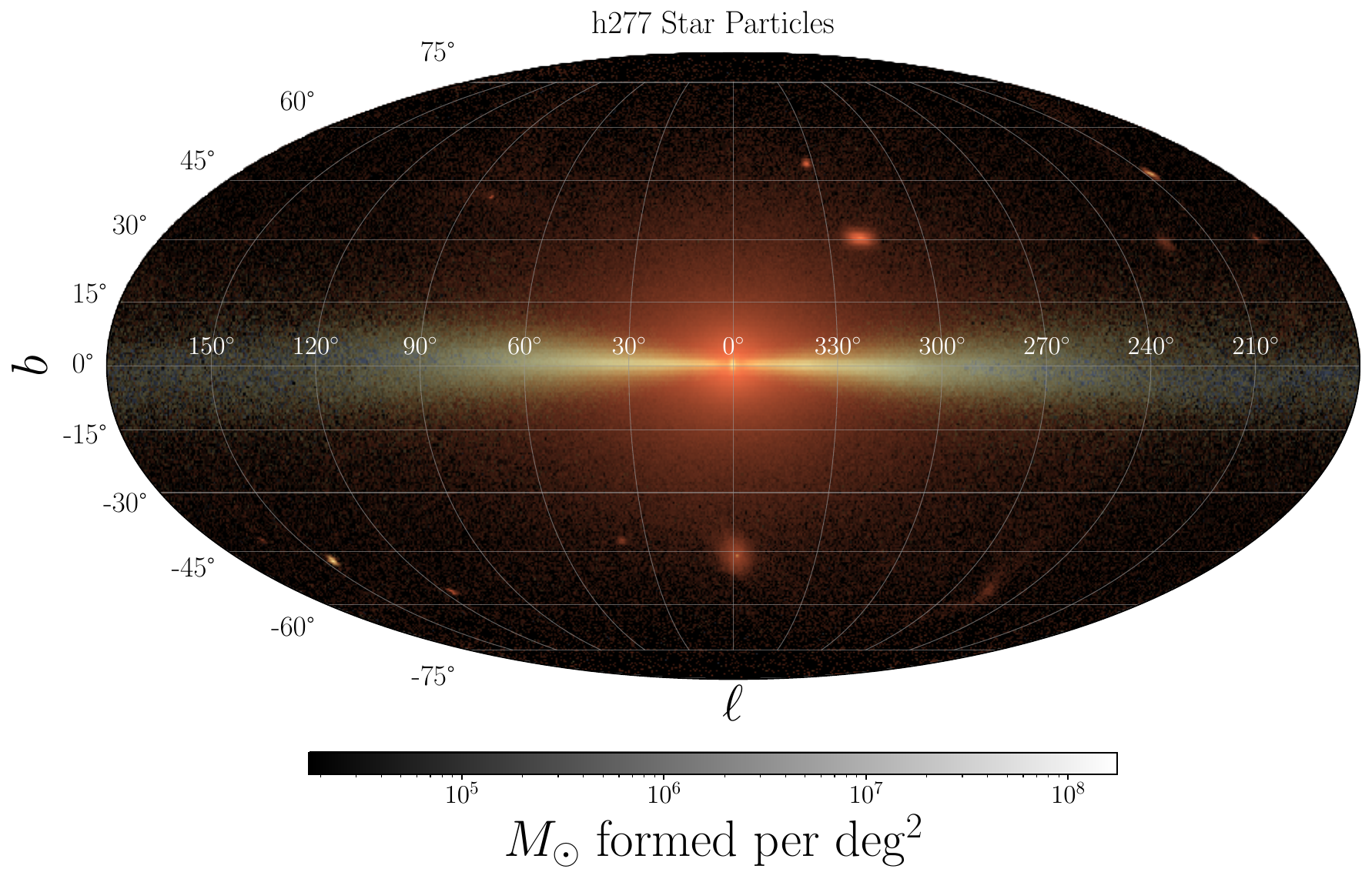}\includegraphics[width=0.46\textwidth]{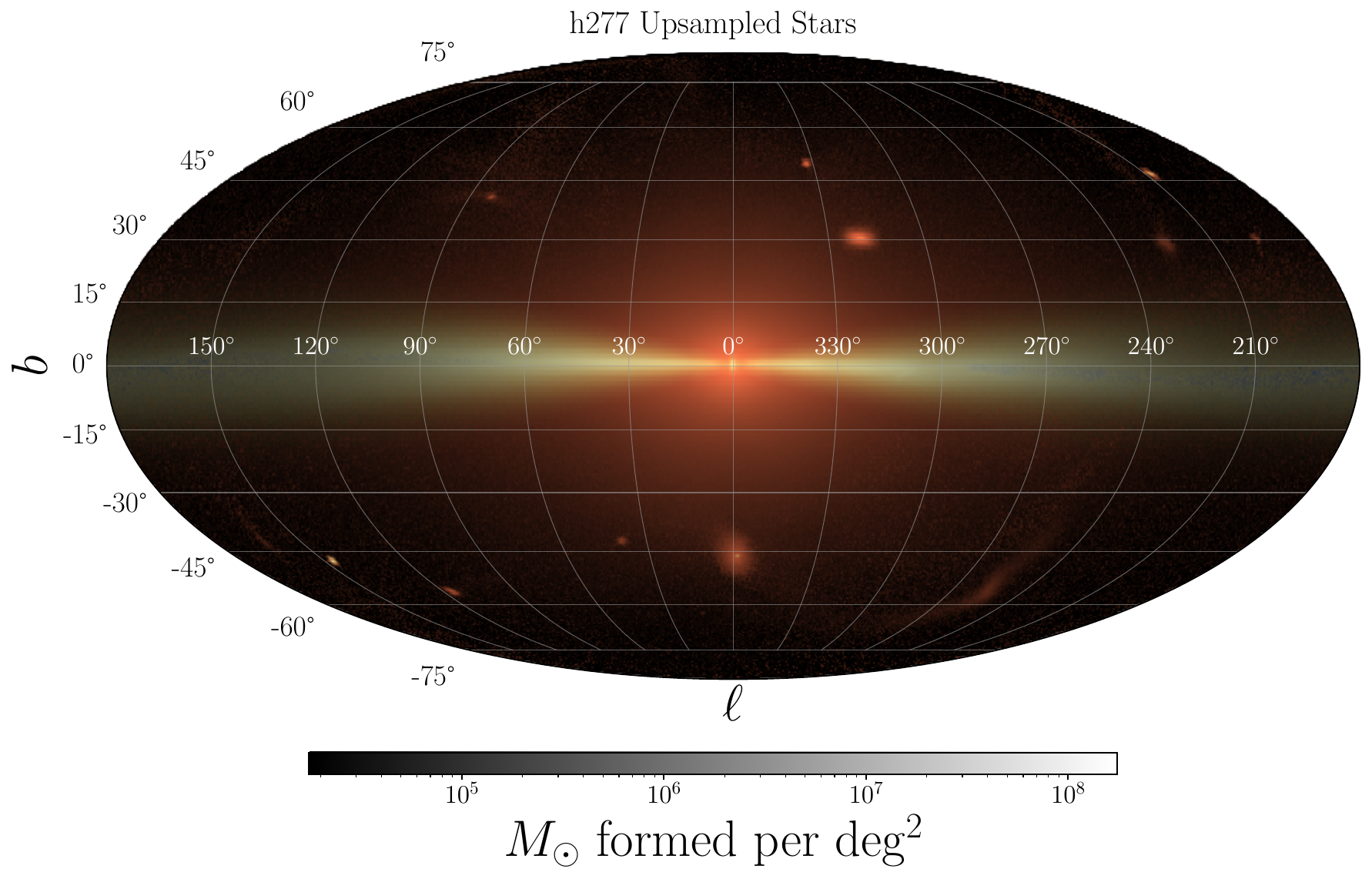}
    
    \includegraphics[width=0.46\textwidth]{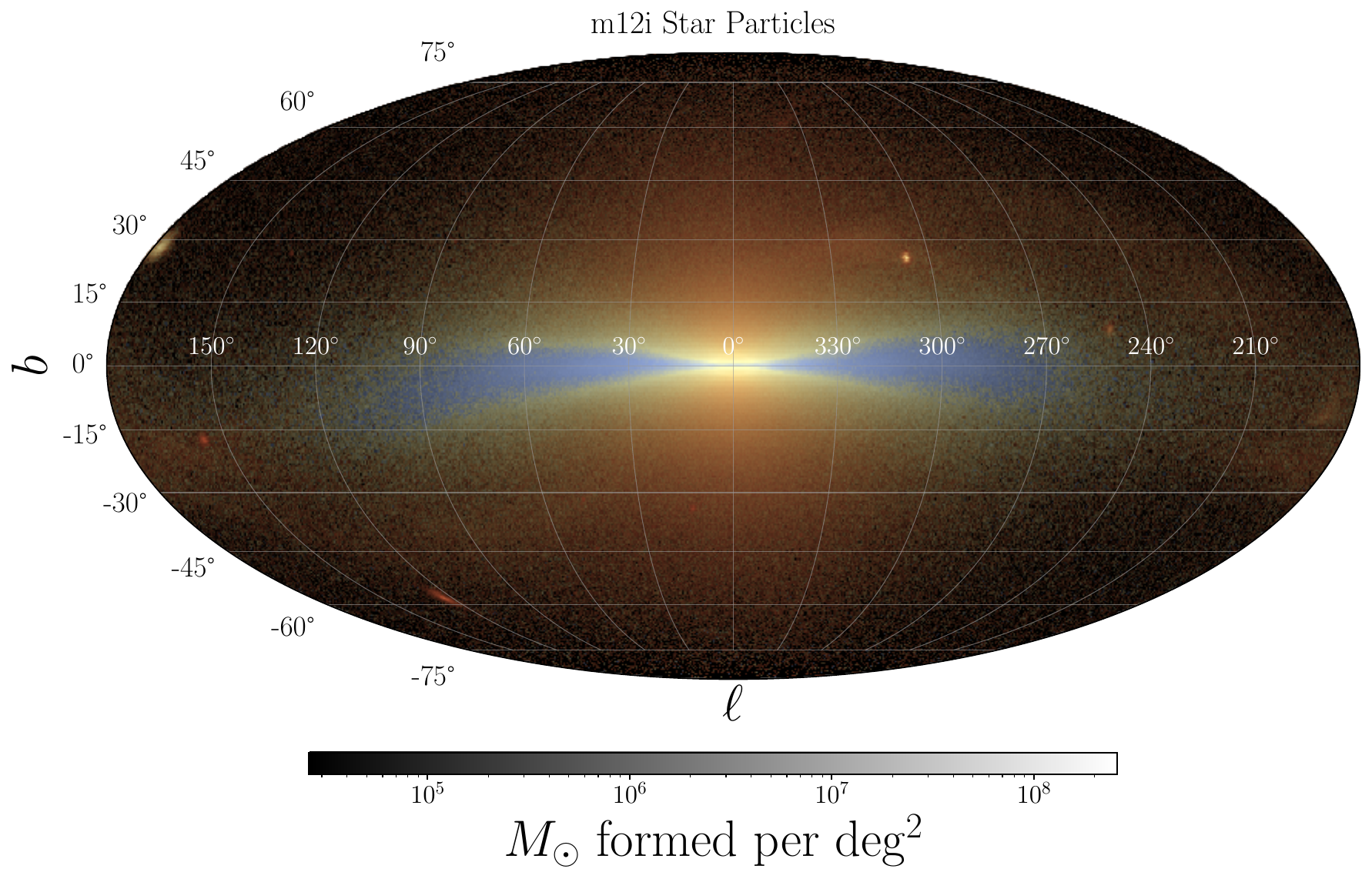}\includegraphics[width=0.46\textwidth]{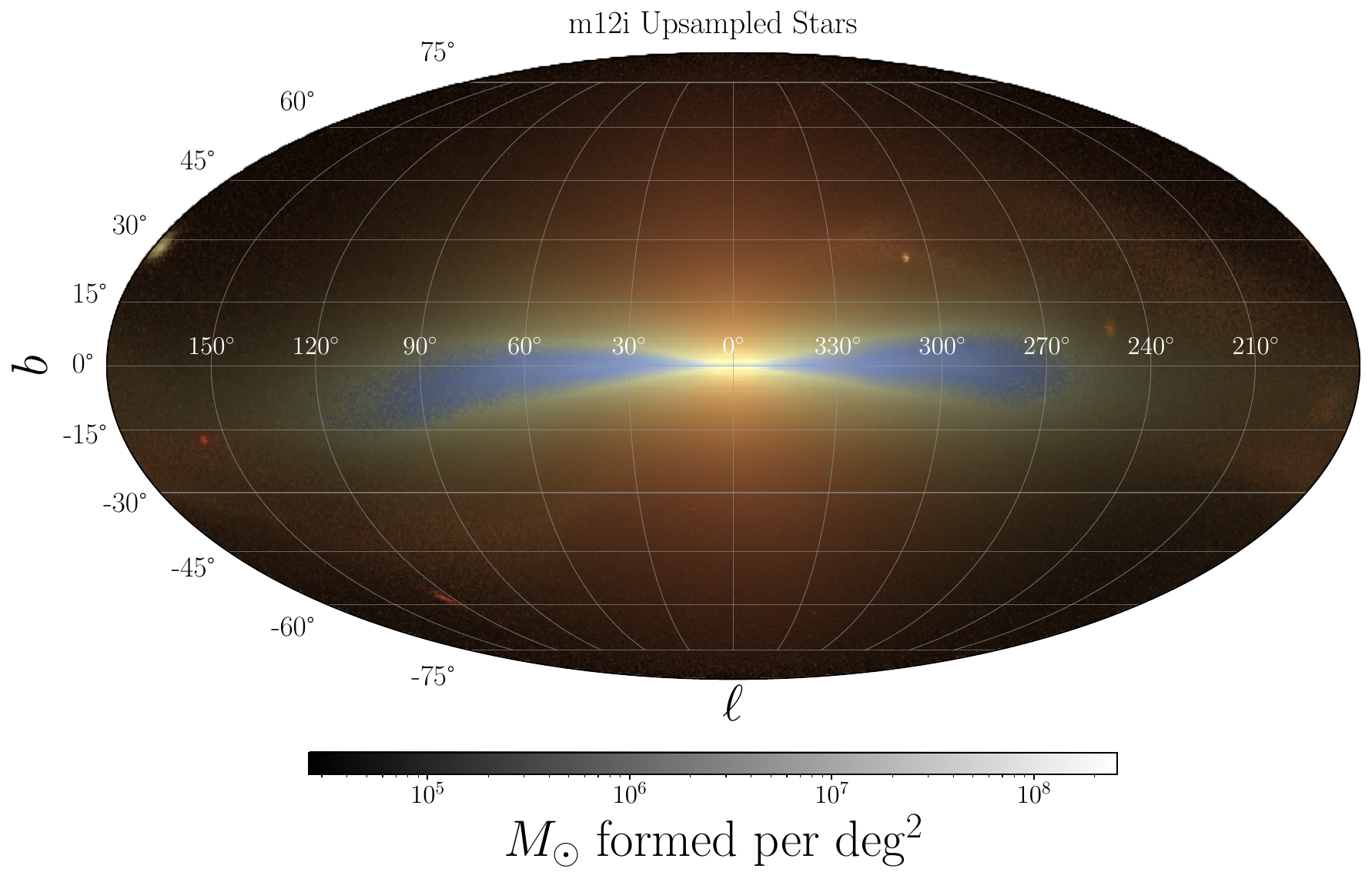}
\caption{All-sky distribution of formed stellar mass (for star particles) or stars (for upsampled data) per square degree in Galactic coordinates as seen from the mock observer for \texttt{h277} (top) and \texttt{m12i} (bottom). Left panels are the sky of the star particles in the simulations, right panels are upsampled stars without dust extinction or measurement errors. Plot intensity and color scheme is as in Fig.~\ref{fig:nbody_mass_density}.
}\label{fig:nbody_skymaps}
\end{figure*}

\begin{figure*}[tp]
\centering
    \includegraphics[width=0.95\textwidth]{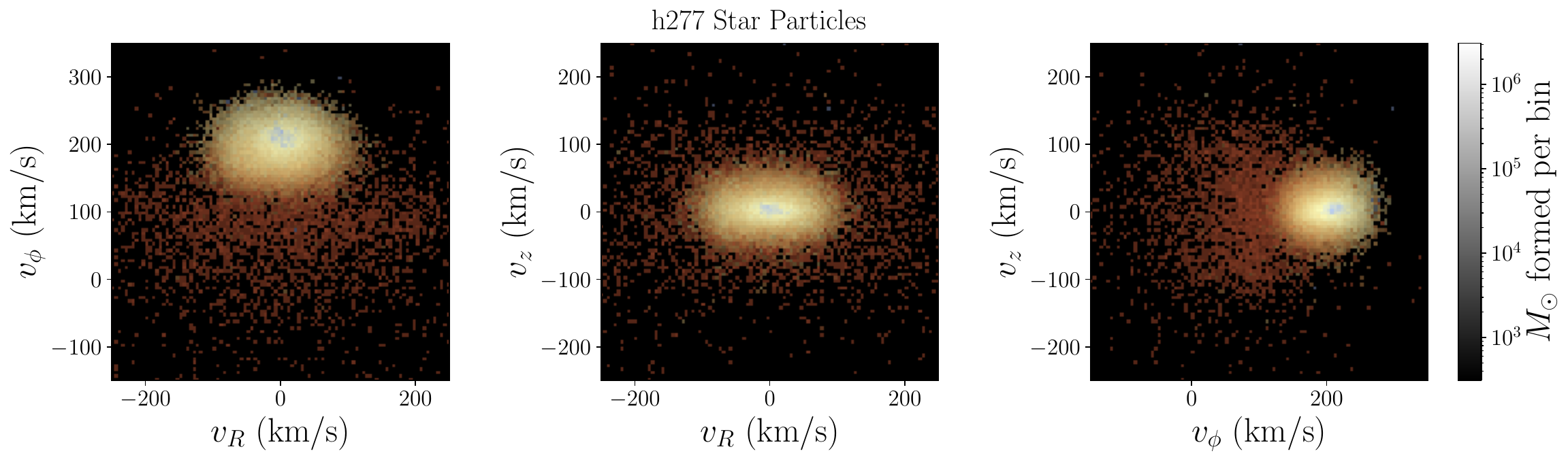}
    \includegraphics[width=0.95\textwidth]{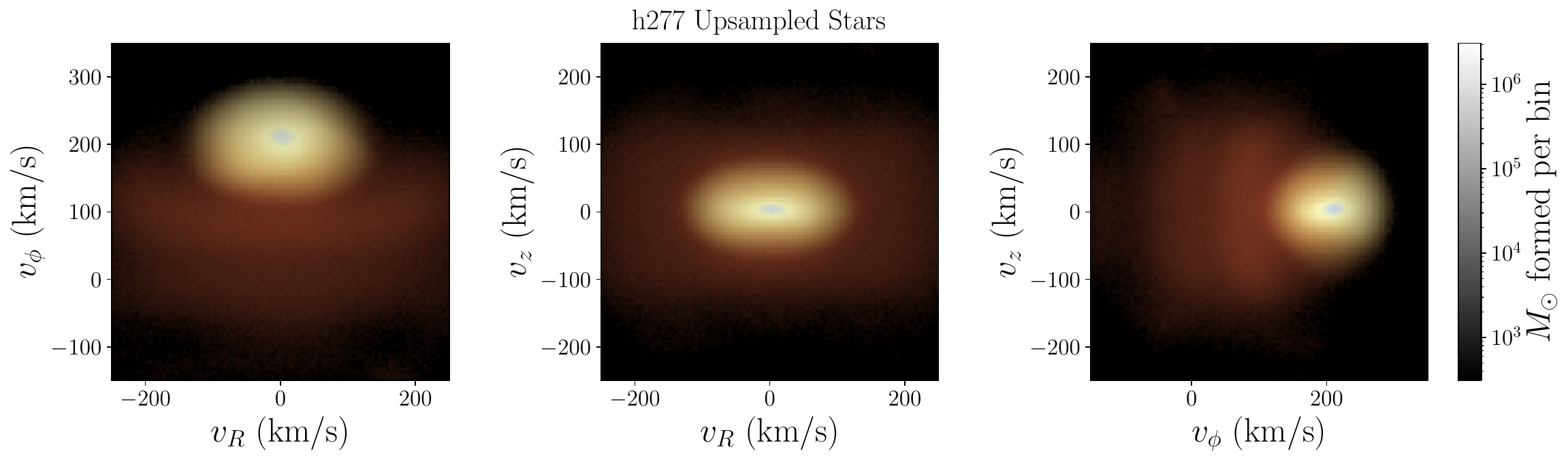}
    \includegraphics[width=0.95\textwidth]{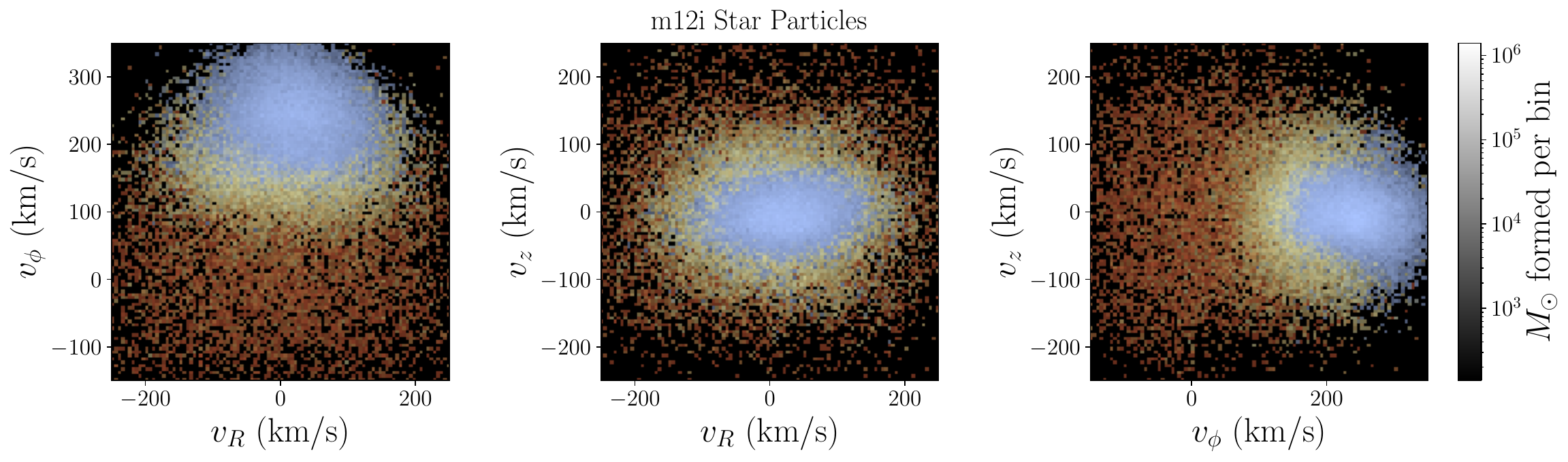}
    \includegraphics[width=0.95\textwidth]{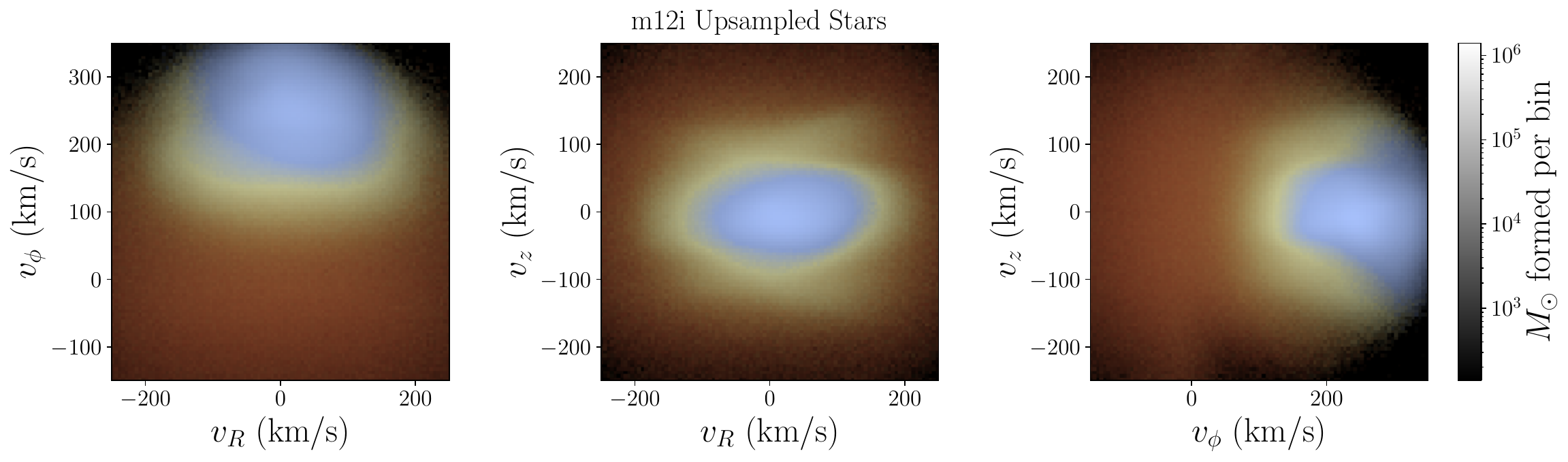}
\caption{Velocity distributions in Galactocentric cylindrical coordinates $v_R$, $v_\phi$, and $v_z$ for \texttt{h277} (top two rows) and \texttt{m12i} (bottom two rows). First and third rows are the velocity distributions of all star particles in the simulations within 2~kpc of the Solar observer. Second and fourth row are the velocity distributions of all upsampled stars within 2~kpc, without dust extinction or measurement errors. Plot intensity and color scheme is as in Fig.~\ref{fig:nbody_mass_density}.}\label{fig:nbody_velocities}
\end{figure*}

\begin{figure*}[tp]
\centering    
    \includegraphics[width=0.46\textwidth]{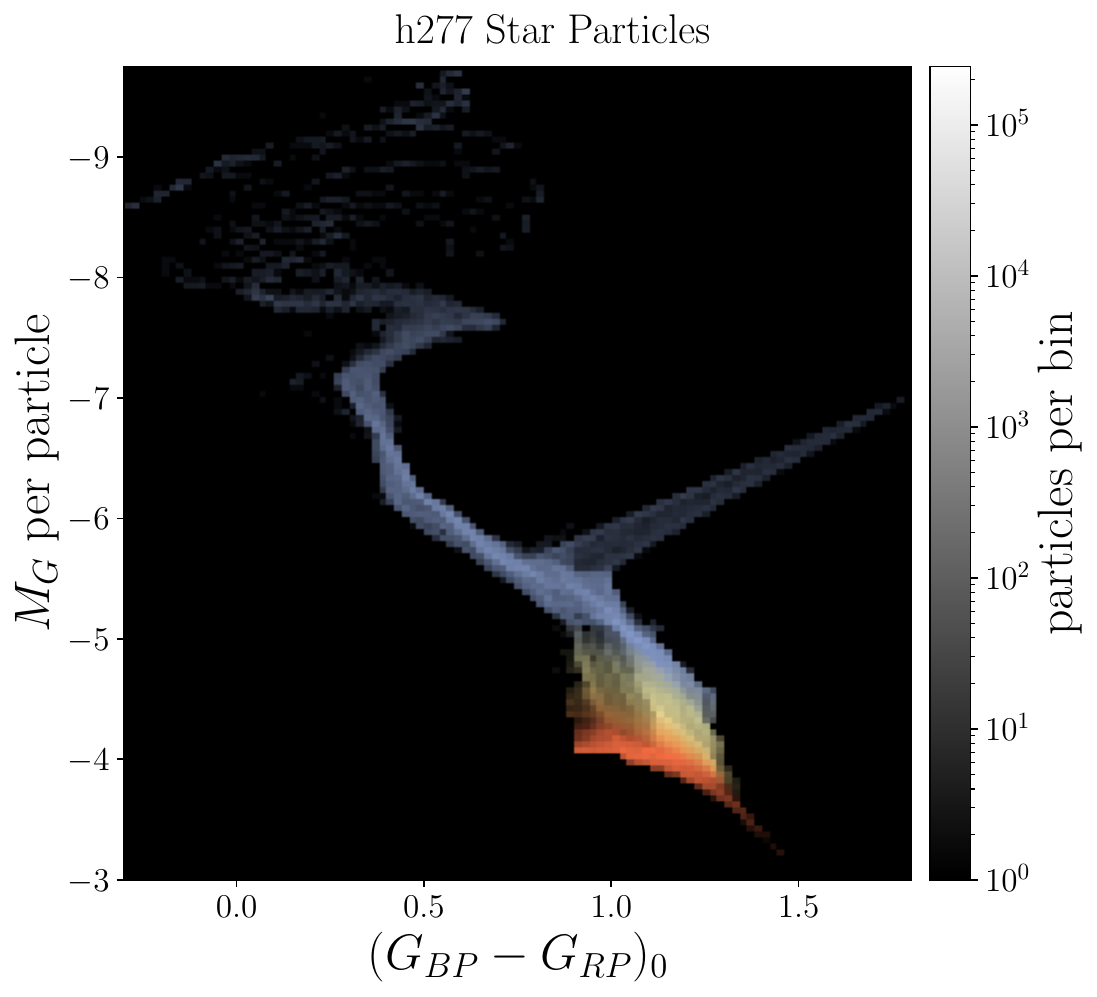}\includegraphics[width=0.46\textwidth]{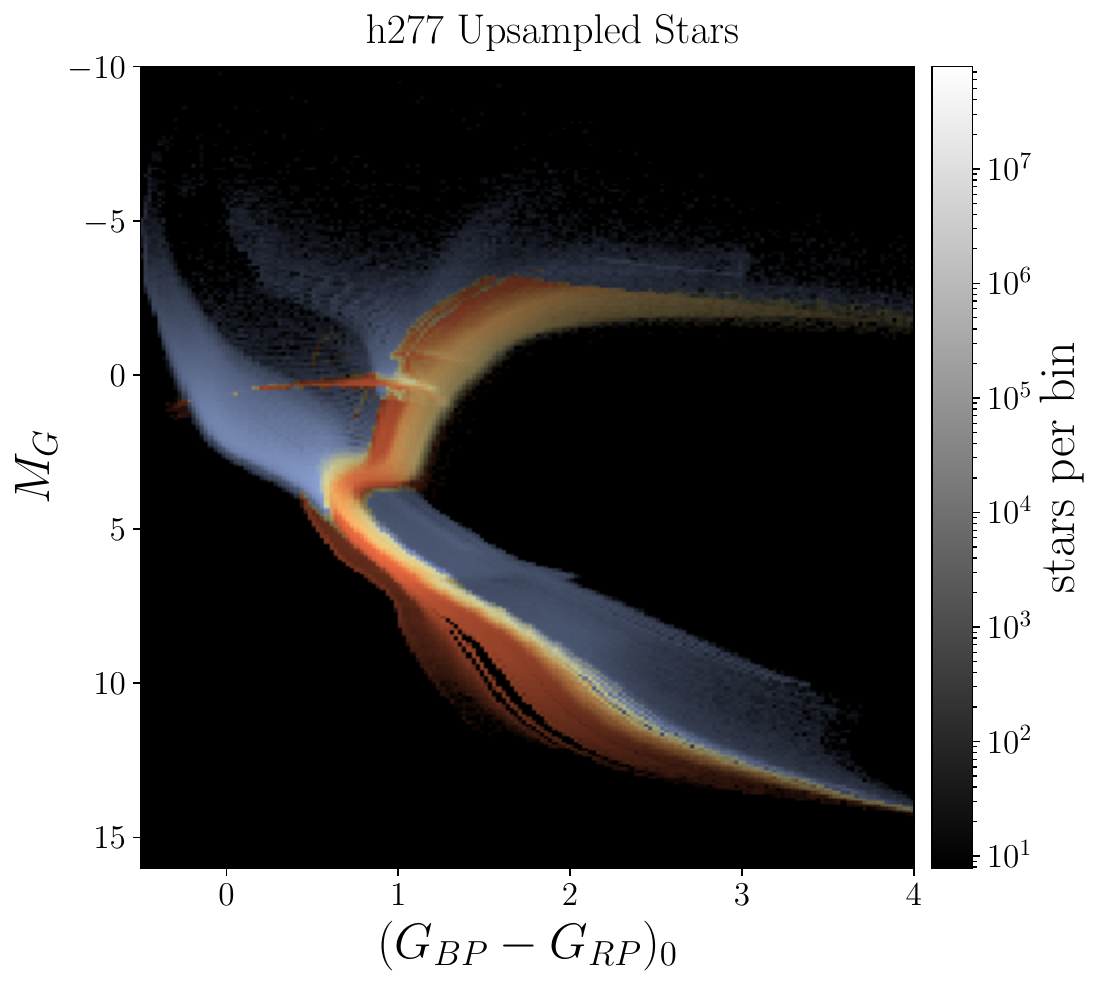}
    
    \includegraphics[width=0.46\textwidth]{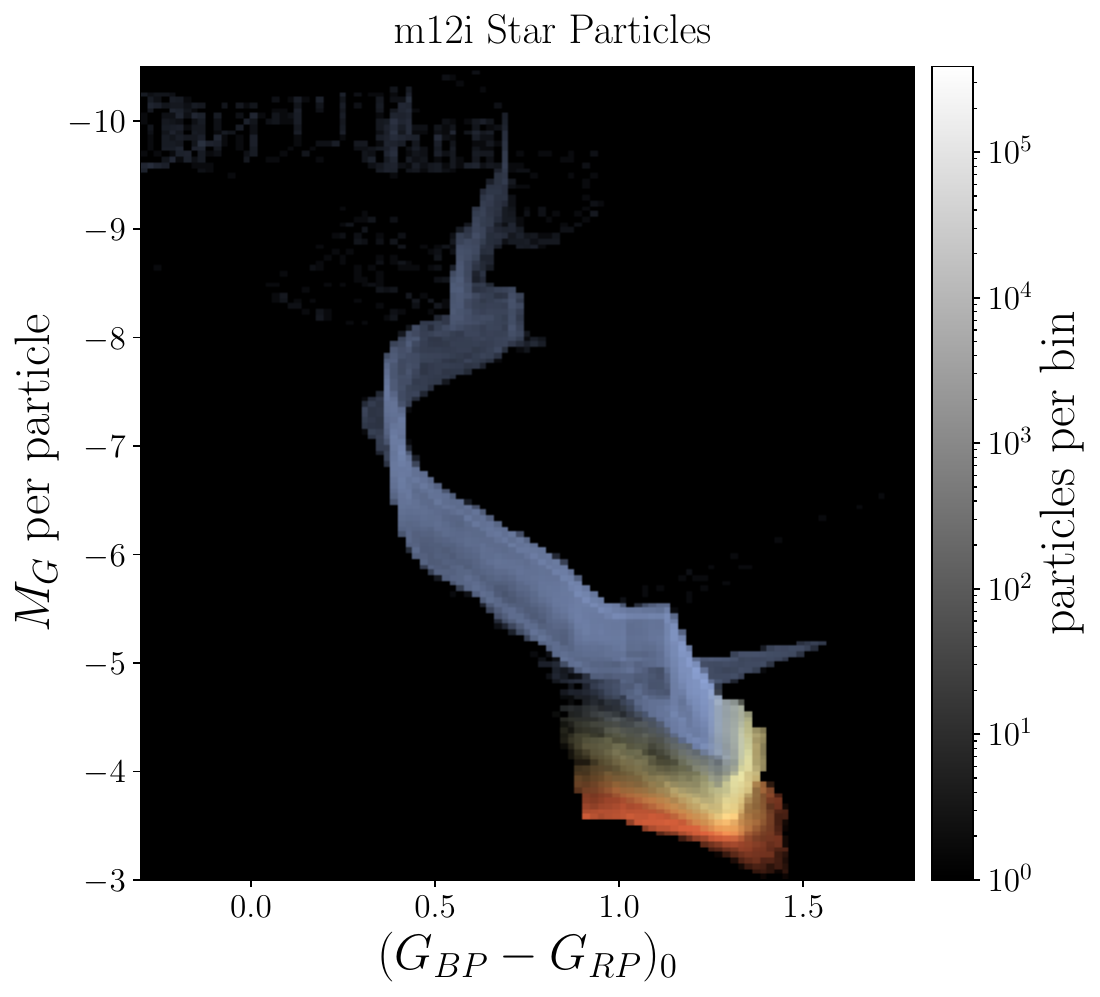}\includegraphics[width=0.46\textwidth]{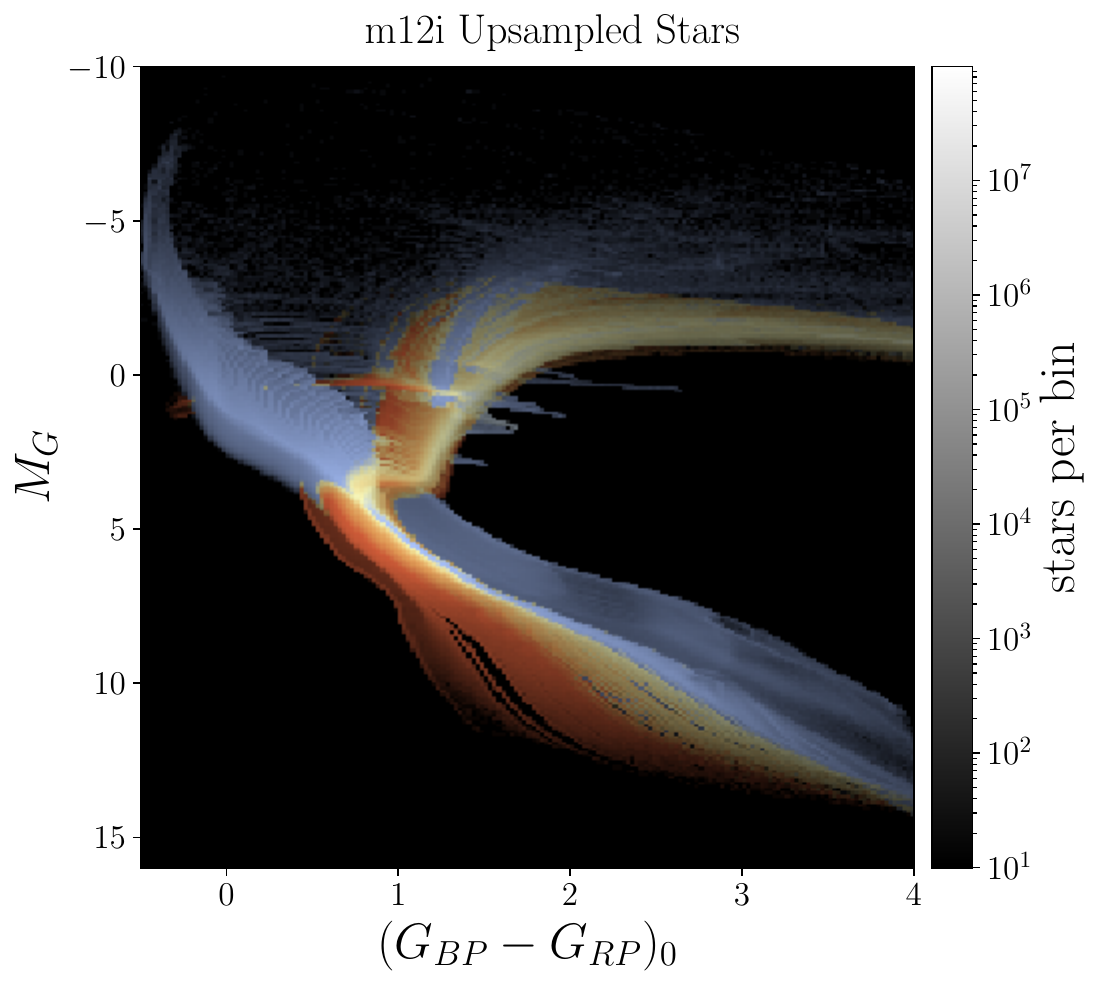}
    
\caption{Absolute magnitude $M_G$ vs.~$(G_{BP}-G_{RP})_0$ color-magnitude diagram for \texttt{h277} (top) and \texttt{m12i} (bottom). Left panels are the color-magnitude diagram for the star particles in the simulations, right panels are upsampled stars without dust extinction or measurement errors. Note that the star particle plots (left) show the integrated magnitude and color of the population of stars represented by each particle, whereas the individual stars (right) show the distributions of color and magnitude within those populations and includes isochrone features (such as the red branch stars).  Plot intensity and color scheme is as in Fig.~\ref{fig:nbody_mass_density}.
}\label{fig:nbody_colormag}
\end{figure*}

\begin{figure*}[tp]
\centering    
    \includegraphics[width=0.46\textwidth]{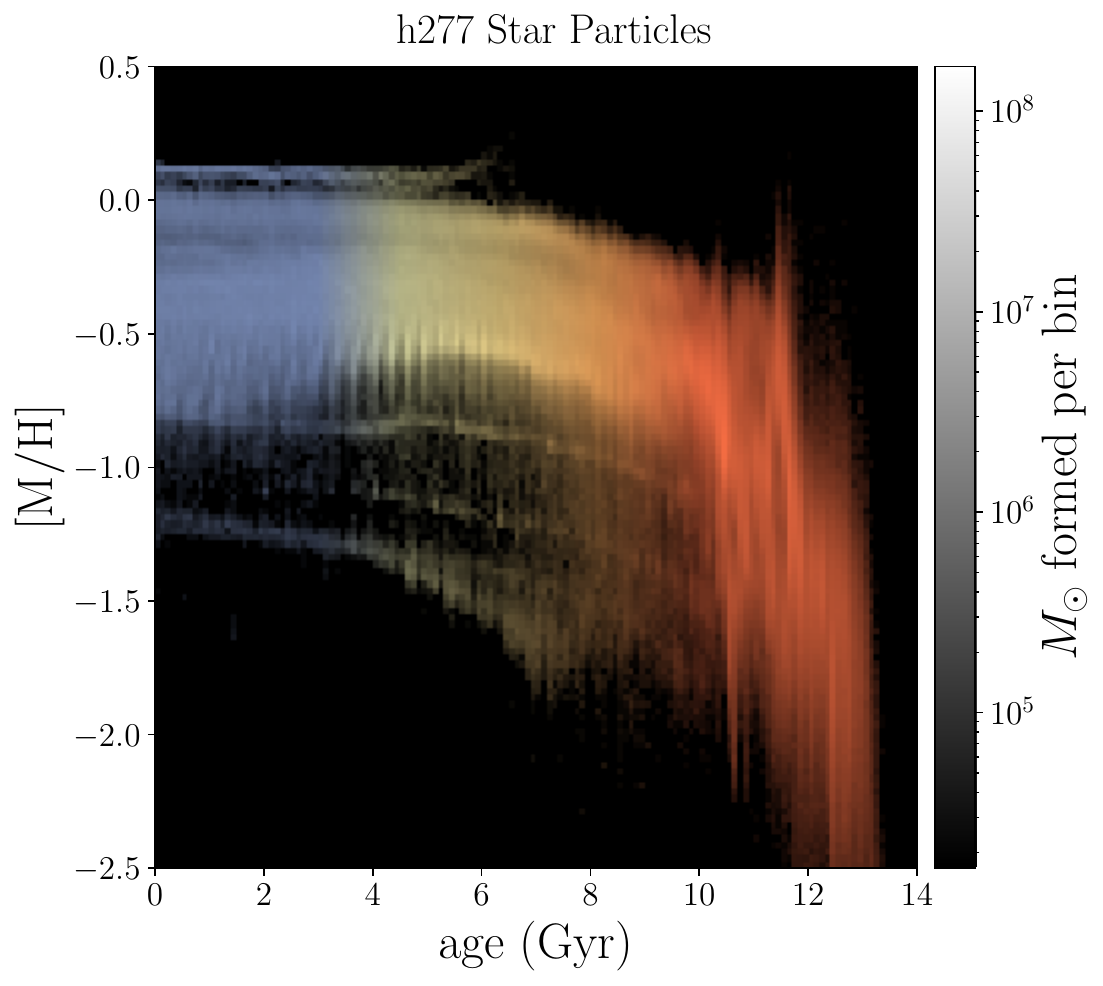}\includegraphics[width=0.46\textwidth]{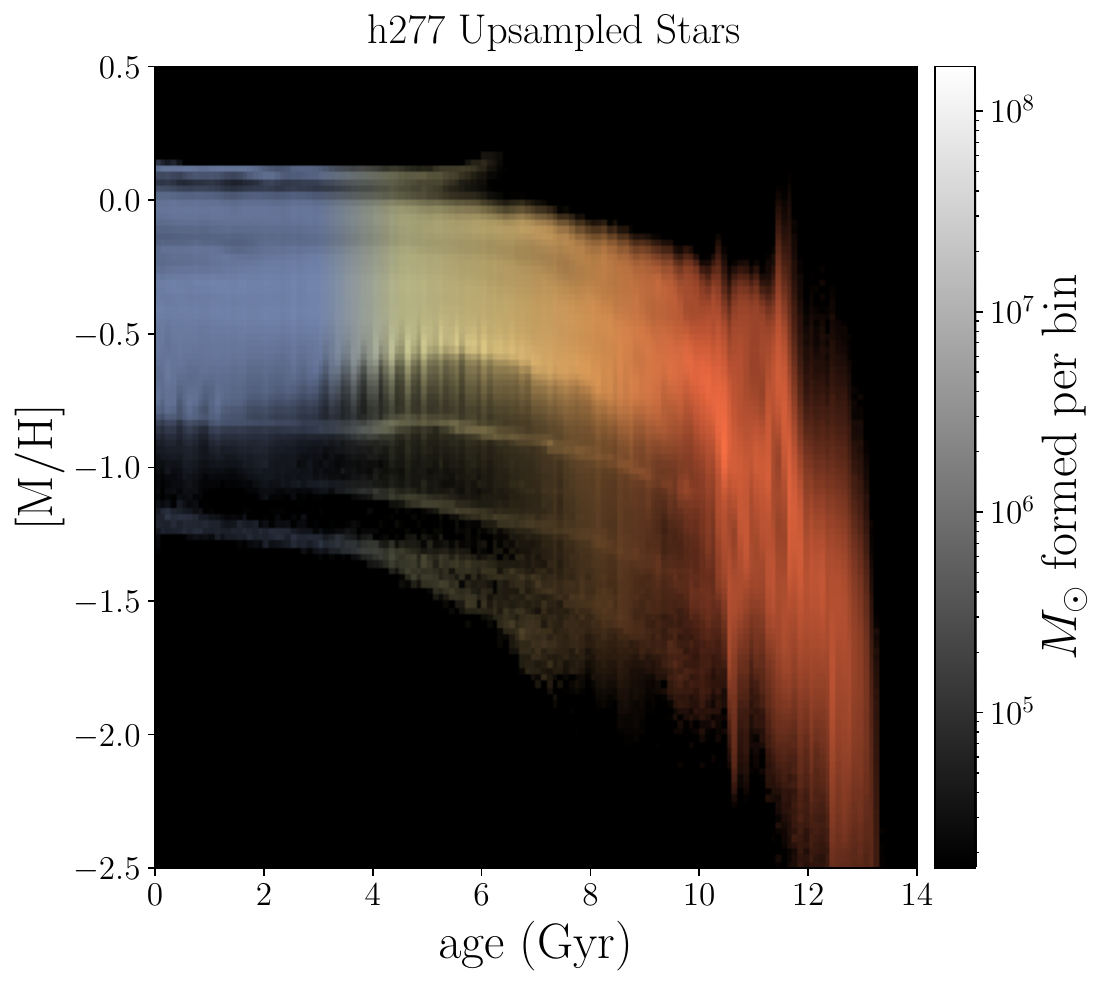}
    
    \includegraphics[width=0.46\textwidth]{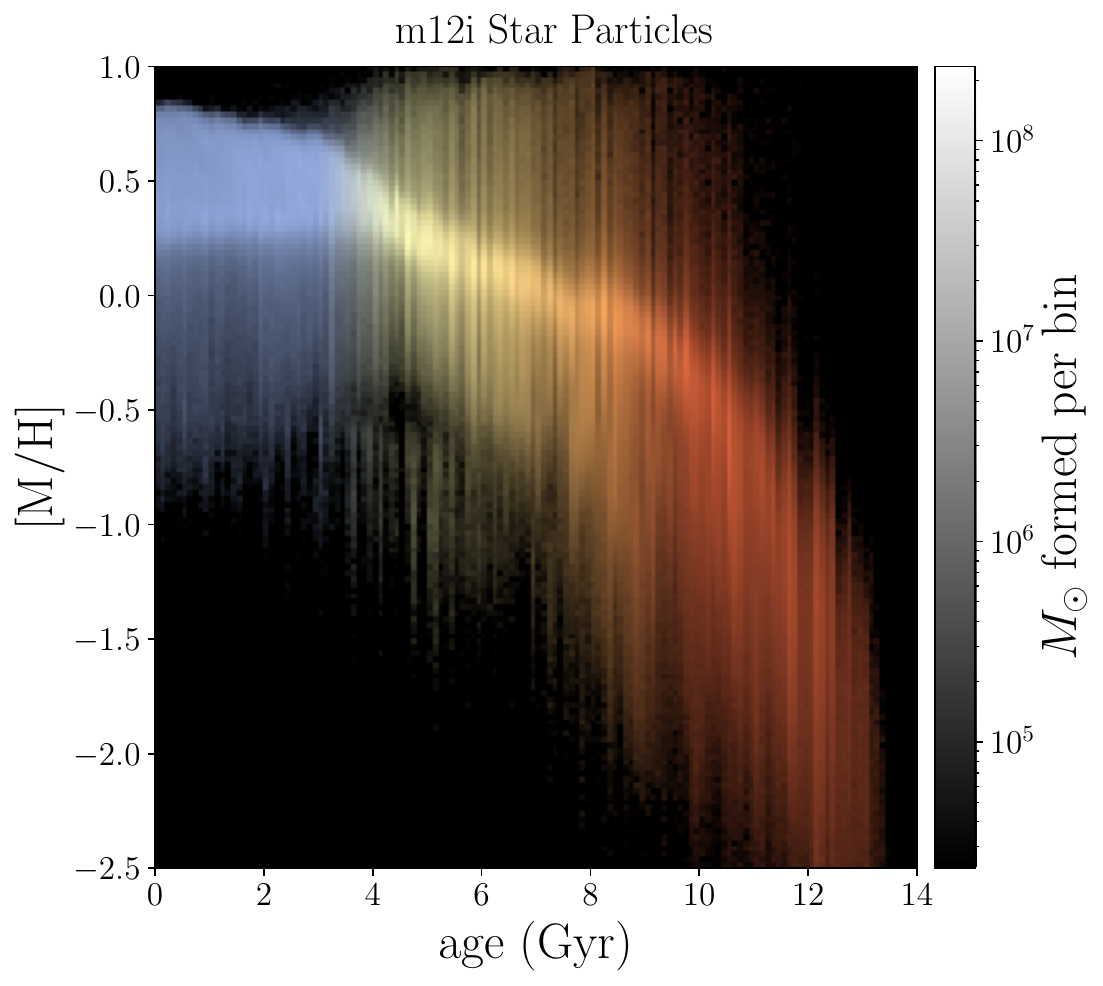}\includegraphics[width=0.46\textwidth]{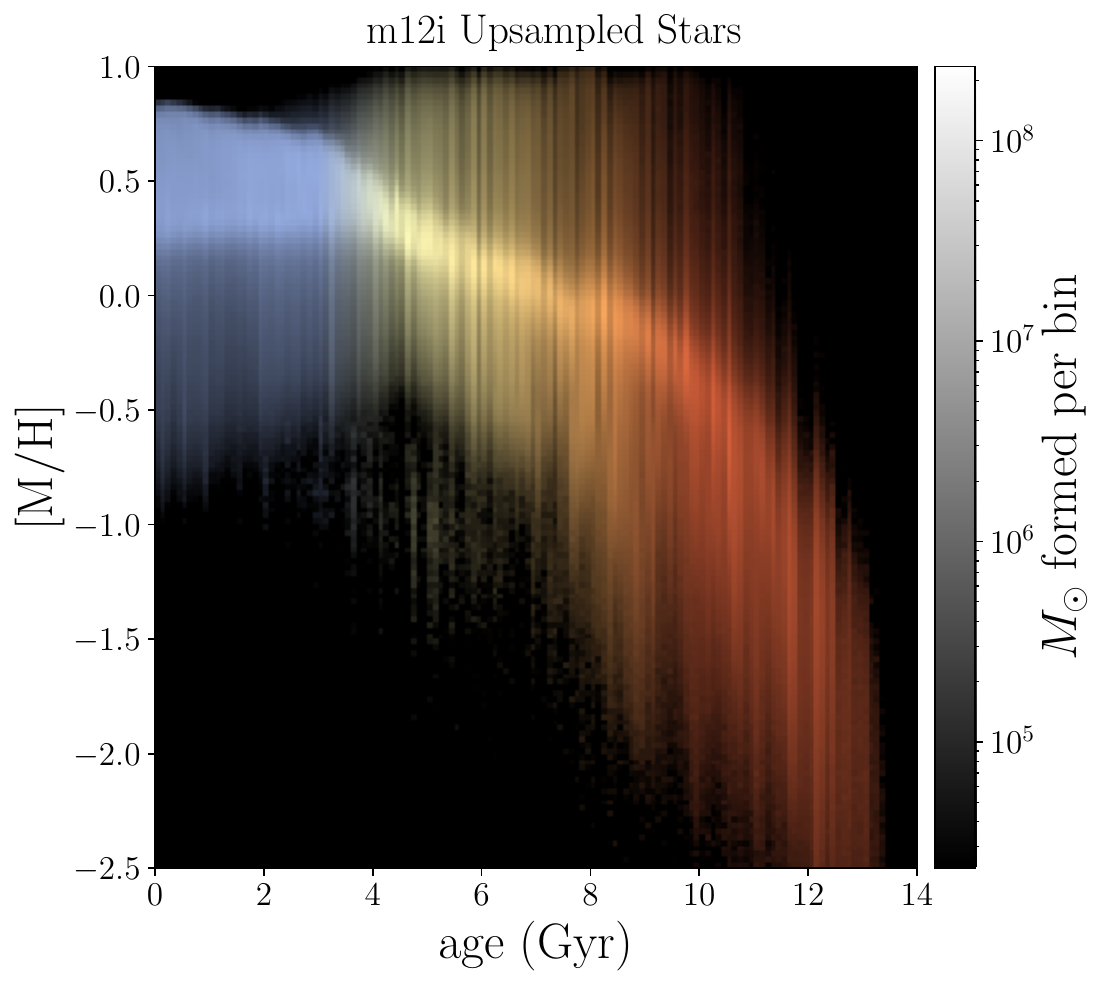}
    
\caption{$[{\rm M/H}]$ metallicity vs.~age for \texttt{h277} (top) and \texttt{m12i} (bottom). Left panels are the age-metallicity distribution for the star particles in the simulations, right panels are upsampled stars without dust extinction or measurement errors. The overdensity of \texttt{h277} star particles and stars at $1.6$~Gyr and $[{\rm M/H}] \sim -0.7$ are thermally pulsing asymptotic giant branch stars in the PARSEC isochrone at that node \citep{2017ApJ...835...77M}. Plot intensity and color scheme is as in Fig.~\ref{fig:nbody_mass_density}.}\label{fig:nbody_agemetal}
\end{figure*}

State-of-the-art cosmological zoom-in simulations have achieved sufficient resolution to capture the formation and evolution of galaxies embedded within a lower-resolution cosmological volume (see, e.g., \citet[]{2017ARA&A..55...59N,2020NatRP...2...42V} for reviews). With these advances, we can connect observations of the Milky Way with theoretical predictions of Galactic structure and dynamics, as well as investigate the dynamical imprints of DM on stellar populations (see, e.g., \citet[]{2016JCAP...05..024B,2018JCAP...04..052H,2019ApJ...874....3N}). In this work, we consider two simulated Milky Way-like galaxies, \texttt{h277} ($N$-Body Shop)~\citep[]{2012ApJ...761...71Z,2012ApJ...758L..23L} and \texttt{m12i} (FIRE-2)~\citep[]{2016ApJ...827L..23W,2018MNRAS.480..800H}, at redshift $z_{\rm red}=0$. Both are high-resolution cosmological hydrodynamical simulations that provide detailed chemo-dynamical information and realistic galactic dynamics given their stellar populations. We will use both as the basis for constructing \textit{Gaia} mock catalogs with our upsampling package. We show the spatial, velocity, and age-metallicity distributions of the star particles in each simulated galaxy in Figs.~\ref{fig:nbody_mass_density}, \ref{fig:nbody_skymaps}, \ref{fig:nbody_velocities}, \ref{fig:nbody_colormag}, and \ref{fig:nbody_agemetal}. Note that the \texttt{m12i} galaxy is more massive and metal-rich than \texttt{h277}, with a younger (and less red) stellar population.

In both simulations we place the Sun at the \textsc{AstroPy} \citep{2013A&A...558A..33A,2018AJ....156..123A,2022ApJ...935..167A} default location $(-8.122, 0, 0.0208)$~kpc in Galactocentric coordinates (oriented so that the disk rotation is in $-\hat{y}$ at the Solar location), using the measured distance of the Sun to the Milky Way center \citep{2018A&A...615L..15G} and height above the disk \citep{2019MNRAS.482.1417B}. In \texttt{h277}, the Solar observer is given the real Sun's velocity from \textsc{AstroPy} $(12.9, -245.6, 7.8)$~km/s. The \texttt{m12i} velocity distribution is significantly different from the Milky Way, and the Sun would be out of distribution if placed at its actual velocity. Instead we place it at the peak of the local velocity as measured by a kernel density estimate of the star particles within 1~kpc of the Solar location: $(-17.2, -235.2, -11.5)$~km/s.

\subsection{\texttt{h277}}

\texttt{h277} was simulated using the \texttt{GASOLINE} code~\citep{2004NewA....9..137W} with blastwave feedback \citep{2006MNRAS.373.1074S}, which combines gravitational $N$-body dynamics with smoothed particle hydrodynamics (SPH)~\citep[]{1977AJ.....82.1013L,1977MNRAS.181..375G} to follow the coupled evolution of collisionless matter and gas. Dark matter and stars are represented by collisionless particles, whose trajectories are determined by the gravitational potential sourced by the total matter distribution. The gas, in contrast, is represented as a fluid whose evolution depends on both gravitational and hydrodynamical interactions. \texttt{GASOLINE} integrates the equations of motion for all particle species using a second-order leapfrog scheme with individual time steps, allowing the temporal resolution to adapt to local dynamical timescales~\citep[]{1997astro.ph.10043Q}.

In addition to the resolved gravitational and hydrodynamical processes, the simulation incorporates physical prescriptions for radiative cooling, star formation, stellar feedback, and chemical enrichment. The thermal evolution of the gas accounts for heating from a redshift-dependent ultraviolet background and radiative cooling through atomic, metal-line, and molecular hydrogen $\mathrm{H}_2$ processes \citep{2011arXiv1105.2039H,2010MNRAS.407.1581S}. As the gas cools and condenses, the simulation stochastically forms stellar particles in cold and dense regions, with the local star formation rate regulated by the molecular hydrogen abundance~\citep[]{2010MNRAS.407.1581S}. Each newly formed stellar particle represents a single stellar population (SSP), consisting of several stars with a common initial chemical composition.

The subsequent evolution of each stellar population depends on its distribution of stellar birth masses, for which the simulation adopts the Kroupa, Tout, and Gilmore initial mass function (IMF)~\citep[]{1993MNRAS.262..545K}. Since stellar lifetimes and evolutionary pathways depend on the initial stellar mass, the IMF governs the rates at which the population returns energy, mass, and metals to the surrounding interstellar medium through Type Ia and Type II supernovae and stellar winds \citep{2006MNRAS.373.1074S}. These exchanges establish a feedback cycle between stellar populations and their surrounding gas: energy injection regulates subsequent star formation through gas heating and galactic outflows, while chemical enrichment and turbulent metal diffusion alter the composition of the gas from which new stars form~\citep[]{2010MNRAS.407.1581S}. Through this cycle, the simulation captures the coevolution of stellar populations and the interstellar medium.

At redshift $z_\mathrm{red}=0$, \texttt{h277} exhibits structural and dynamical properties comparable to those of the Milky Way. The galaxy has a virial mass of $7.95\times10^{11}\,M_\odot$, with a disk scale length of $3.1\,\mathrm{kpc}$, a maximum circular velocity of $235\,\mathrm{km/s}$, and an $r$-band bulge-to-disk ratio of $0.33$. The present-day stellar mass is $4.24\times10^{10}\,M_\odot$, out of $5.88\times 10^{10}\,M_\odot$ of stars formed over the lifetime of the galaxy. The upsampling Section~\ref{sec:upsampling} uses the formed mass. The galaxy has a relatively quiescent merger history, with its last major merger occurring at $z_{\rm red}\sim3$~\citep[]{2021MNRAS.503.1815B}. The simulation achieves a force resolution of $173\,\mathrm{pc}$, with a dark matter particle mass of $1.3\times10^{5}\,M_\odot$ and an average present-day stellar particle mass of $5.8\times10^{3}\,M_\odot$~\citep[]{2012ApJ...761...71Z}.

\subsection{\texttt{m12i}}

\texttt{m12i} is a Milky Way analogue from the Latte suite of cosmological zoom-in simulations within the Feedback In Realistic Environments (FIRE) project~\citep[]{2016ApJ...827L..23W,2018MNRAS.480..800H}. The simulation was performed using the \texttt{GIZMO} code \citep{2015MNRAS.450...53H} with the FIRE-2 physics implementation, adopting a meshless finite-mass (MFM) method for hydrodynamical evolution. In this formulation, the fluid is partitioned into effective volume elements, with momentum and energy fluxes across their interfaces determined by a Riemann solver. The mass of each fluid element remains fixed during hydrodynamical evolution, while its effective volume adapts to the local gas distribution.

A distinctive feature of FIRE-2 is its treatment of star formation and stellar feedback. Star formation occurs in locally self-gravitating, molecular, and Jeans-unstable gas with a hydrogen number density exceeding $10^3\,\mathrm{cm}^{-3}$, at a rate determined by the local free-fall time. Stellar feedback is modeled using age- and metallicity-dependent predictions from stellar population synthesis models \citep{1999astro.ph..2209T}, assuming a Kroupa \citep{2001MNRAS.322..231K} initial mass function. Multiple feedback channels are explicitly incorporated, including supernova explosions, stellar winds, photoionization, photoelectric heating, and radiation pressure. These mechanisms regulate the structure of the interstellar medium and the formation of subsequent stellar generations~\citep[]{2018MNRAS.480..800H,2018MNRAS.477.1578H}.

At redshift $z_{\rm red}=0$, \texttt{m12i} has a virial mass of approximately $1.2\times10^{12}\,M_\odot$, a total formed stellar mass of $1.14\times 10^{11}\,M_\odot$, a present-day stellar mass of $7.3\times10^{10}\,M_\odot$, with a stellar half-mass radius of $2.9\,\mathrm{kpc}$. The simulation has an initial baryonic mass resolution of $7.1\times10^3\,M_\odot$ and a dark matter particle mass of $3.5\times10^4\,M_\odot$. The gravitational softening lengths for stellar and dark matter particles are approximately $4\,\mathrm{pc}$ and $40\,\mathrm{pc}$, respectively, while the adaptive gravitational softening for gas particles reaches sub-parsec scales~\citep[]{2016ApJ...827L..23W}. 

From both simulations, we extract the six-dimensional phase-space coordinates $(\mathbf{x},\mathbf{v})$, stellar age $\tau$, total metallicity $[{\rm M/H}]$, and iron abundance $[\mathrm{Fe}/\mathrm{H}]$ for the 7,348,181 star particles of \texttt{h277} and 12,221,316 particles of \texttt{m12i} at redshift $z_\mathrm{red}=0$. These quantities characterize the chemo-dynamical distributions of the simulated stellar populations, and act as the training features of our flow matching and upsampling algorithms in the next section.

\section{GalaxyFlow2.0}
Our \textsc{GalaxyFlow2.0} algorithm generates kinematic properties along with stellar ages and metal content for a \textit{Gaia} mock catalog in two stages. First, we train a conditional flow matching model on the simulation's star particles in Sec.~\ref{sec:flowmatching}. The upsampling is described in Sec.~\ref{sec:upsampling}. The optional step to improve sampling efficiency through learning the visibility function in the latent space is described in Sec.~\ref{sec:efficiency}.

\subsection{Learning the smooth stellar population}
\label{sec:flowmatching}
To upsample the stellar particle distribution, we employ conditional flow matching (CFM)~\citep[]{2022arXiv221002747L,2023arXiv230200482T}, a generative modeling technique that allows us to sample from the joint distribution of stellar phase-space coordinates and population properties. We represent each star particle by a nine-dimensional feature vector which encodes the standard  information carried by each particle in a hydrodynamical simulation:
\begin{align}
    \mathbf{X}_1 = (x,y,z,v_x,v_y,v_z,\tau,[\mathrm{Fe/H}],[{\rm M/H}]).
\end{align}
We preprocess the data by rescaling positions by the galactocentric radius $r=\sqrt{x^2+y^2+z^2}$ as $\mathbf{x} \to {\rm asinh}(r/1~{\rm kpc}) \hat{\mathbf{x}}$
in order to reduce the dynamic range of stellar positions, which extend from the dense core to the diffuse halo at 250~$\rm kpc$. [Fe/H] is scaled as $\log_{10}(c-[{\rm Fe/H}])$ with $c=0.45$ for \texttt{h277} and $c=1.71$ for \texttt{m12i}; the difference in preprocessing is due to the higher metallicity of the latter galaxy.\footnote{If applied to a new hydrodynamical simulation, this hyperparameter should be chosen so that the range of metallicity is approximately $(-1,1)$.} For \texttt{h277}, the stellar ages take approximately $16,000$ distinct values each spaced out by roughly 0.84 Myrs. This feature is especially hard to learn due to bursty star formation resulting in strong high-frequency modes. To make this distribution easier to learn we preprocess the discrete ages by first smearing over the simulation timestep size with uniform noise. We then map the smeared age distribution to $\mathcal{U}(0,1)$ using a cumulative density function (CDF) transformation, and then finally mapping this scaled distribution to $\mathcal{N}(0,1)$ with an inverse CDF. To recover the discreteness of age during the generation, we floor the age to the simulation time step grid. All features are then standardized to mean of zero and standard deviation of one. \texttt{m12i} records continuous stellar ages so smearing is not necessary; the rest of the preprocessing steps are the same.

In the preprocessed feature space, we model the stellar distribution $p_1$ by constructing a continuous probability flow from a Gaussian base distribution $p_0=\mathcal{N}(\mathbf{0},\mathbf{I}_9)$. The flow is described by an ODE,
\begin{align}
    \frac{d\mathbf{X}_t}{dt} = \mathbf{F}(\mathbf{X}_t,t),
\end{align}
where $\mathbf{F}:\mathbb{R}^{9}\times[0,1]\rightarrow\mathbb{R}^{9}$ is a time-dependent vector field and $t$ is an auxiliary flow time. The vector field is constructed such that integrating the ODE from $t=0$ to $t=1$ transforms samples $\mathbf{X}_0$ drawn from $p_0$ into samples $\mathbf{X}_1$ distributed according to $p_1$. 

To learn the continuous transformation, we parameterize the vector field $\mathbf{F}(\mathbf{X}_t,t)$ with a neural network $\mathbf{F}_{\theta}(\mathbf{X}_t,t)$. Rather than training the model through maximum likelihood estimation, which requires solving the ODE during training \citep{2018arXiv180607366C}, CFM provides a computationally efficient training objective by directly regressing the neural network against an analytically specified conditional vector field~\citep[]{2022arXiv221002747L}. In this work, we adopt a linear interpolation between the base and target samples,
\begin{align}
    \mathbf{X}_t = (1-t)\mathbf{X}_0+t\mathbf{X}_1,
\end{align}
for which the corresponding conditional vector field is given by
\begin{align}
    \mathbf{u}_t(\mathbf{X}_t|\mathbf{X}_0,\mathbf{X}_1) = \mathbf{X}_1-\mathbf{X}_0.
\end{align}
Although the regression is performed against the conditional vector field, minimizing the following mean squared error loss recovers the marginal vector field $\mathbf{F}$ in the limit of infinite data and model capacity~\citep[]{2022arXiv221002747L,2022arXiv220903003L}:
\begin{align}
    \mathcal{L}_{\rm CFM}(\theta) = \mathbb{E}_{t,\mathbf{X}_0,\mathbf{X}_1}\left[\left\|\mathbf{F}_{\theta}(\mathbf{X}_t,t)-\mathbf{u}_t(\mathbf{X}_t|\mathbf{X}_0,\mathbf{X}_1)\right\|_2^2\right],
\end{align}
where $t\sim\mathcal{U}(0,1)$.

The neural network representing the vector field $\mathbf{F}_\theta$ is a residual network \citep{2016cvpr.confE...1H} of four blocks, each with three hidden layers of width 512 and SiLU activations \citep{2016arXiv160608415H,2017arXiv170203118E}, after a linear embedding of the input. The flow time has 16 Fourier features. To assist learning the narrow peaks of the bursts of star formation, the stellar age feature is assigned 64 Fourier frequencies. We train at a learning rate of $3\times 10^{-4}$ with cosine annealing \citep{2016arXiv160803983L}, no weight decay, and AdamW optimizer \citep{2017arXiv171105101L}. We use batches of 16,384 and 10,000 epochs, holding out 10\% of the dataset for validation. 

By learning the vector field in the joint feature space, our approach reconstructs the stellar distribution without explicitly prescribing local smoothing kernels. This follows the philosophy of \textsc{GalaxyFlow} \citep{2024MNRAS.533..143L} and differs from conventional stellar upsampling methods, such as those employed in \texttt{Galaxia}~\citep[]{2011ApJ...730....3S} and the Gaia DR2 and DR3 versions of \texttt{Ananke}~\citep[]{sandersonSyntheticGaiaSurveys2020a,nguyenSyntheticGaiaDR32023}, which rely on adaptive kernel smoothing with local smoothing scales estimated using the \texttt{EnBiD} \citep{2006MNRAS.373.1293S} or \texttt{EnLink} algorithms~\citep[]{2009ApJ...703.1061S}. To mitigate the oversmoothing of structures associated with stellar populations exhibiting distinct phase-space distributions, \texttt{Ananke} partitions stellar particles according to their ages and formation locations prior to density estimation. While this procedure accounts for differences in the kinematics of stellar populations, the reconstruction depends on the prescribed population boundaries, kernel geometry, and smoothing scales. In contrast, our CFM-based approach incorporates stellar population properties directly into the generative feature space, allowing the correlations between stellar phase-space coordinates, age, metallicity, and iron abundance $[{\rm Fe/H}]$ to be learned jointly without introducing predefined population boundaries or population-specific smoothing prescriptions.

\subsection{Generating Mock catalogs} 
\label{sec:upsampling}

After training, we generate new samples from the learned nine-dimensional stellar distribution by numerically integrating the learned vector field $\mathbf{F}_{\theta}(\mathbf{X}_t,t)$,
\begin{align}
    \label{eq:ode}
    \mathbf{X}_1 = \mathbf{X}_0 + \int_0^1 \mathbf{F}_{\theta}(\mathbf{X}_t,t)\,{\rm d}t,
\end{align}
where each initial state $\mathbf{X}_0$ is independently drawn from the base distribution. The ODE is solved using a fixed-step fourth-order Runge-Kutta solver, with a step size of 0.01.
We reverse any preprocessing to their original physical scales.
These samples are independently and identically distributed (iid) draws from the learned stellar distribution, which is expected to reproduce both the marginal distributions and the correlations among the stellar phase-space coordinates and population properties of the original simulation. We can therefore interpret these samples as individual ``stars'' drawn from the underlying distribution of simulated star particles and upsample them until we reach the desired number count. 

\begin{figure*}[tp]
    \centering
    \includegraphics[width=\linewidth]{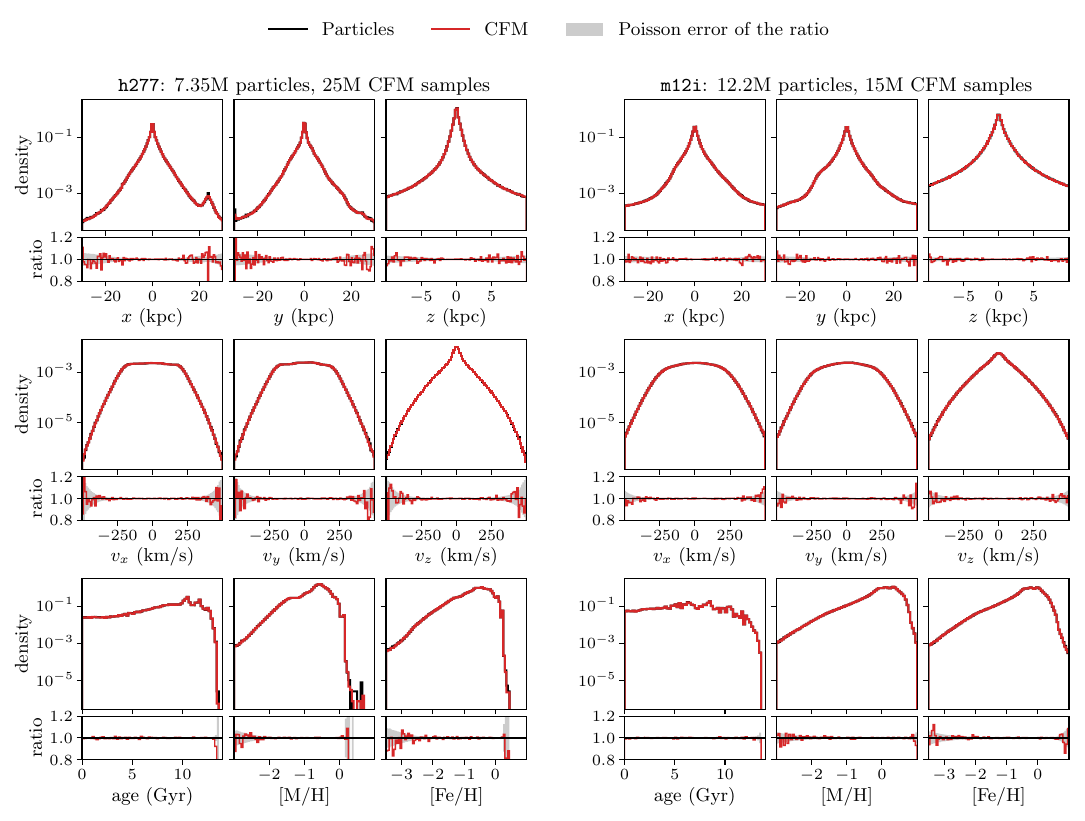}
    \caption{1D marginal distributions of the nine CFM features $\mathbf{X}$ for the star particles (black) and the CFM samples (red); \texttt{h277} on the left, \texttt{m12i} on the right, with the same axis ranges (one $y$ range per row). The number of particles and of CFM samples used for this comparison is given above each block. Below each panel is the ratio of the CFM to the particle distribution; the gray band around unity is the Poisson error of the ratio (particles and CFM samples added in quadrature).}
    \label{fig:training_diagnostics}
\end{figure*}

Fig.~\ref{fig:training_diagnostics} compares the one-dimensional marginal distributions of the CFM-generated stellar samples with those of the original stellar particles in each simulated galaxy for all nine components of $\mathbf{X}_1$. We find excellent agreement across several orders of magnitude in density for both \texttt{h277} and \texttt{m12i}. In particular, the CFM successfully reproduces the non-Gaussian tails of the phase-space distributions as well as the multimodal features of the stellar age distributions. The ratios between the generated and original distributions are close to unity over most of the feature space, with appreciable deviations primarily in the sparsely populated tails. These results demonstrate that the CFM accurately reproduces the marginal distributions of the stellar particles in both simulations.

We further investigate the fidelity of the learned flow in higher dimensional space using a two-sample classifier test \citep{Krause:2021ilc,Lim:2022nft}. We train a residual multilayer perceptron (MLP) to distinguish between flow samples and the simulation particles, given either positions only, velocities only, age and metallicities, positions and velocities combined, or all nine features. In all cases, the classifier returned a receiver operating characteristic (ROC) area-under-the-curve (AUC) within $0.500\pm0.001$, indicating that the classifier was incapable of distinguishing the flow output from the training data better than chance.

\subsection{Improving Sampling Efficiency} \label{sec:efficiency}

So far we have discussed how we can construct the synthetic galaxy before any observational selection criteria are applied. The most straightforward approach to generate a synthetic {\em Gaia} catalog of a galaxy would be to simply generate stars in sequence, counting the total mass of stars so created, and stopping once the total initially formed stellar mass of the simulated galaxy is reached. However, this is extremely computationally intensive. A single star requires $\sim 80~\mu$s to generate on an A100 GPU, so the ${\cal O}(10^{11})$ solutions to the flow ODE for a full upsampling of a galaxy would require $\sim 2200$ hours of GPU time. This is extremely inefficient if the goal is to generate a {\em Gaia} DR4 mock, which only contains a few$\times 10^9$ stars in total.

To efficiently generate stars which are sufficiently bright (observed magnitude $\leq 21$) to be included in the {\em Gaia} DR4mock catalog, we perform probabilistic rejection sampling in the latent space before solving the flow ODE. This requires estimating the probability that a given latent point generates a star satisfying the adopted magnitude and stellar survival criteria, after marginalizing over the initial stellar mass.

To learn this probability, we first generate 100 million stars (just $\sim 0.1$\% of the total Galaxy and $\sim 10$\% of a full {\it Gaia} mock catalog) iid from the flow matching network without any selection criteria or bias.  For each star with features $\mathbf{X}$, we calculate the visible fraction 
\begin{equation}
    \mathcal{V}(\mathbf{X}_1)
    =
    \int_{m_{\min}}^{m_{\max}}
    p_{\rm IMF}(m)
    \mathcal{S}(\mathbf{X}_1,m)
    \,{\rm d}m \in [0,1],
    \label{eq:visibility_fraction}
\end{equation}
where $m$ is the initial stellar mass, $p_{\rm IMF}(m)$ is the normalized initial mass function by number, and $\mathcal{S}(\mathbf{X},m)$ is a binary selection function defined as
\begin{equation}
    \mathcal{S}(\mathbf{X}_1,m) = \Theta_{\rm alive}(\mathbf{X}_1,m)\Theta\left[G(\mathbf{X}_1,m)\leq 21.1\right],
\end{equation}
where $\Theta[\cdot]$ denotes the Heaviside step function, which equals unity if the enclosed condition is satisfied and zero otherwise, and $\Theta_{\rm alive}(\mathbf{X}_1,m)$ indicates whether a star of initial mass $m$ survives to the present day given its age and metallicity.\footnote{For a star of iron content [Fe/H] and metallicity [M/H] sampled from the flow, this checks whether the IMF-sampled mass $m$ would imply the star has evolved off its CMD track in less time than the flow-sampled age $\tau$.} The visibility fraction therefore represents the probability that a star, given its sampled age, metallicity, and heliocentric distance, survives to the present day and satisfies the adopted magnitude cut after marginalizing over the IMF. We adopt a dust-free apparent magnitude limit of $G\leq 21.1$, rather than $G\leq 21$, to accommodate photometric uncertainties that may scatter stars across the final survey magnitude threshold. Dust extinction is neglected at this stage and is applied subsequently. This approach does not create binary or multiple-star systems.

From the initial $100$M latent space samples, we have a point-wise estimate of Eq.~\eqref{eq:visibility_fraction} in $\mathbf{X}_0$, by using the deterministic map between $\mathbf{X}_0$ and $\mathbf{X}_1$. This gives us labeled visibility fractions defined as $\mathcal{V}(\mathbf{X}_0|\mathbf{X}_1)$. However, we want a visibility function continuously defined in the latent space $\mathcal{V}(\mathbf{X}_0)$ so that we can reject in the latent space directly, and avoid the costly step of solving Eq.~\eqref{eq:ode}. We can learn to interpolate this latent-space visibility function using the following trick: we train a binary classifier $C_\phi({\mathbf X}_0)$ to distinguish between unweighted samples from the latent space and samples weighted by $\mathcal{V}(\mathbf{X}_0|\mathbf{X}_1)$. In the limit of Neyman-Pearson optimality, the classifier will approach the likelihood ratio, which is the desired interpolation of the latent-space visibility function:
\begin{align}
    \mathcal{V}_\phi(\mathbf{X}_0) = \frac{C_\phi(\mathbf{X}_0)}{1- C_\phi(\mathbf{X}_0)} \;.
\end{align}

The neural network is an MLP with GELU activations \citep{2016arXiv160608415H}, mapping the nine-dimensional latent coordinates $\mathbf{X}_0$ to a scalar output. The MLP consists of six hidden layers of width 512 for \texttt{h277} (four layers of 256 for \texttt{m12i}), followed by a sigmoid output activation that constrains the predicted visibility fraction $\mathcal{V}_\phi(\mathbf{X}_0)$ to the interval $[0,1]$. The 100 million samples are divided into training and validation sets with a 90\%/10\% split. We minimize the binary cross-entropy loss by using the AdamW optimizer with an initial learning rate of $10^{-3}$, a cosine learning rate decay, and a batch size of 65,536.

\begin{figure*}[tp]
    \centering
    \includegraphics[width=0.5\linewidth]{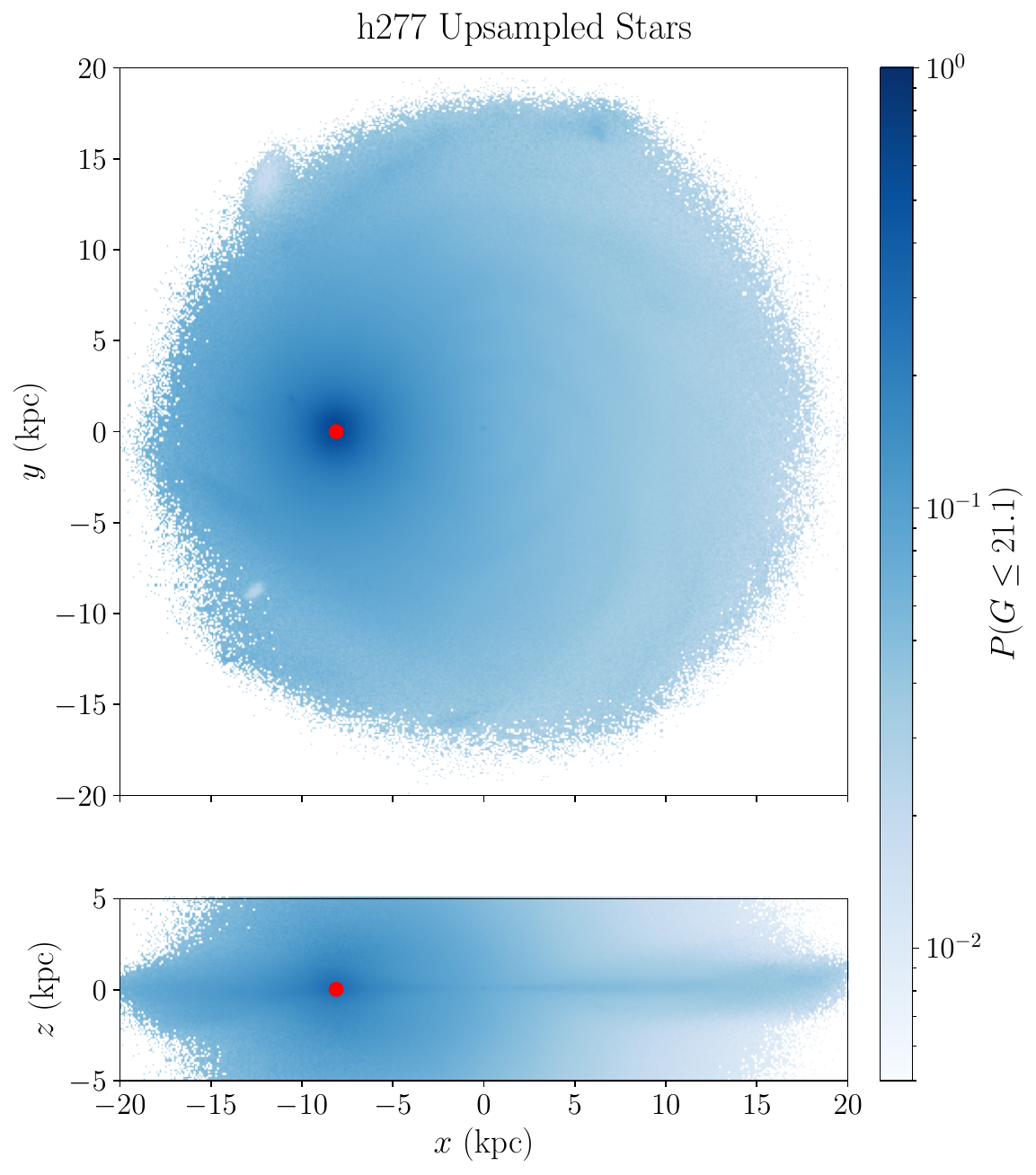}\includegraphics[width=0.5\linewidth]{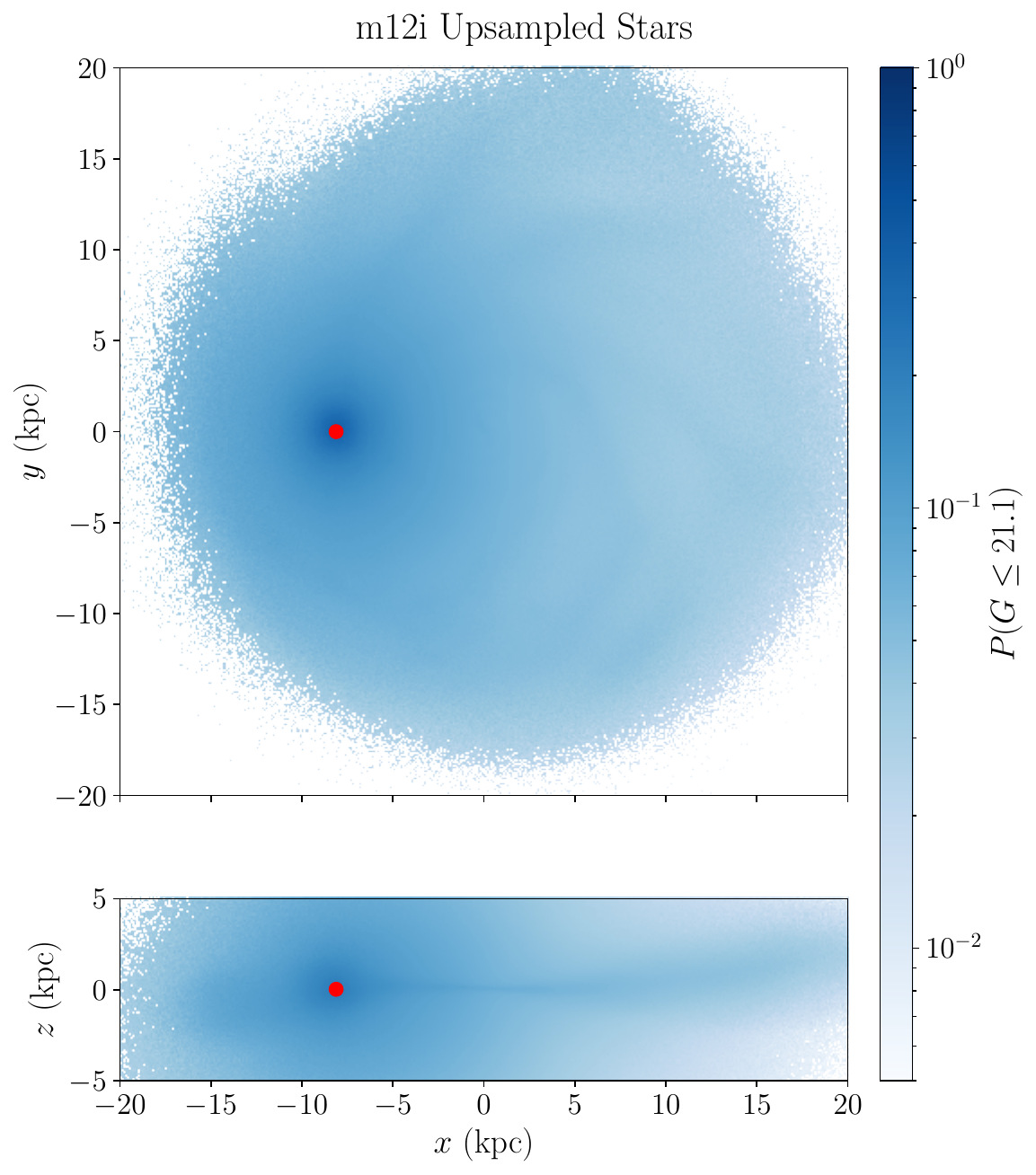}
    \caption{Left: The mean visible fraction $\mathcal{V}$ -- that a star is alive and brighter than magnitude 21.1 (and thus visible in the {\em Gaia} DR4, with a buffer of 0.1 mag) -- of the stars born in each pixel from 100M unbiased flow samples in the \texttt{h277} upsampled galaxy as a function of position in Galactocentric coordinates. The assumed Solar location is indicated with a red dot. Right: As left, for the \texttt{m12i} galaxy.}
    \label{fig:visibility}
\end{figure*}

Once the network is trained, we then draw iid points in the Gaussian latent space. We accept a point with probability $p = {\rm min}[1,c\times {\mathcal{V}_\phi}]$, with a buffer of $c=1.2$ in order to correct for mismodeling of the function $\mathcal{V}(\mathbf{X}_0)$. After the ODE, each point is kept with probability ${\rm min}(1,\mathcal{V}_\phi/p)$, and its stellar mass is drawn from the IMF with a minimum mass set by the visibility requirement at its location. This thinning ensures that the retained stars follow the visibility density exactly, save where $\mathcal{V}> c\times \mathcal{V}_\phi$, which are under-represented. This affects $0.012\%$ of stars in \texttt{h277} and $0.067\%$ of \texttt{m12i}. Overall, 9.2\% (8.0\%) of the latent space stars in \texttt{h277} (\texttt{m12i}) are passed through the entire ODE.
In Fig.~\ref{fig:visibility}, we show the visibility function in position space (averaging over sampled age and metallicities).

\section{StarBrush} \label{sec:realism}

To turn upsampled stars into a mock {\em Gaia} catalog, stellar properties including mass must be consistently generated for each star and then observational effects applied. We describe the first step in Section~\ref{sec:evolution}. The latter effects are primarily the extinction due to dust (addressed in Section~\ref{sec:dust}) and measurement errors (Section~\ref{sec:errors}). After these effects are included, 
we impose the survey selection $3 \leq G \leq 21$ on the result. The dust-free, extinguished, and observed quantities of every star are stored separately. Our pipeline follows the codes of \texttt{Ananke}~\citep[]{sandersonSyntheticGaiaSurveys2020a,nguyenSyntheticGaiaDR32023} and \texttt{Galaxia}~\citep[]{2011ApJ...730....3S}, but is implemented in Python with \texttt{Galaxia}'s kernel density-based upsampling scheme decoupled from the pipeline. \textsc{StarBrush's} modular design allows for interchangeable upsampling methods, isochrones, IMFs, dust extinction models, and observational error models, facilitating its application to different simulations and observational surveys.

\subsection{Stellar Evolution} \label{sec:evolution}

We account for stellar evolution using stellar isochrones, which describe the properties of a stellar population of a given age and chemical composition. For each generated star, the isochrones provide its present-day mass, evolutionary stage, effective temperature, luminosity, surface gravity, and photometric magnitudes. 
Our default isochrone treatment covers a wide range of stellar populations, making the resulting mock observations suitable for a broad range of applications.
These include the use of metal-poor stellar populations as kinematic tracers of dark matter~\citep[]{Herzog-Arbeitman:2017fte,Herzog-Arbeitman:2017zbm,Necib:2018iwb,Necib:2018igl,Huang:2026hdx} and the reconstruction of the Galactic assembly history~\citep[]{2018MNRAS.478..611B,2018Natur.563...85H,2019MNRAS.488.1235M,2020MNRAS.497L...7S,2021MNRAS.508.1509F,2024A&A...692A.131G}. Metal-rich stellar populations are of particular interest in studies of radial migration and the formation history of the Galactic disk~\citep[]{2015MNRAS.447.3526K,2015ApJ...808..132H,2016ApJ...818L...6L,2024MNRAS.533..538L}, as well as the dynamical structure of the Galactic bulge and bar~\citep[]{2017MNRAS.470.1233P,2018ARA&A..56..223B}. More generally, we aim to better accommodate comparisons with observational studies of Galactic chemodynamics~\citep[]{2020MNRAS.493.2952H,2023A&A...677A..74D}. We note, however, that the adopted isochrones may not reproduce the stellar evolution prescriptions employed in the original hydrodynamical simulations. The treatment of stellar rotation, mass loss, and late stages of stellar evolution can affect the predicted luminosity function and hence the composition of magnitude-limited stellar samples~\citep[]{sandersonSyntheticGaiaSurveys2020a,2016ApJ...823..102C,2017ApJ...835...77M,2026ApJS..283...64D}. Users interested in particular stellar populations or evolutionary stages may therefore wish to incorporate alternative isochrone libraries into our pipeline.

While our package supports different choices of isochrone libraries, the default uses the PAdova and TRieste Stellar Evolution Code (PARSEC~v1.2S)~\citep[]{2012MNRAS.427..127B,2014MNRAS.444.2525C,2014MNRAS.445.4287T,2015MNRAS.452.1068C,2017ApJ...835...77M} as our primary isochrone library and supplements it with the MESA Isochrones and Stellar Tracks (MIST~v2.5 with $\texttt{vvcrit}=0$)~\citep[]{2016ApJS..222....8D,2016ApJ...823..102C} to extend its metallicity coverage. The isochrones are selected based on the stellar age and total metallicity, $[\mathrm{M/H}] = \log_{10}(Z/Z_\odot)$, where $Z_\odot = 0.0152$. The PARSEC grid is read at the nearest node in the range $-2.18 \leq [{\rm M/H}] \leq 0.30$ and ages less than 12.6~Gyr. Extending the metallicity and age coverage allows us to model stellar populations beyond the PARSEC grid without assigning identical boundary isochrones to stars of different metallicities. 

The two libraries are matched at fixed $\log g$, using the corresponding equivalent evolutionary point (EEP)~\citep[]{2016ApJS..222....8D} in MIST. The extended isochrones are constructed as
\begin{equation}
    Q(\boldsymbol{\theta}) =
    Q_\mathrm{PARSEC}(\boldsymbol{\theta}_\mathrm{n})
    + Q_\mathrm{MIST}(\tilde{\boldsymbol{\theta}},e)
    - Q_\mathrm{MIST}(\boldsymbol{\theta}_\mathrm{n},e),
    \label{eq:isochrone stitching}
\end{equation}
where $Q \in \{\log T_\mathrm{eff}, G, G_\mathrm{BP}, G_\mathrm{RP}, M_\mathrm{init}\}$, $\boldsymbol{\theta}_\mathrm{n}$ denotes the nearest PARSEC grid node, and $e$ is the corresponding MIST equivalent evolutionary point. The PARSEC quantities are evaluated at the nearest grid node, while the MIST quantities are obtained by interpolation. Here, $\tilde{\boldsymbol{\theta}}$ takes the true stellar value along the out-of-range coordinate and retains the PARSEC grid node value along the remaining coordinate. Note that gaps in the PARSEC metallicity nodes result in diagonal ``stripes'' in the result color-magnitude diagrams.

\begin{figure*}[tp]
    \centering
    \includegraphics[width=\linewidth]{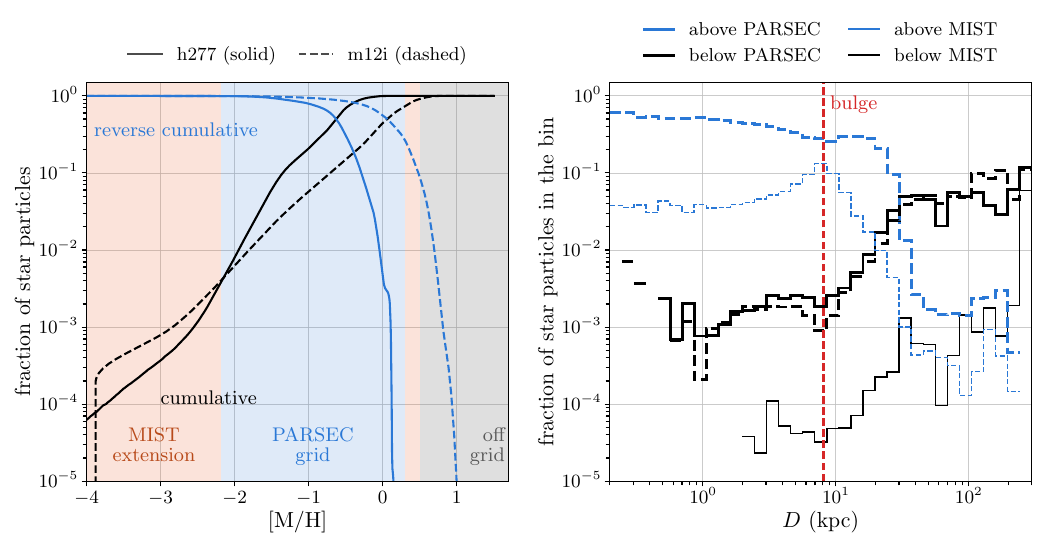}
    \caption{Metallicity coverage of the isochrone grids for \texttt{h277} (solid) and \texttt{m12i} (dashed). Left: cumulative (black) and reverse-cumulative (blue) distributions of the star particles' $[\mathrm{M/H}]$, with the ranges covered by the PARSEC grid (blue), the MIST extension (pink) and neither (gray). Right: fraction of the star particles in each bin of heliocentric distance $D$ above (blue) or below (black) the PARSEC grid (thick) and the MIST extension (thin); the red dashed line marks the distance of the Galactic center.}
    \label{fig:isochrone}
\end{figure*}

Fig.~\ref{fig:isochrone} illustrates the coverage of the combined isochrone grid for the upsampled stellar populations of \texttt{h277} and \texttt{m12i}. While the PARSEC grid covers nearly all stellar particles in \texttt{h277}, with only $0.38\%$ falling below its lower metallicity boundary, a substantial fraction of the stellar particles in \texttt{m12i} lie outside the grid, with $0.40\%$ below and $27\%$ above its metallicity range. Incorporating MIST reduces the fraction of stellar particles outside the isochrone grid in \texttt{m12i} from $27.4\%$ to $8.8\%$. The extension is particularly relevant for the Galactic bulge, where $30$--$60\%$ of the stellar particles in individual distance bins exceed the upper metallicity boundary of PARSEC, as well as for metal-poor populations in the distant halo. For stars outside the combined grid, we adopt the isochrone at the nearest metallicity boundary. Note that, unlike Fig.~4 of \citet{sandersonSyntheticGaiaSurveys2020a}, we characterize the grid coverage in terms of $[\mathrm{M/H}]$ rather than $[\mathrm{Fe/H}]$. For the $\alpha$-enhanced stellar population in \texttt{m12i}, the latter is approximately $0.34$~dex lower, such that only $4.4\%$ of its stellar particles exceed the upper PARSEC metallicity boundary when evaluated in terms of $[\mathrm{Fe/H}]$.

The formed stellar mass of the \texttt{h277} (\texttt{m12i}) simulation is $5.88\times 10^{10}\,M_\odot$ ($1.14 \times 10^{11}\,M_\odot$), which would result in approximately $1.28 \times 10^{11}$ ($1.89 \times 10^{11}$) individual stars without the {\em Gaia} visibility requirement. After selecting stars in the latent space, running the passing stars through the flow ODE, and finally using ischrones to paint on masses, we select those stars brighter than magnitude 21.1. There are 9,827,053,280 resulting stars in our upsampled dataset (13,030,586,946 for \texttt{m12i}). This is much larger than the expected two billion stars in the {\em Gaia} DR4, as we have not applied extinction and reddening from dust. We show the distribution of these upsampled stars in Figs.~\ref{fig:nbody_mass_density}, \ref{fig:nbody_skymaps}, \ref{fig:nbody_velocities}, \ref{fig:nbody_colormag}, and \ref{fig:nbody_agemetal} next to the original simulation star particles for ease of comparison. Note that the magnitudes and colors of the star particles in Fig.~\ref{fig:nbody_colormag} are per-particle, while the upsampled results are per-star. 

\subsection{Dust extinction} \label{sec:dust}

The particular lanes and regions of which are significantly obscured by dust within the Milky Way  strongly constrain the regions of the Galaxy which {\em Gaia} or other telescopes can observe. Therefore, while the kinematics and stellar populations of the upsampled stars must reflect the particular properties of their simulated parent galaxy, we chose to apply a dust map from the Milky Way itself rather than using one derived from the simulation. We refer to \citet{sandersonSyntheticGaiaSurveys2020a,Kapoor_2021,Choban_2022,Barrientos_Acevedo_2023} if one is interested in a self-consistent dust map from the simulated galaxy. 

We redden both galaxies with the three-dimensional dust distribution of the Milky Way, evaluated at each star's Galactic coordinates $(\ell,b)$ and heliocentric distance $d$ as seen from the mock solar location. The reddening is taken from the all-sky three-dimensional dust map of~\citet{Wang:2025}. The map gives the cumulative reddening $E(d)$ as a function of distance in each direction on the sky. It is stored on HEALPix~\citep{Gorski:2004by} pixels of $3.4'$ ($N_{\rm side}=1024$), and neighboring pixels share one profile in blocks of $3.4'$ to $55'$. Each galactic coordinate also gives the largest distance $d_{\max}$ to which its profile is constrained by stars. We evaluate the profile at each star's true $(\ell,b,d)$ and use its central value directly as the color excess $E \equiv E(440-550)$ of the median Milky Way extinction curve in~\citet{Zhang:2024}. 

The distance $d_{\max}$ has a median of 16~kpc over the sky. It goes below 5~kpc on $2.4\%$ of the sky and down to 0.2~kpc near the disk. Beyond $d_{\max}$ we continue each sightline with the growth of the Combined19 map, which is assembled with the \texttt{mwdust} package~\citep{Bovy:2016} from the three-dimensional maps of~\citet{Marshall:2006df,Green:2019,Drimmel:2003he} and covers the whole sky out to 60~kpc. Writing $E_{\rm W}$ for the reddening of~\citet{Wang:2025} and $A_0^{\rm C19}$ for the extinction provided in Combined19's dust maps, the reddening of our stitched model is
\begin{align}
    E(\ell,b,d) =
    \begin{cases}
        E_{\rm W}(\ell,b,d), & d \leq d_{\max}, \\[4pt]
        \begin{aligned}
        &E_{\rm W}(\ell,b,d_{\max}) \\
        &+ \dfrac{1}{R_0}\max\!\left[0,\; A_0^{\rm C19}(\ell,b,d)\right. \\
        &\qquad\left. - A_0^{\rm C19}(\ell,b,d_{\max})\right],
        \end{aligned} & d > d_{\max},
    \end{cases}
    \label{eq:dust_stitch}
\end{align}
where $R_0 = A_0/E = 2.839$ is the ratio of the extinction at 541.4~nm to $E(440-550)$ on this extinction curve, and $A_0^{\rm C19}$ is the extinction in the Landolt $V$ band returned by \texttt{mwdust}, with the extinction coefficients of~\citet{Schlafly:2010dz}, which we take as $A_0$. Of the \texttt{h277} stars in the survey with dust, $15\%$ lie beyond $d_{\max}$ of their sightline.

\begin{figure*}[tp]
\centering
    \includegraphics[width=0.85\textwidth]{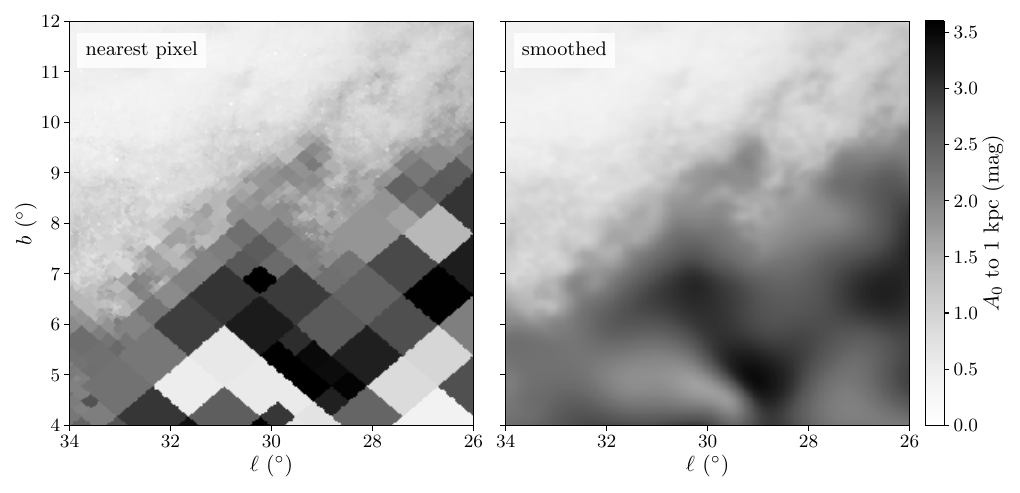}
\caption{The adaptive angular smoothing of the dust map: $A_0$ out to 1~kpc on an $8^\circ\times8^\circ$ patch centered at $(\ell,b)=(30^\circ,8^\circ)$, in $1.5'$ pixels, with $\ell$ increasing to the left. Left: read at the nearest $N_{\rm side}=1024$ pixel of the map of~\citet{Wang:2025}, where the edges of the blocks of pixels that share one reddening profile appear as diamond-shaped steps in the lower half. Right: after the adaptive smoothing. Both panels share one linear color scale.
}\label{fig:dust_smoothing}
\end{figure*}

\begin{figure*}[tp]
\centering
    \includegraphics[width=0.7\textwidth]{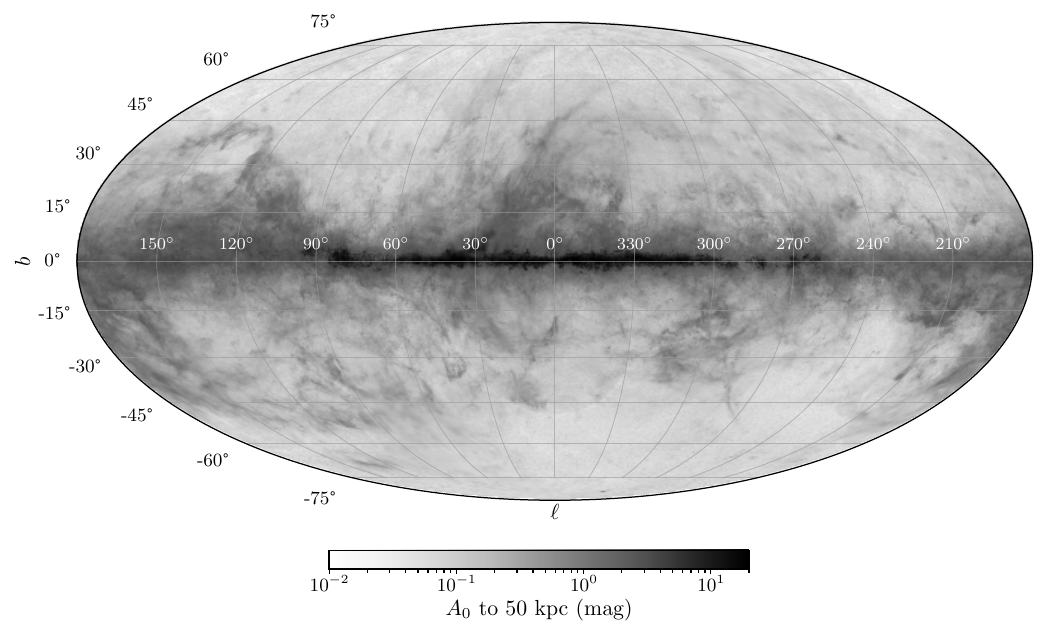}
\caption{Extinction $A_0$ at 541.4~nm accumulated out to 50~kpc, i.e., through the whole Galaxy, in the dust model applied to both catalogs: the map of~\citet{Wang:2025} out to the distance $d_{\max}$ to which each sightline is constrained, continued with the growth of Combined19 \citep{Bovy:2016} beyond it (Eq.~\ref{eq:dust_stitch}), and smoothed on the sky with a Gaussian kernel whose width follows the block size of the map. Mollweide projection in Galactic coordinates with $\ell=0$ at the center and $\ell$ increasing to the left, in $0.1^\circ$ pixels.
}\label{fig:dust_map}
\end{figure*}

To prevent sharp edges in the phase space distribution due to pixelation of the dust map, we smooth the stitched map on the sky, separately at each of 321 distances spaced uniformly in distance modulus from $d=40$~pc to 63~kpc. 
Each $N_{\rm side}=1024$ pixel spreads its reddening with a Gaussian kernel whose width is half the size of its block, with a floor of $2'$. These widths are themselves smoothed over the sky with a $10'$ Gaussian, and range from $2'$ to $27.5'$ with a median of $6.2'$. The smoothed reddening in each direction is the kernel-weighted average of the surrounding pixels, normalized so that a uniform map stays uniform. We compute both sums in harmonic space with \texttt{healpy}~\citep{Zonca:2019vzt}, approximating the kernel of varying width by interpolation between 11 Gaussians of fixed width from $2'$ to $27.5'$, and take a running maximum along each line of sight so that the reddening does not decrease with distance. The reddening of each star is interpolated from the smoothed table bilinearly on the sphere and linearly in distance modulus. Fig.~\ref{fig:dust_smoothing} shows the extinction before and after smoothing on an $8^\circ\times8^\circ$ patch at $(\ell,b)=(30^\circ,8^\circ)$. Fig.~\ref{fig:dust_map} shows the extinction out to 50~kpc in the final dust model over the whole sky. The smoothed dust maps prevent the machine learning algorithms trained on the synthetic survey from learning spurious structures from sharp lines sculpted in star counts by the dust.

From this smoothed map, we compute the extinctions $A_G$, $A_{BP}$, and $A_{RP}$ in the \textit{Gaia} DR3 passbands \citep{2021A&A...649A...3R} of every star from its reddening $E$, effective temperature $T_{\rm eff}$, and surface gravity $\log g$, the latter two from the isochrone used to paint it. We use the \texttt{XP\_Extinction\_Toolkit} of~\citet{Zhang:2024}, which applies the median Milky Way extinction curve measured from {\em Gaia} XP spectra to BOSZ model spectra \citep{2017AJ....153..234B} and integrates the extinguished spectra over the {\em Gaia} DR3 passbands. We tabulate the toolkit once on its own grid in $T_{\rm eff}$ and $\log g$ and on a grid in $E$ from 0 to 8 and interpolate the table at the nearest $\log g$ node, and bilinearly in $T_{\rm eff}$ and $E$. 
The grid spans $3750 \leq T_{\rm eff} \leq 6000$~K for $\log g \leq 2.5$ and $3750 \leq T_{\rm eff} \leq 19500$~K for $\log g > 2.5$. Stars outside it, mostly M dwarfs cooler than 3750~K ($3.2\%$ of the \texttt{h277} stars in the survey with dust), are given the extinction at the nearest edge. Stars with $E > 8$ ($A_0 > 22.7$~mag) lie beyond the table and are excluded from the catalogs with dust. In \texttt{h277} these are $5\times10^6$ stars, or $0.05\%$ of the dust-free catalog.

The extinguished apparent magnitudes are $G = G_0 + A_G$, $G_{BP} = G_{BP,0} + A_{BP}$, and $G_{RP} = G_{RP,0} + A_{RP}$, where the subscript 0 denotes the dust-free values, and $G_{RVS}$ is computed from the extinguished $G$ and $G_{RP}$ with the relation of~\citet{Sartoretti:2022iro}. Dust is applied to the stars generated with dust-free $G_0 \le 21.1$, without new samples from the flow, and a star is in the survey with dust if $3 \le G \le 21$. For \texttt{h277}, $2.65\times10^9$ of the $9.39\times10^9$ stars with dust-free $3\le G_0\le 21$ ($28\%$) remain in the survey with dust. For \texttt{m12i}, $4.88 \times 10^9$ of the original $13.03\times 10^{9}$ (37.5\%) remain. 

\begin{figure}[htp]
\centering
    \includegraphics[width=0.46\textwidth]{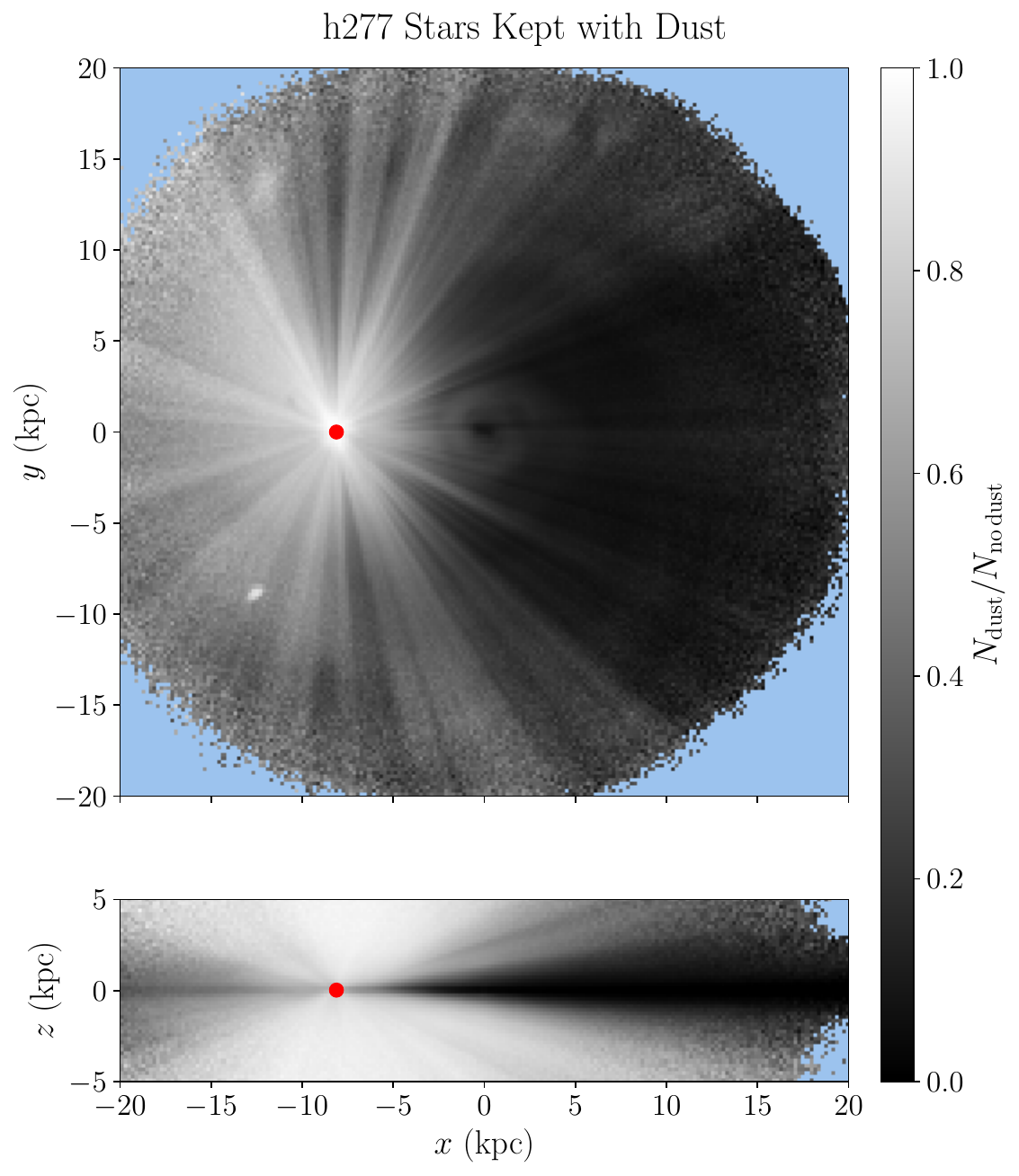}
    
\includegraphics[width=0.46\textwidth]{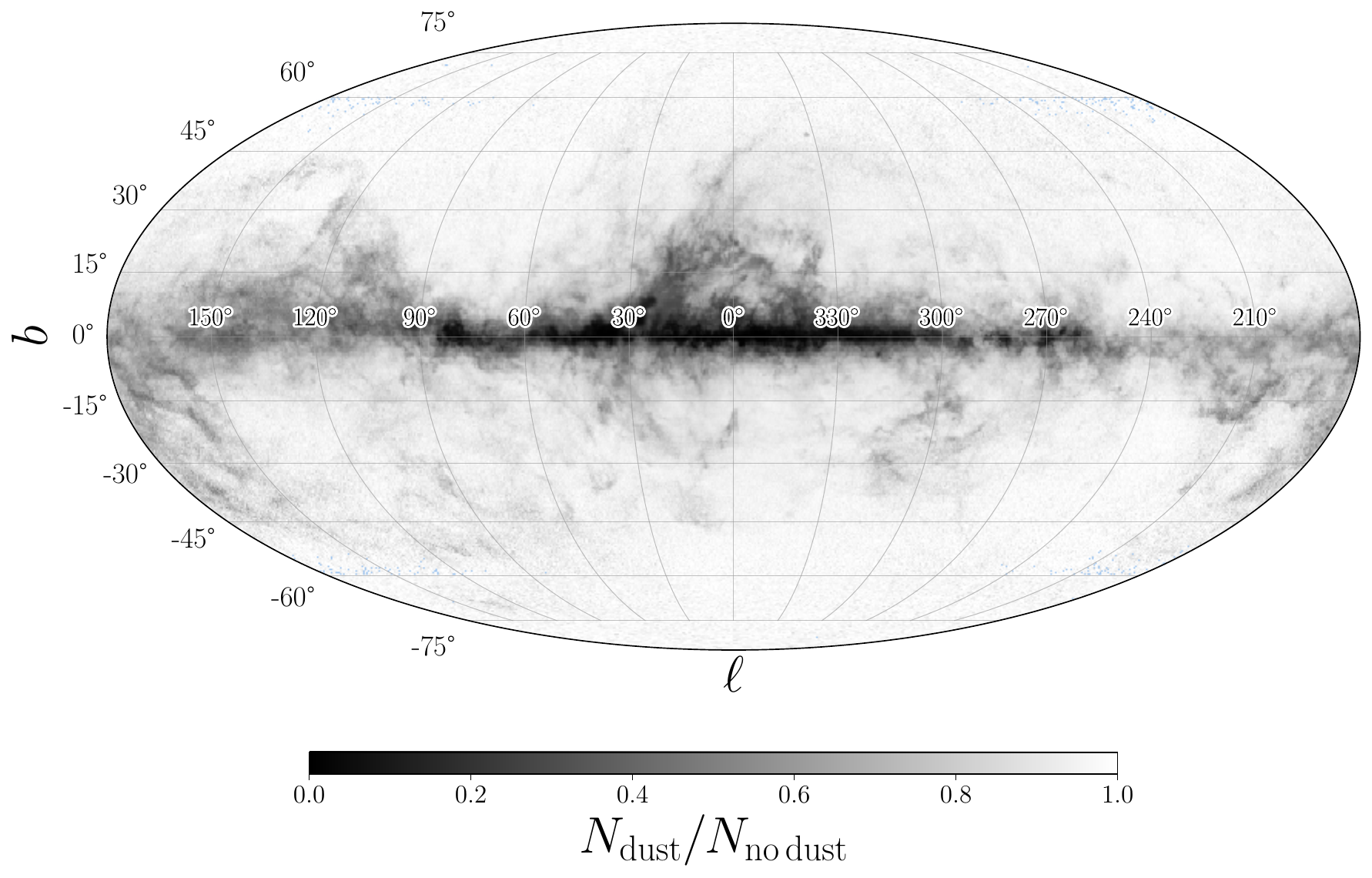}
\caption{Fraction $N_{\rm dust}/N_{\rm no\,dust}$ of the \texttt{h277} stars of the dust-free survey ($3 \leq G_0 \leq 21$) that remain in the survey after extinction ($3 \leq G_0 + A_G \leq 21$), by true position. Top: face-on (all $z$) and edge-on (all $y$) projections in 0.2~kpc bins; the red dot marks the observer. Bottom: the sky in Galactic coordinates as seen from the observer, in $0.5^\circ$ pixels that are merged in $\ell$ toward the poles to keep roughly equal areas. White: no star is lost; black: every star is lost; light blue: fewer than 25 dust-free survey stars in the subsample. Computed from every 20th of the 1284 chunks of the catalog (each chunk an independent sample from the flow).
}\label{fig:dust_fraction}
\end{figure}

Fig.~\ref{fig:dust_fraction} shows the fraction of the dust-free survey stars of \texttt{h277} that remain in the survey with dust, by position. At $|b|\geq 30^\circ$, $94\%$ of the stars remain, at $5^\circ\leq|b|<30^\circ$, $67\%$, and at $|b|<5^\circ$, which contains $77\%$ of the dust-free survey stars, $16\%$ of the stars remain.

\begin{figure*}[tp]
\centering
    \includegraphics[width=0.46\textwidth]{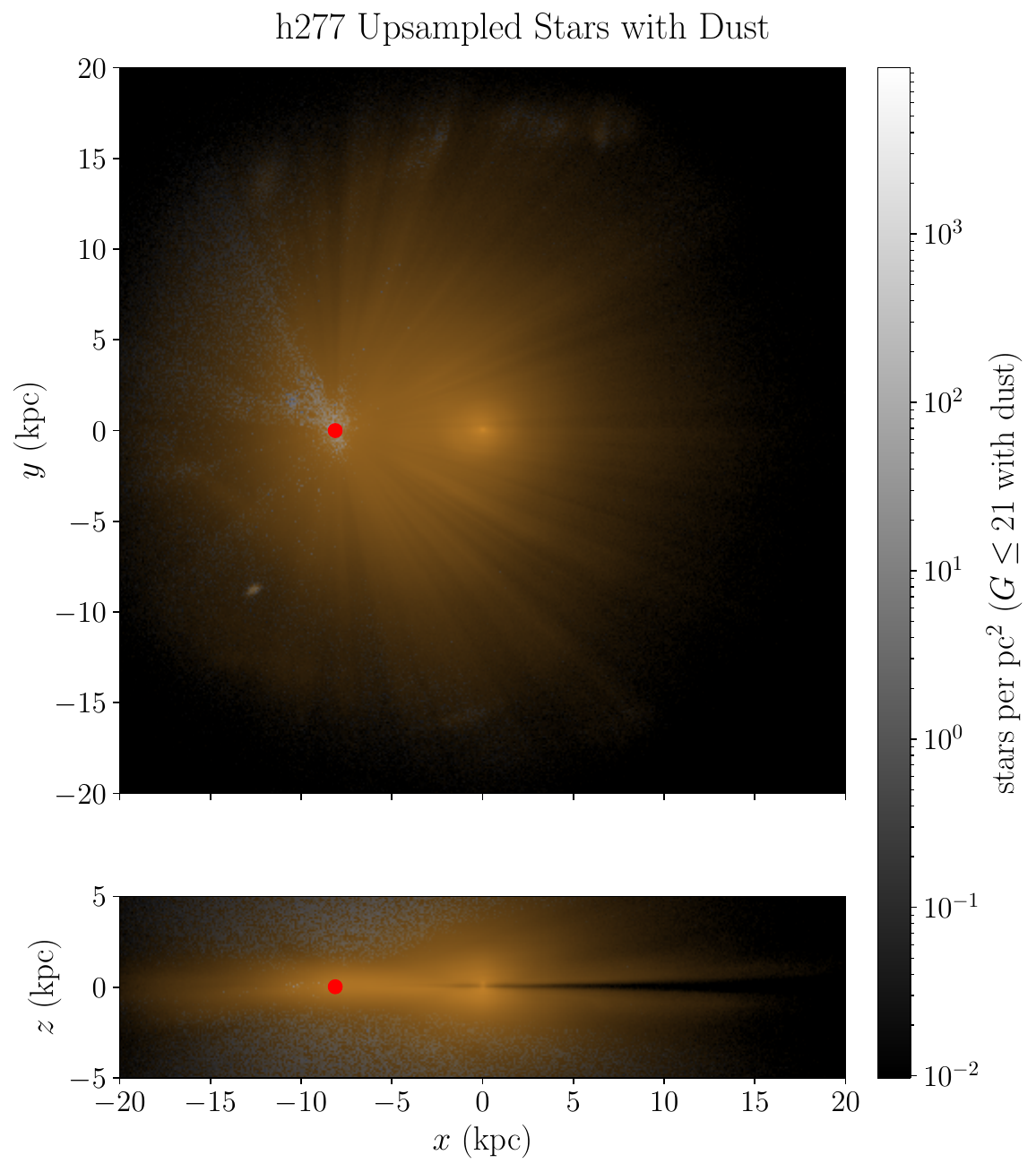}\includegraphics[width=0.46\textwidth]{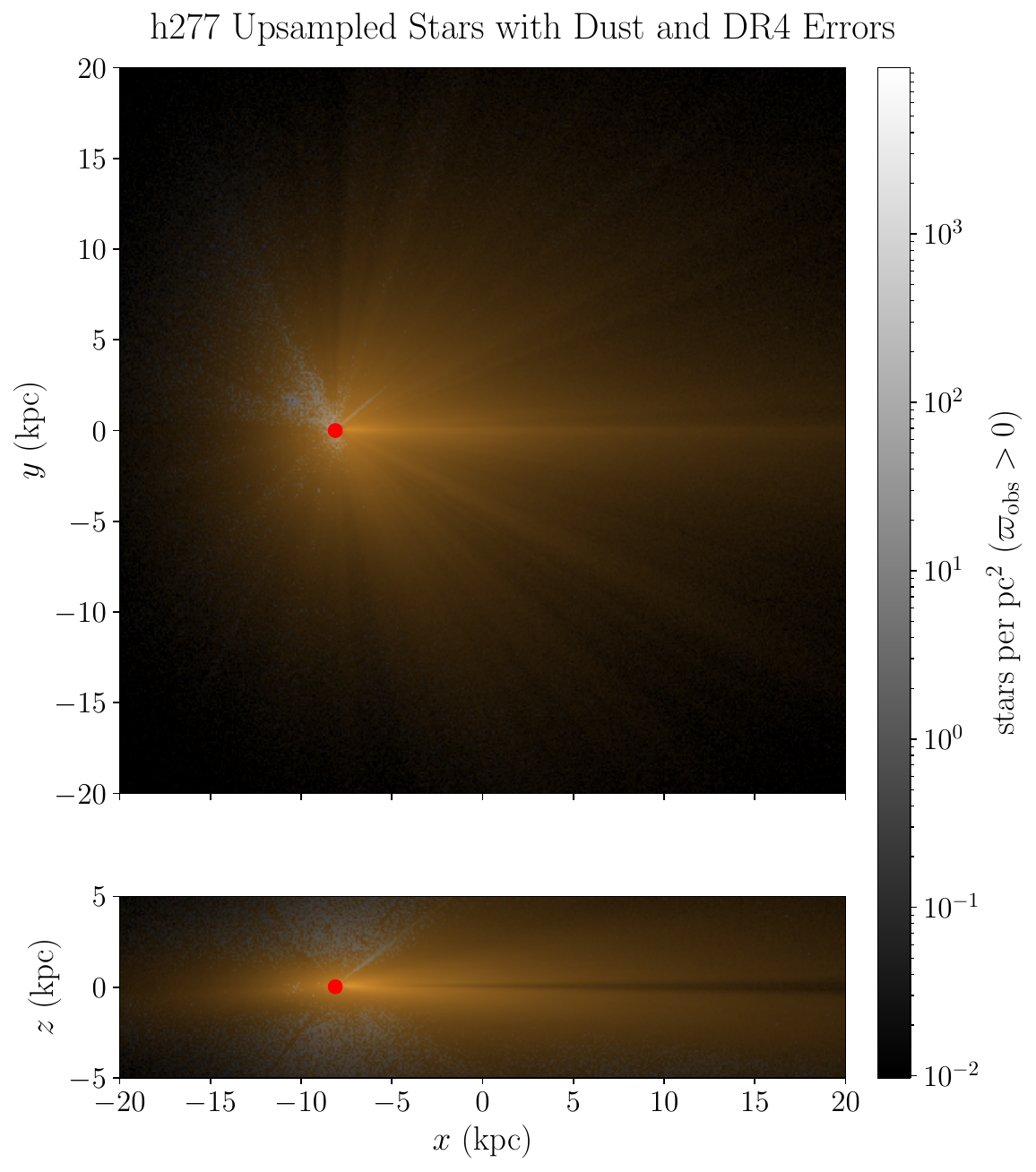}

    \includegraphics[width=0.46\textwidth]{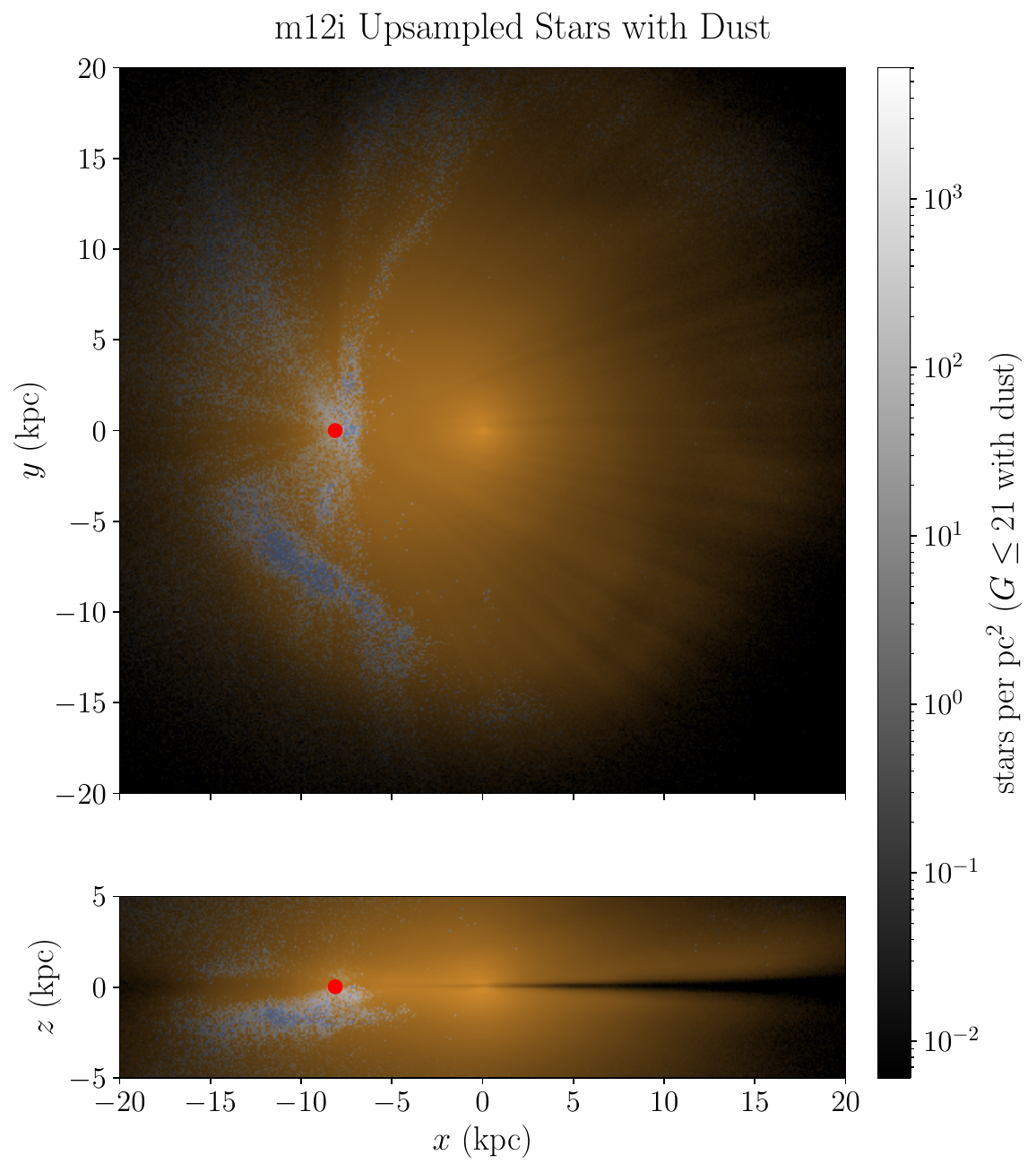}\includegraphics[width=0.46\textwidth]{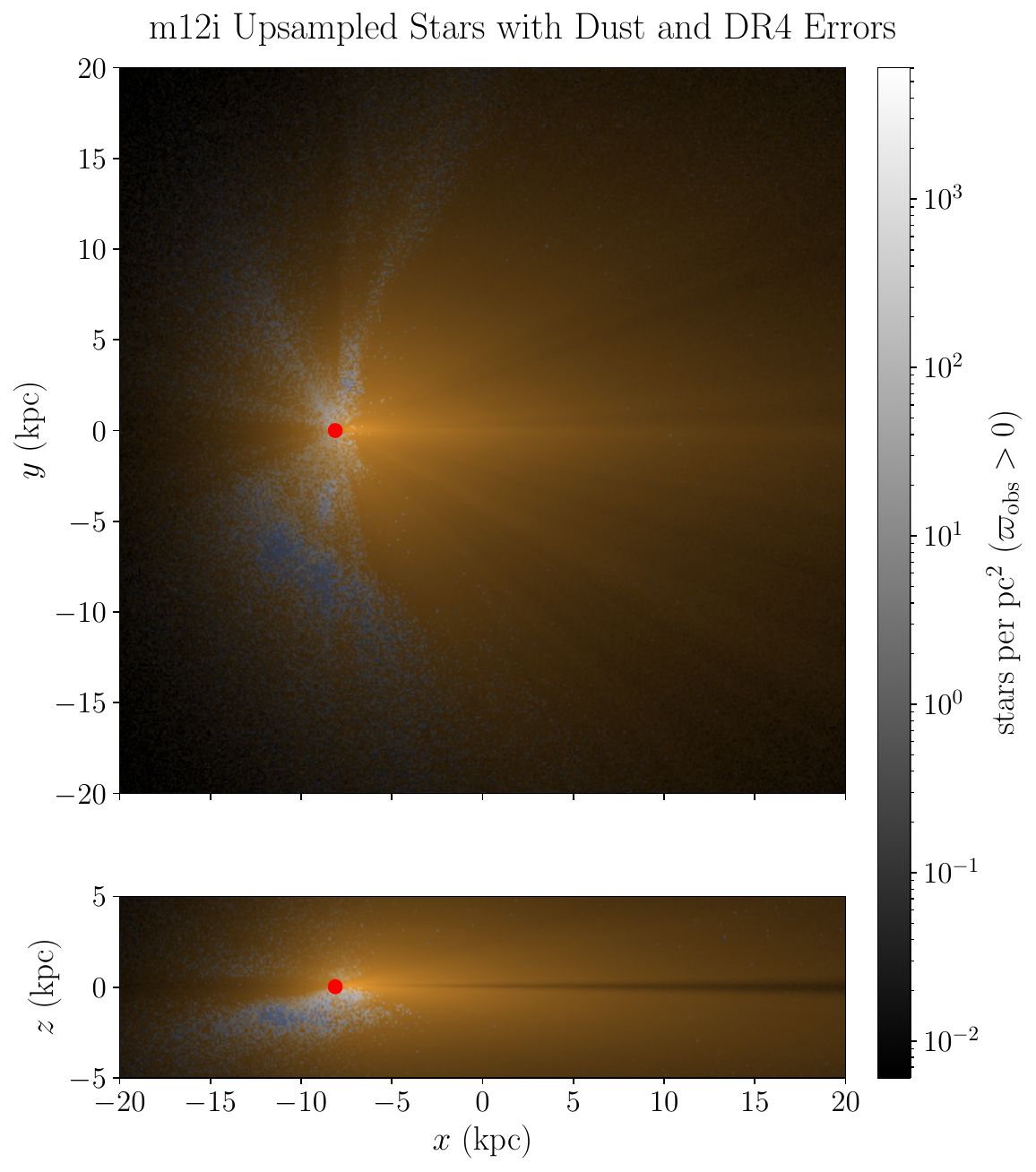}
    
\caption{Projected star count per square parsec in the face-on and edge-on planes of the simulated galaxy \texttt{h277} (top) and \texttt{m12i} (bottom) for the upsampled stars with dust extinction and without errors (left panels) and the measured positions (requiring $\varpi > 0$) with both dust extinction and measurement errors (right panels). The red dot indicates the assumed Solar location. Plot intensity and color scheme is as in Fig.~\ref{fig:nbody_mass_density}.
}\label{fig:dust_mass_density}
\end{figure*}

\begin{figure*}[tp]
\centering
    \includegraphics[width=0.46\textwidth]{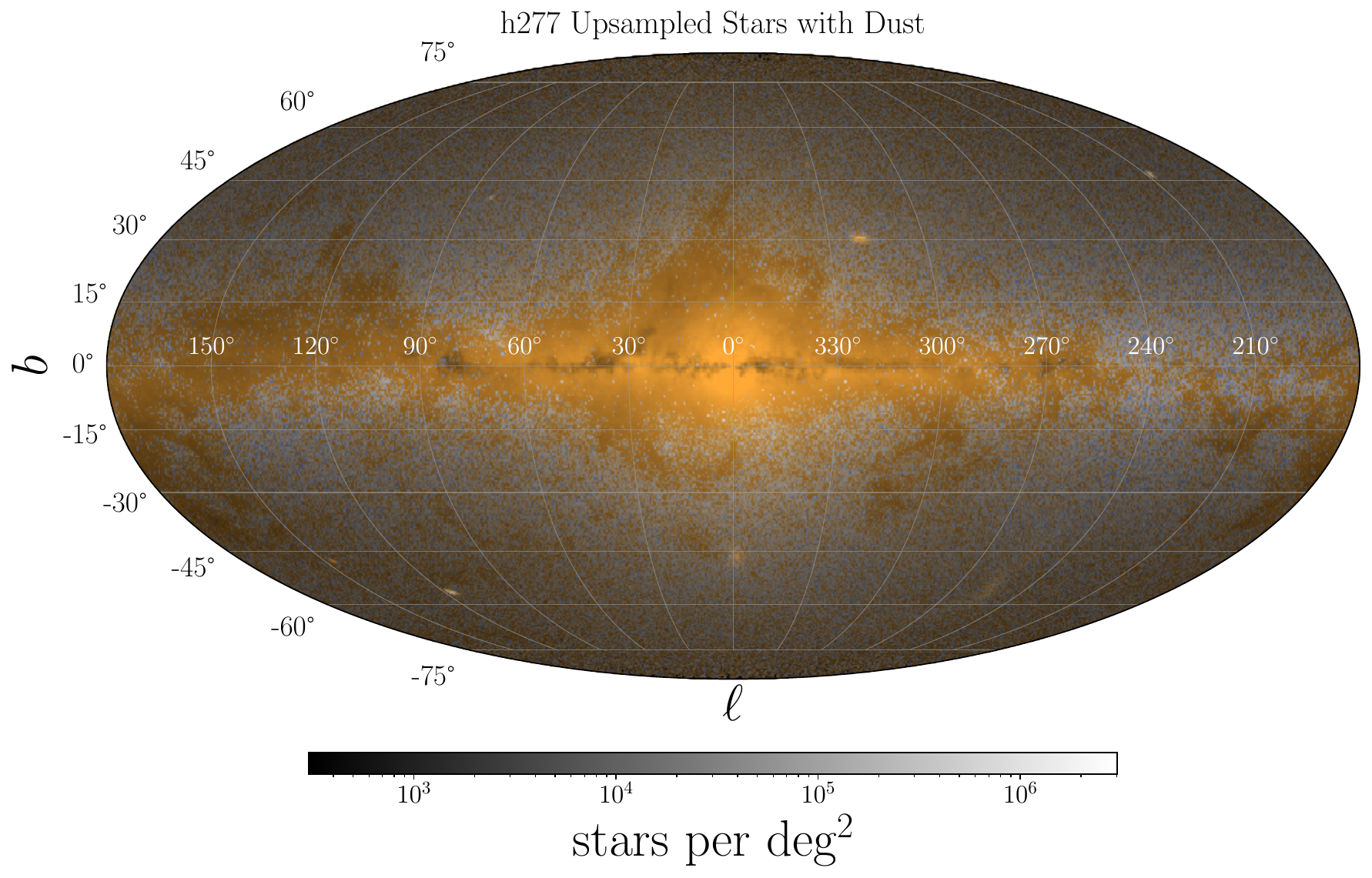}\includegraphics[width=0.46\textwidth]{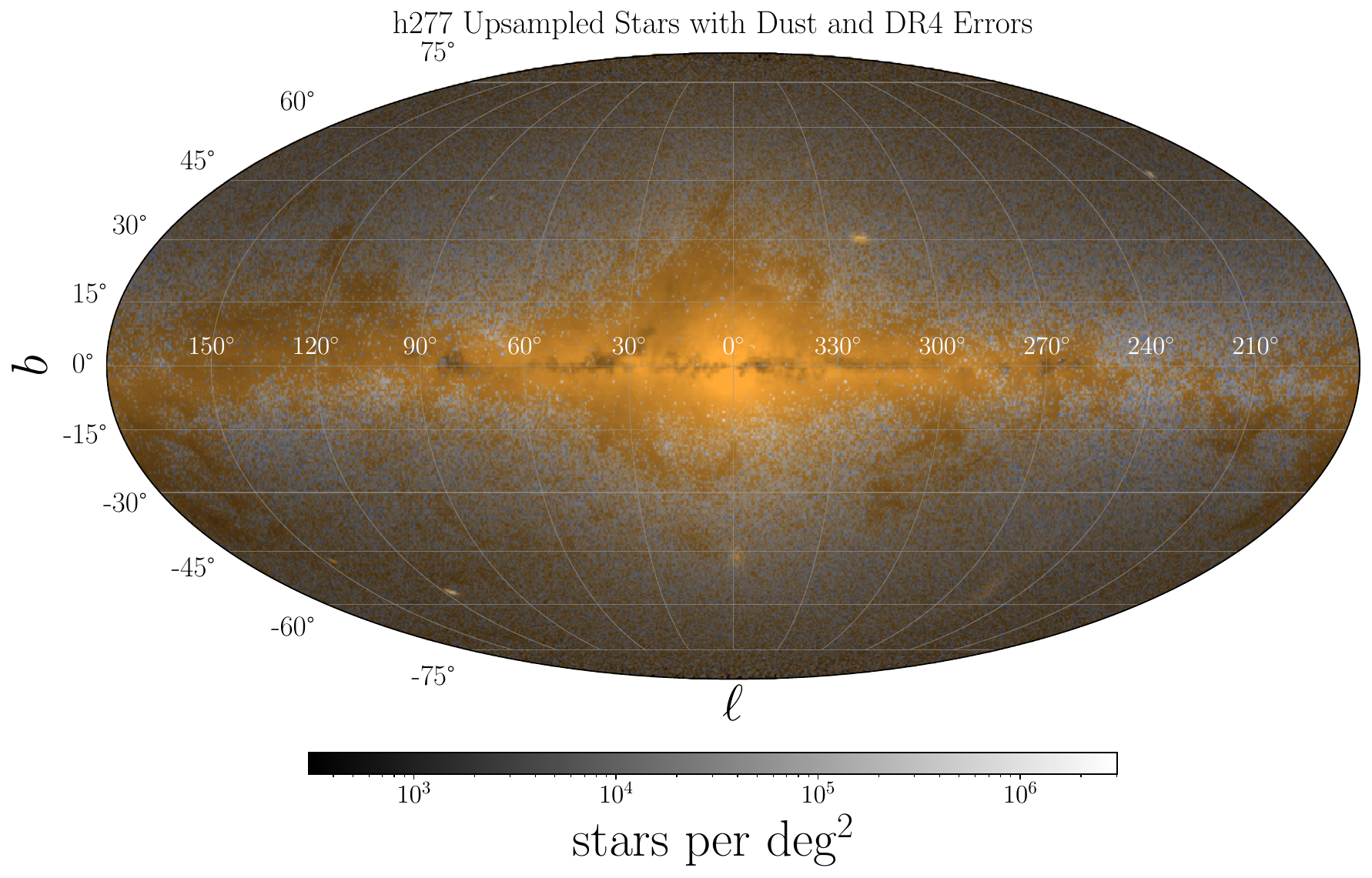}
    
    \includegraphics[width=0.46\textwidth]{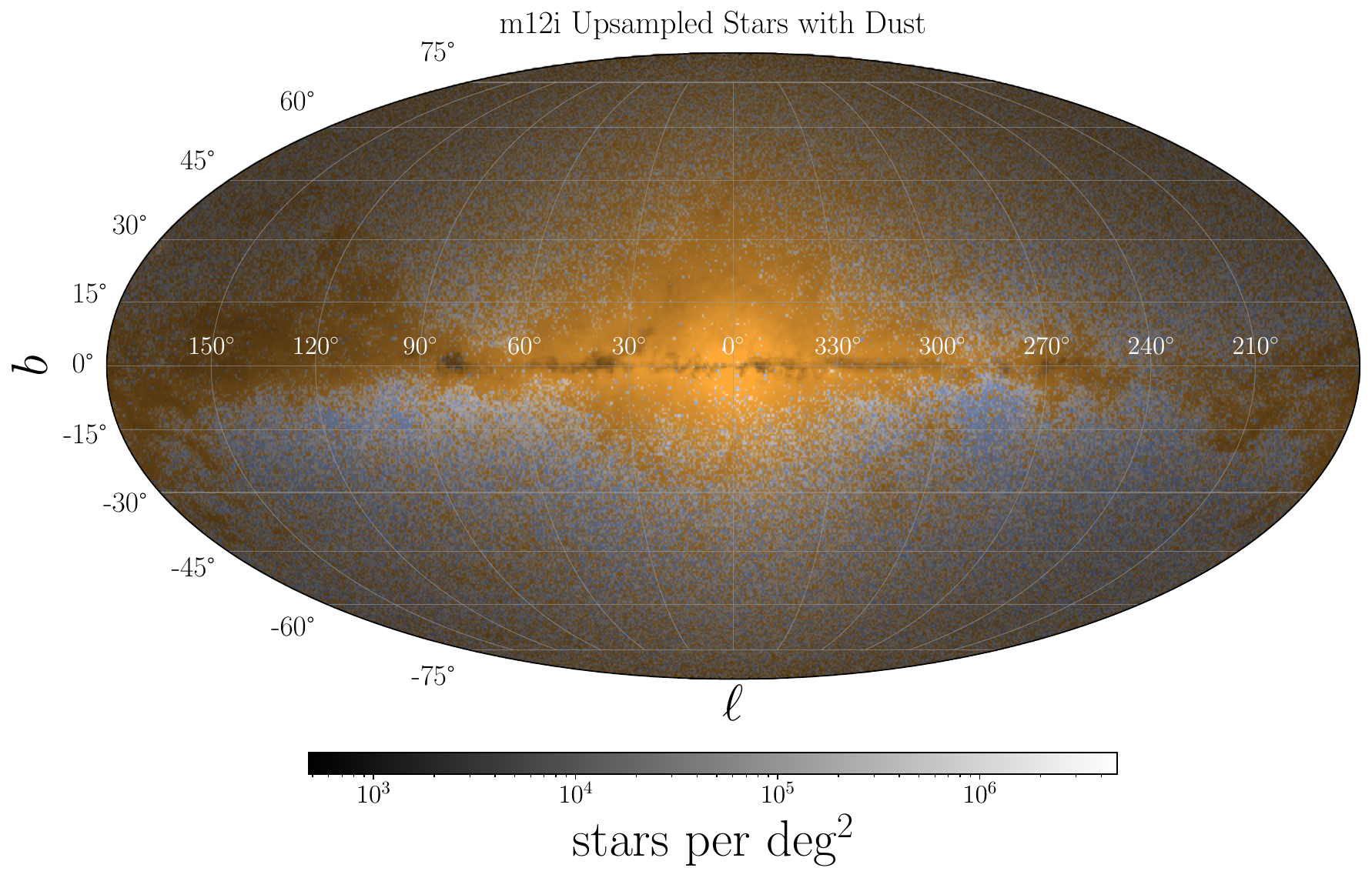}\includegraphics[width=0.46\textwidth]{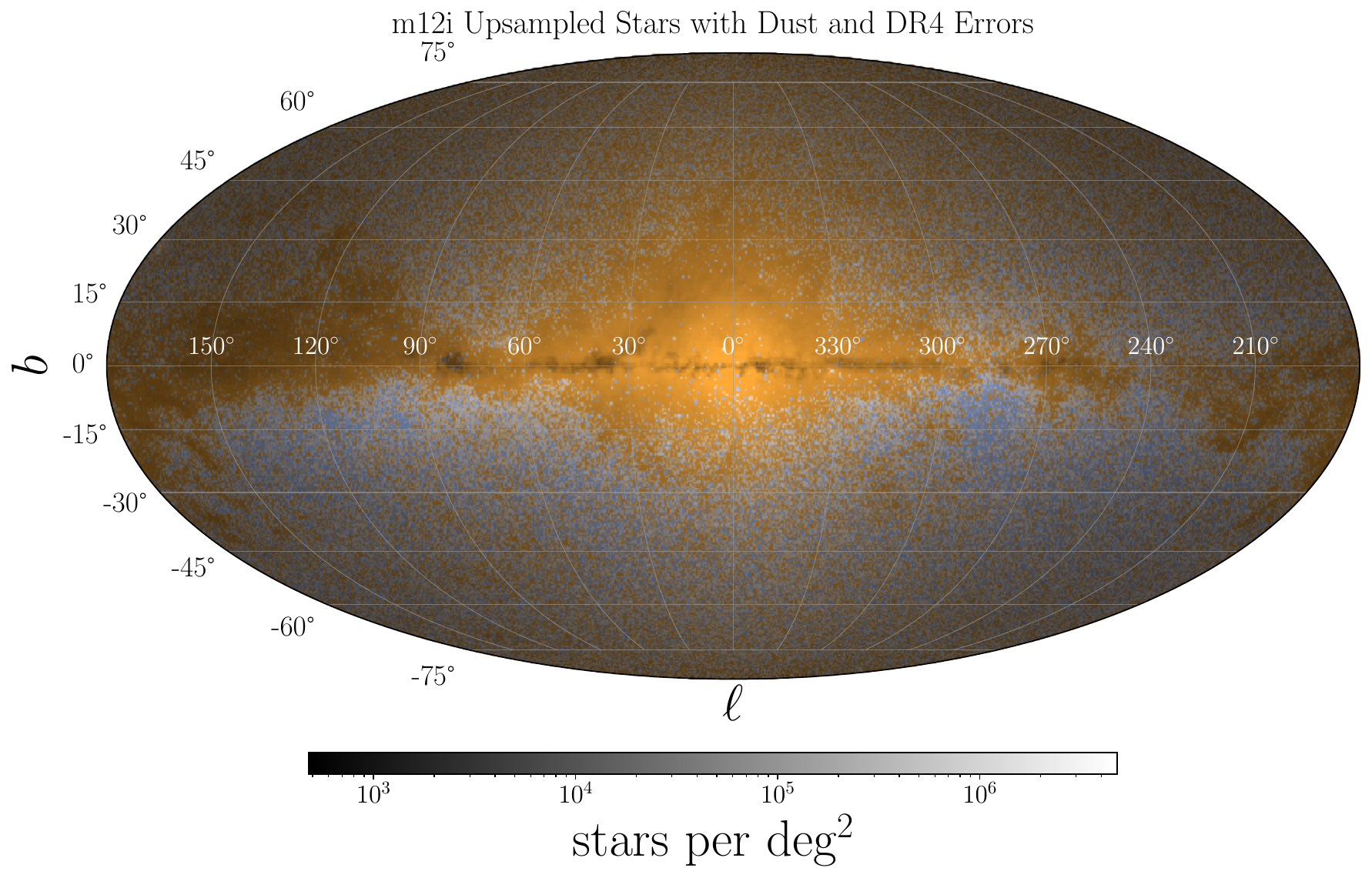}
\caption{All-sky distribution of stars per square degree in Galactic coordinates as seen from the mock observer for \texttt{h277} (top) and \texttt{m12i} (bottom). Upsampled stars after dust extinction are shown without/with measurement error in the left/right panels. Plot intensity and color scheme is as in Fig.~\ref{fig:nbody_mass_density}.
}\label{fig:dust_skymaps}
\end{figure*}

\begin{figure*}[tp]
\centering
    \includegraphics[width=0.95\textwidth]{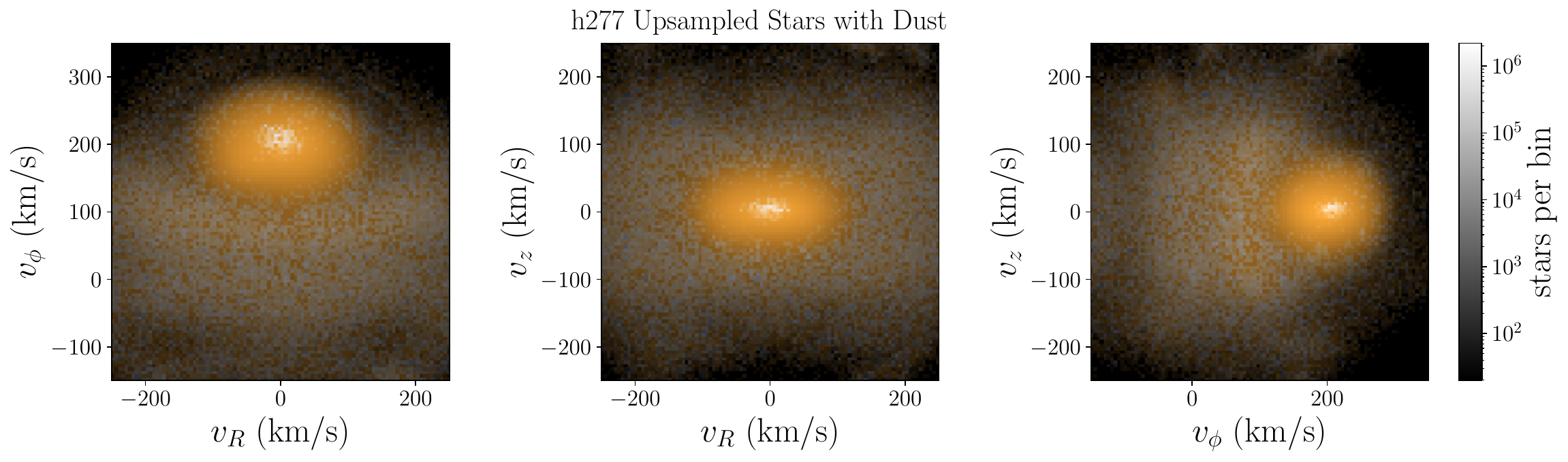}
    \includegraphics[width=0.95\textwidth]{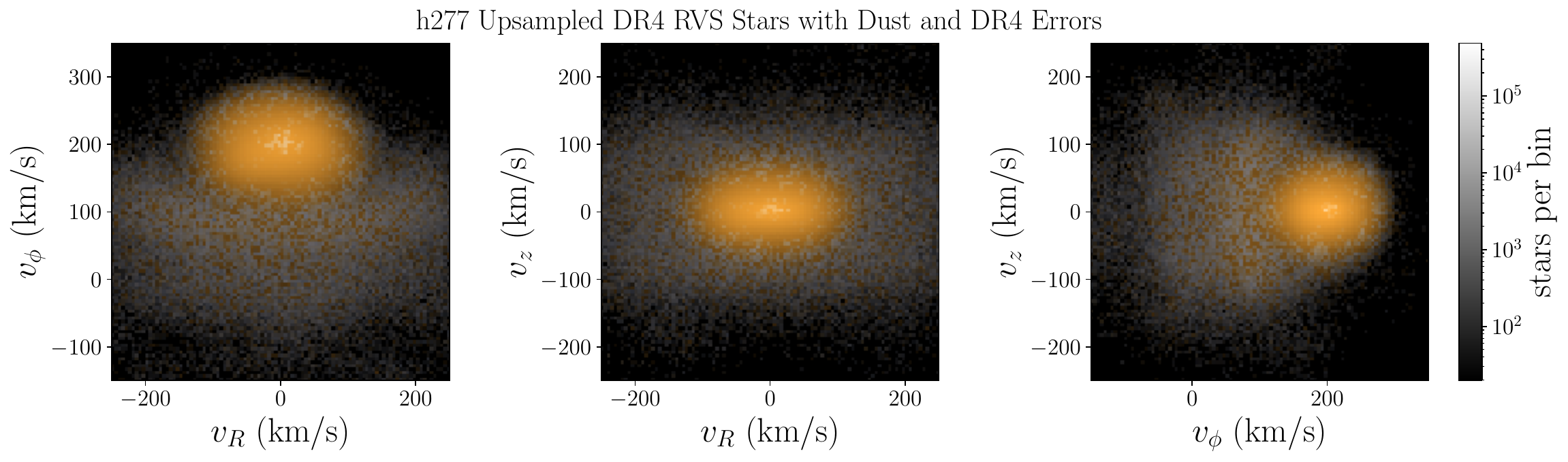}
    \includegraphics[width=0.95\textwidth]{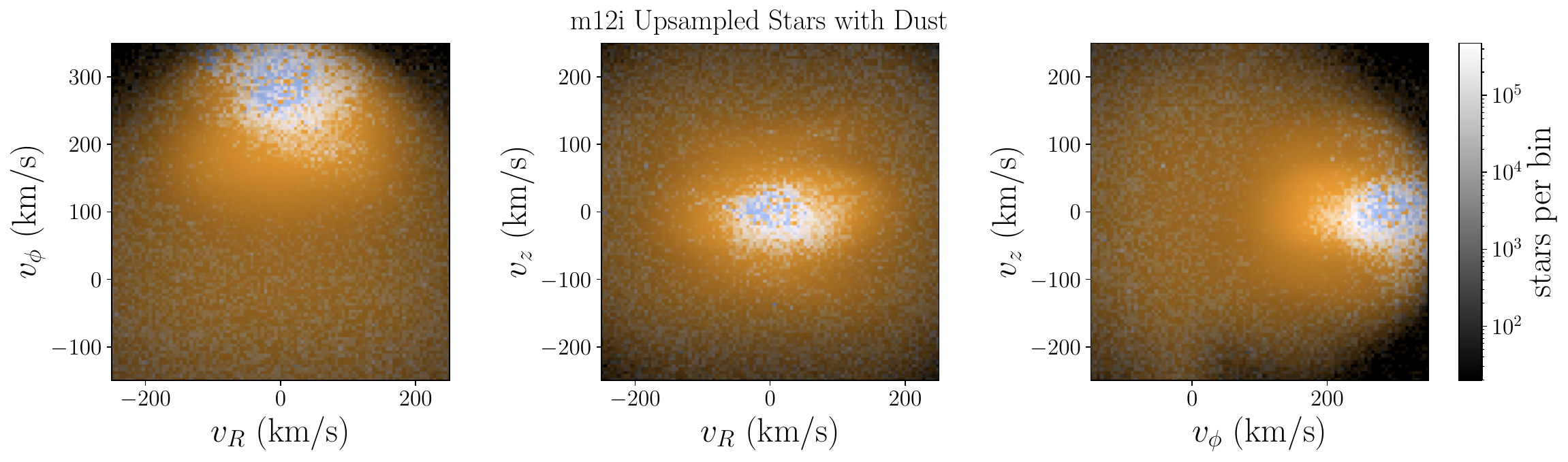}
    \includegraphics[width=0.95\textwidth]{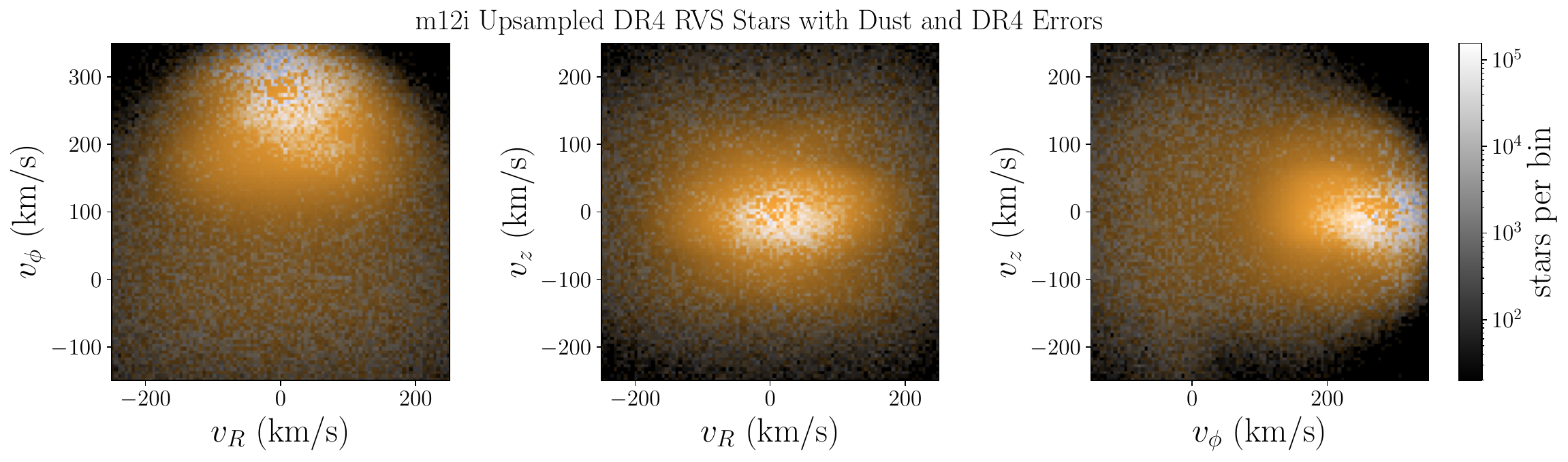}
\caption{Velocity distributions in Galactocentric cylindrical coordinates $v_R$, $v_\phi$, and $v_z$ for \texttt{h277} (top two rows) and \texttt{m12i} (bottom two rows). First and third rows are the velocity distributions of all visible upsampled stars within 2~kpc of the Solar observer after dust extinction. Second and fourth row are the velocity distributions of visible upsampled stars within 2~kpc with measured RVS radial velocities and $\varpi_{\rm obs} > 3\,\sigma_\varpi$, with both dust extinction and measurement errors. Plot intensity and color scheme is as in Fig.~\ref{fig:nbody_mass_density}.}\label{fig:dust_velocities}
\end{figure*}

\begin{figure*}[tp]
\centering    
    \includegraphics[width=0.46\textwidth]{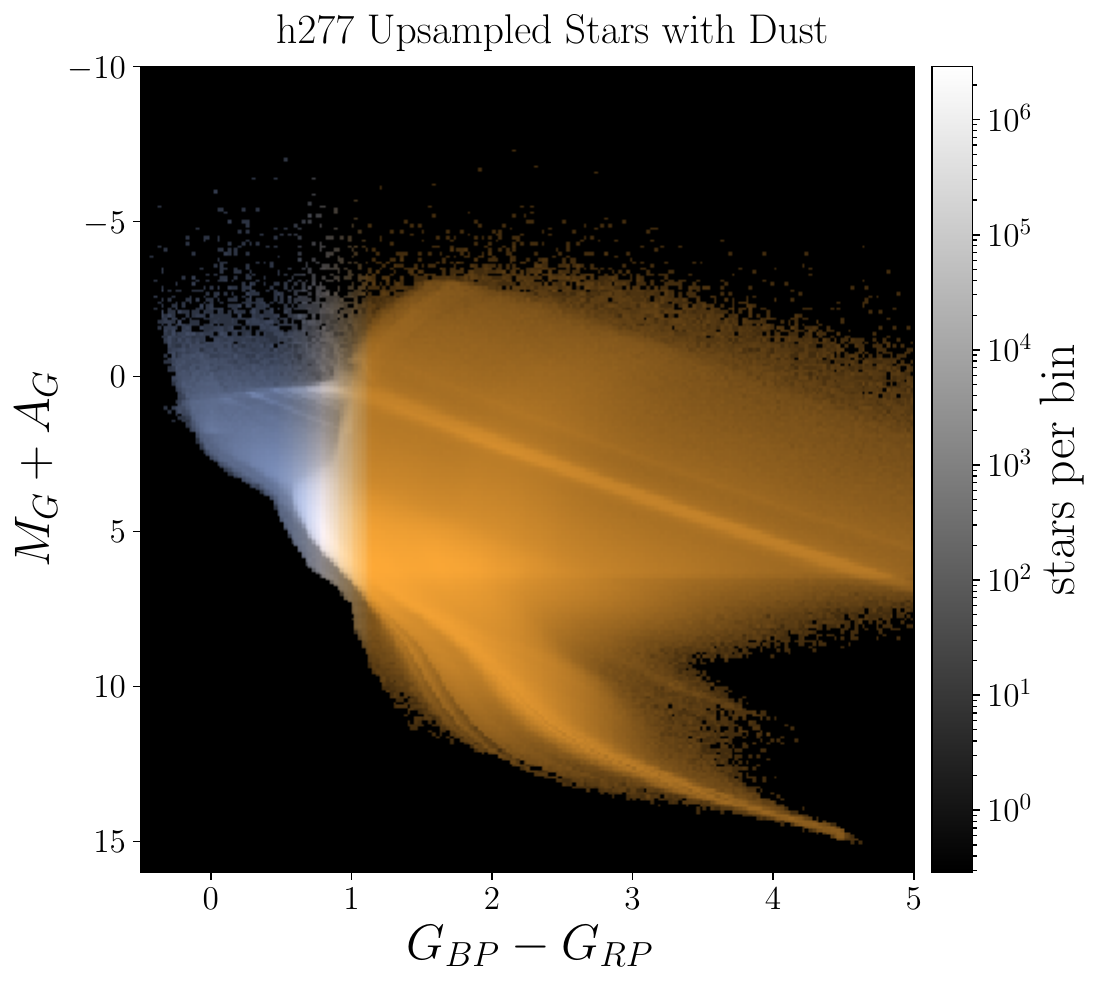}\includegraphics[width=0.46\textwidth]{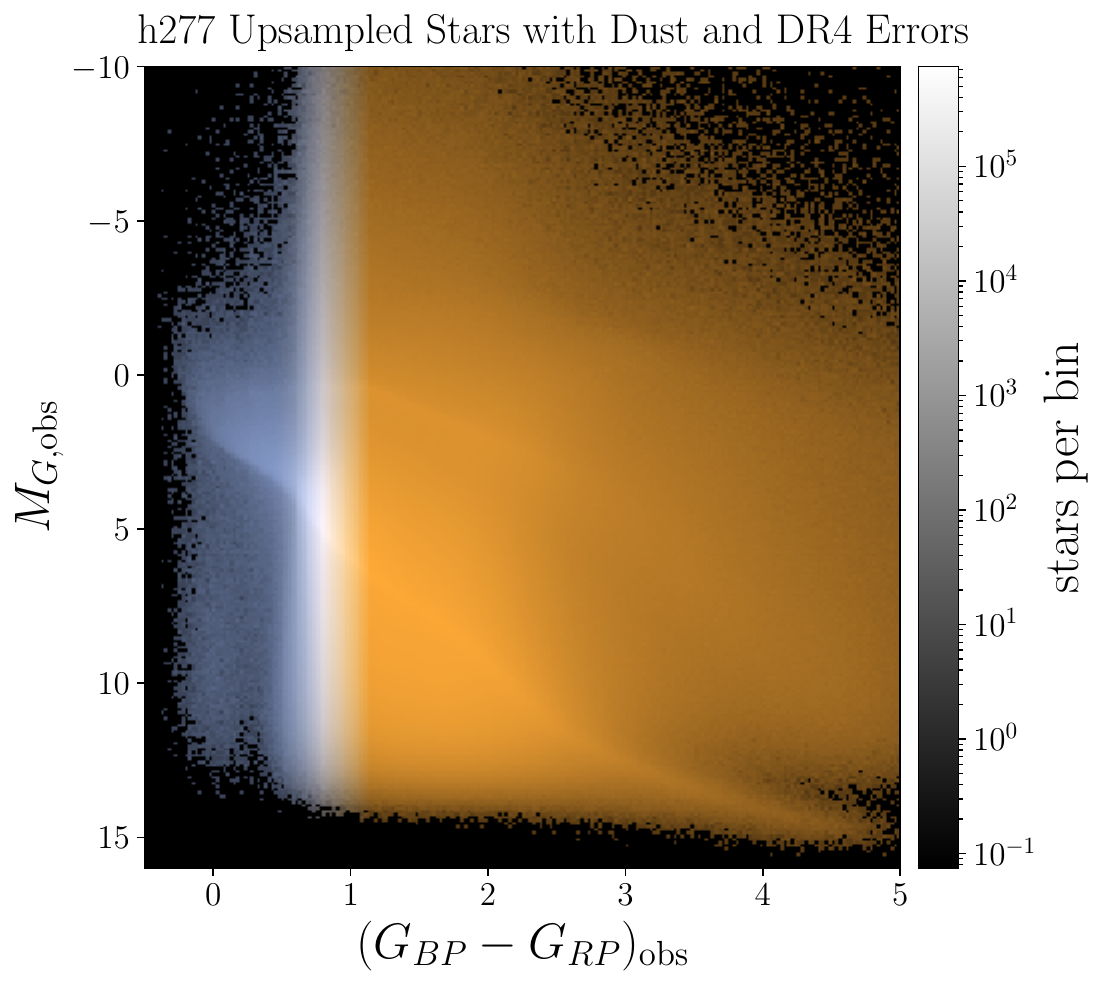}
    
    \includegraphics[width=0.46\textwidth]{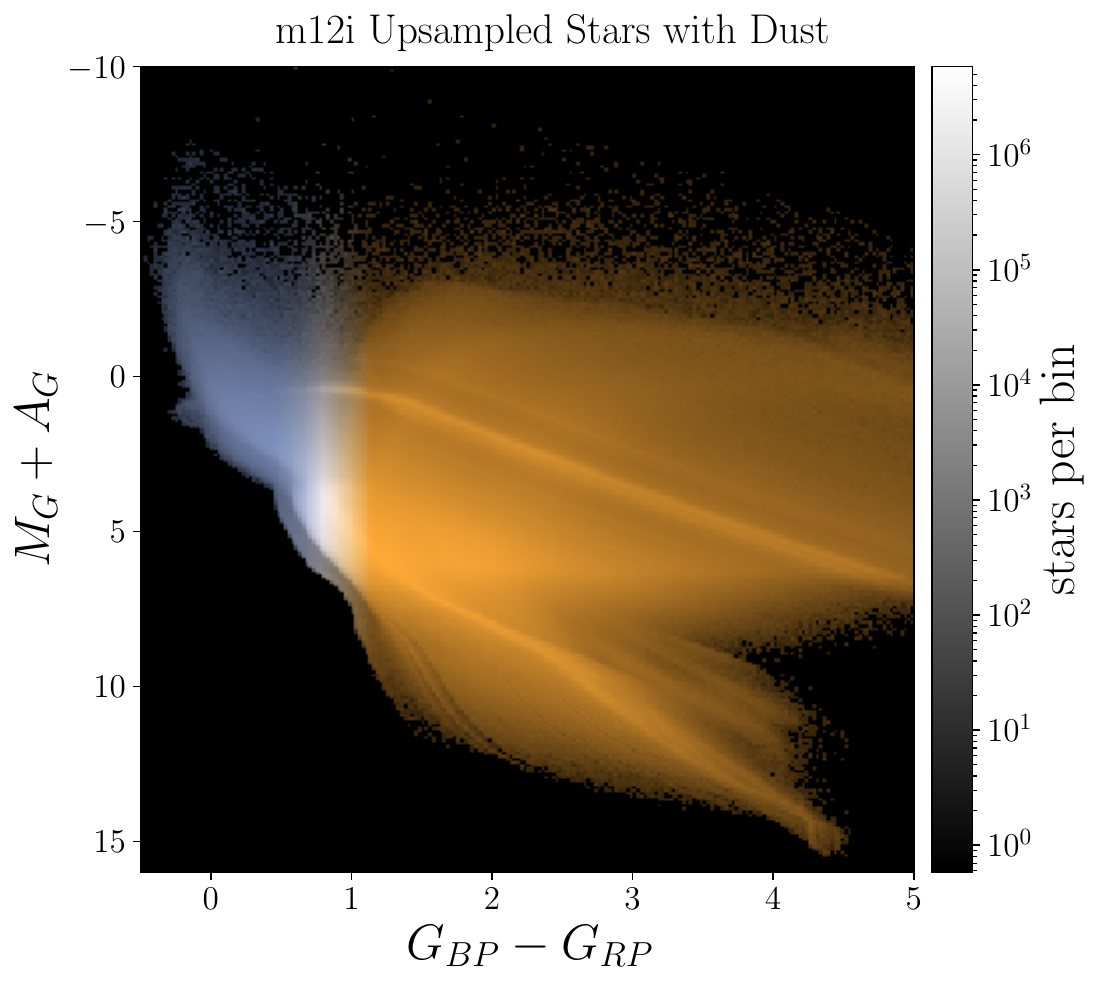}\includegraphics[width=0.46\textwidth]{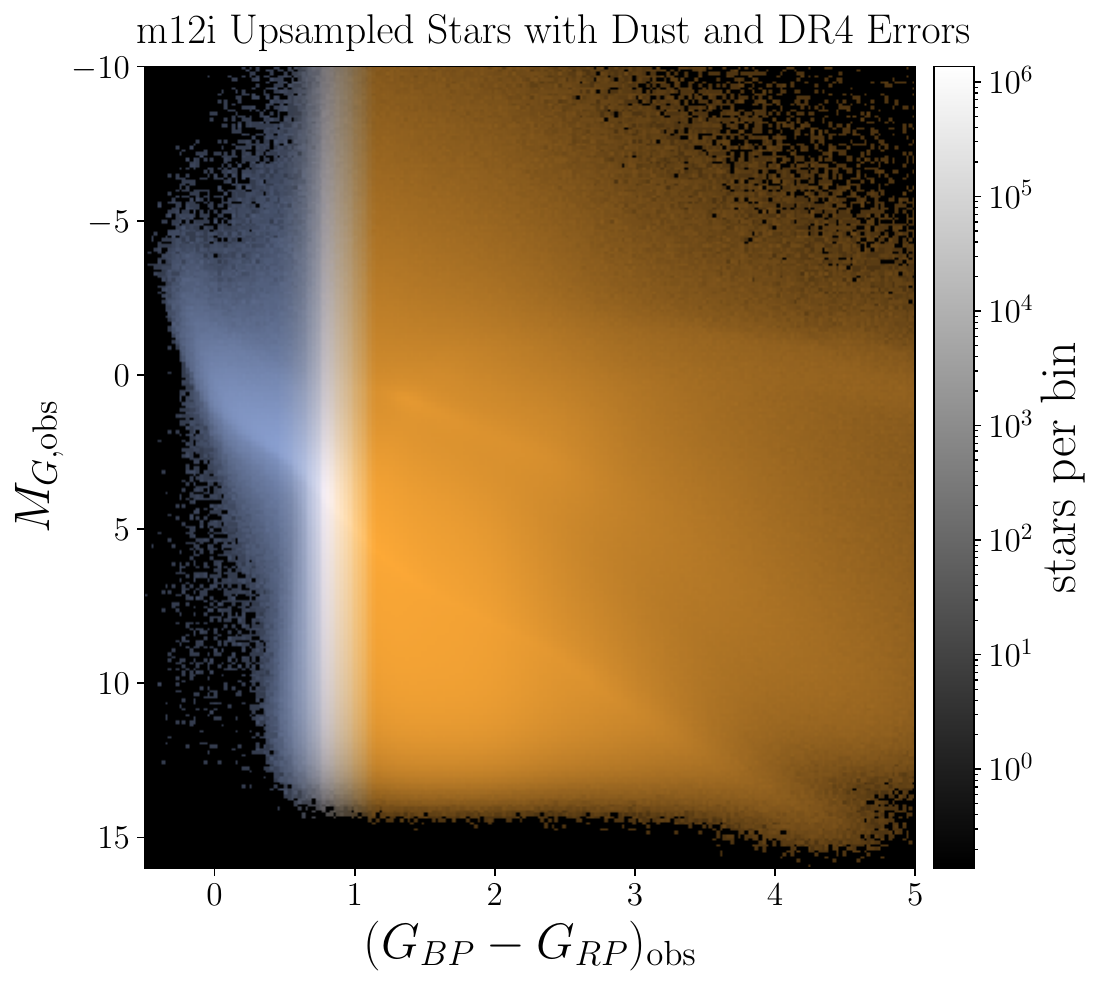}
    
\caption{Absolute magnitude $M_G$ vs.~$(G_{BP}-G_{RP})$ color-magnitude diagram for \texttt{h277} (top) and \texttt{m12i} (bottom). Left panels are the color-magnitude diagram after dust extinction and without measurement errors, right panels are upsampled stars with both dust extinction and measurement errors. Plot intensity and color scheme is as in Fig.~\ref{fig:nbody_mass_density}.
}\label{fig:dust_colormag}
\end{figure*}

\begin{figure*}[tp]
\centering    
    \includegraphics[width=0.46\textwidth]{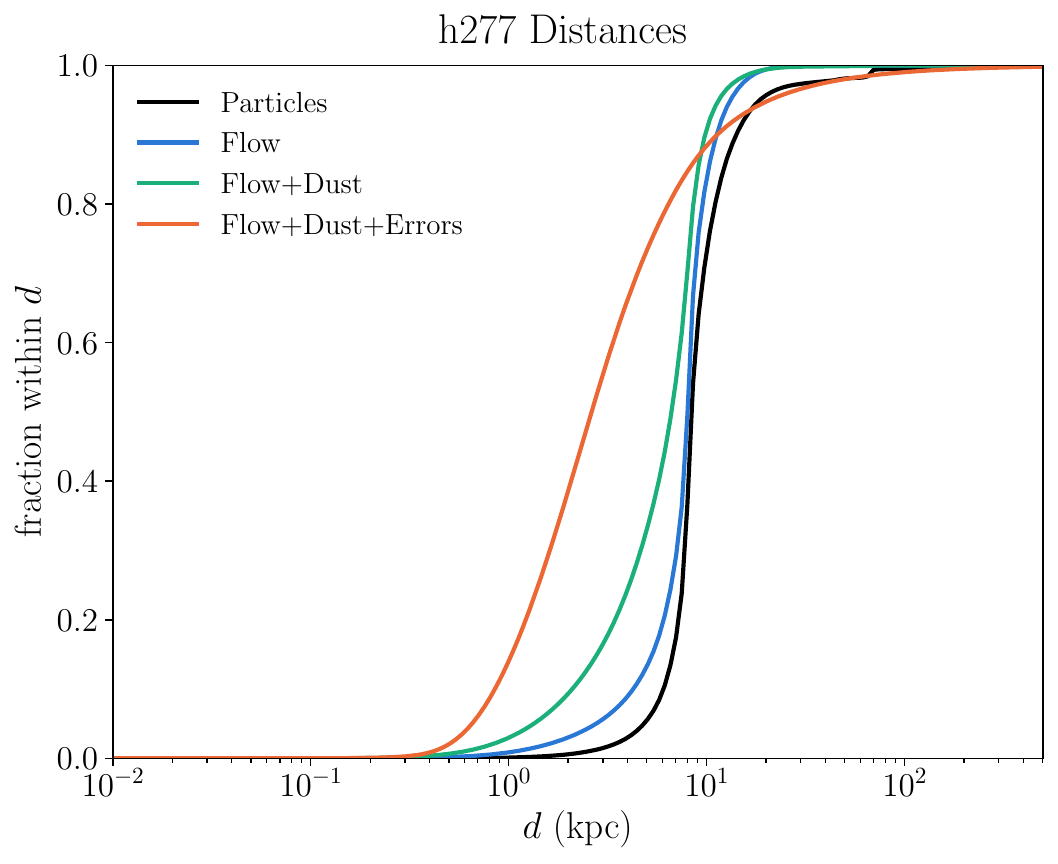}\includegraphics[width=0.46\textwidth]{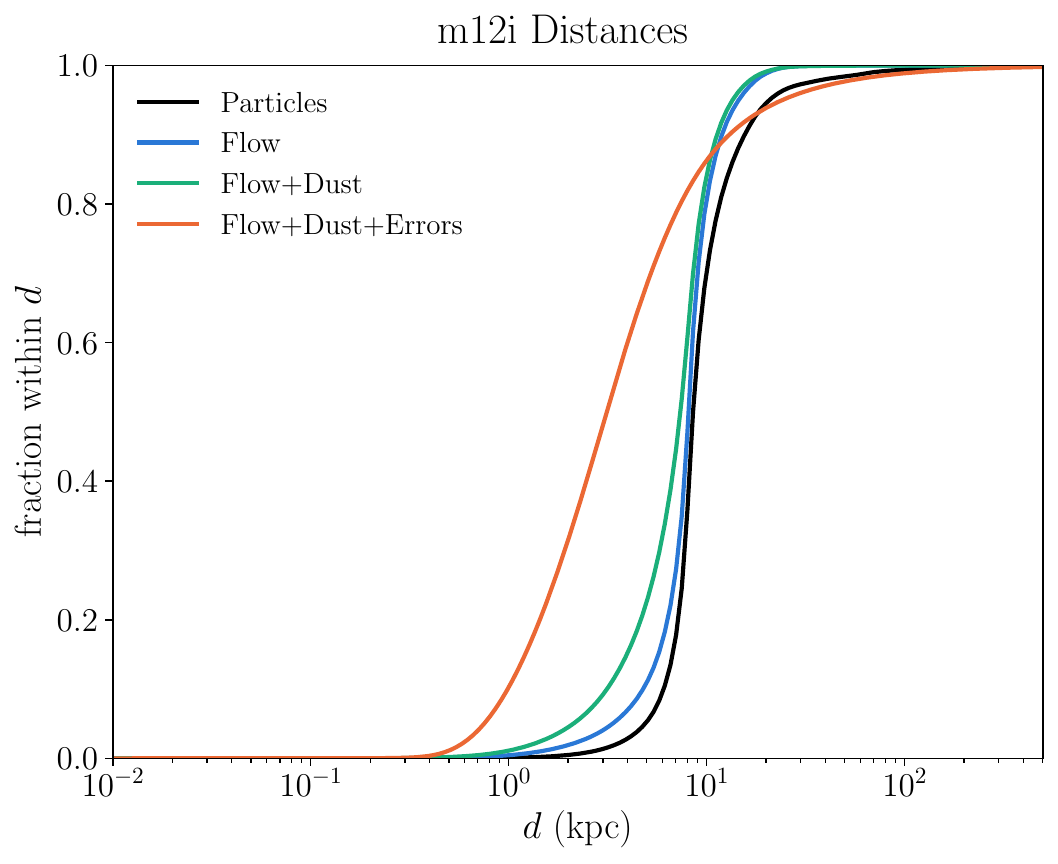}
    
\caption{Cumulative distributions of stellar heliocentric distances for \texttt{h277} (left) and \texttt{m12i} (right). The black curves correspond to the original stellar particles, while the blue, green, and orange curves correspond to the CFM-generated mock catalogs before accounting for dust extinction, after including dust extinction, and after further incorporating observational uncertainties, respectively. The gray dashed line marks the distance of the Galactic center.}\label{fig:distances}
\end{figure*}

Figs.~\ref{fig:dust_mass_density}--\ref{fig:dust_colormag} show the catalogs with dust in the same form as the dust-free catalogs in Figs.~\ref{fig:nbody_mass_density}--\ref{fig:nbody_colormag}, and Fig.~\ref{fig:distances} compares their distributions of heliocentric distance. Within 2~kpc of the observer, dust removes $13.6\%$ of the \texttt{h277} stars and changes the mean and the dispersion of each velocity component by less than 1~km/s.

\subsection{Measurement Errors}
\label{sec:errors}

The mock catalogs constructed thus far account for the effects of dust extinction but retain perfect knowledge of the stellar positions, velocities, and photometry. To model the uncertainties associated with these quantities, we adopt the end-of-release uncertainty models implemented in \textsc{PyGaia}~\citep{Brown_PyGaia}, using the projected performance of {\em Gaia} DR4 prior to release. Although we focus on DR4 in this work, the same procedure can be applied to generate mock catalogs corresponding to DR3 and DR5 from \textsc{PyGaia}, and other alternative error models.

For each upsampled star, we construct the vector of observables
\begin{equation}
    \mathbf{q} \equiv (\alpha,\delta,\varpi,\mu_{\alpha*},\mu_\delta,v_{\rm los},G,G_{\rm BP},G_{\rm RP}),
\end{equation}
where the astrometric and kinematic quantities are obtained from the heliocentric positions and velocities, and the apparent magnitudes include the effects of dust extinction described in Section~\ref{sec:dust}. We model the measurement uncertainties with a diagonal Gaussian smearing matrix, and its variances are determined by the corresponding DR4 uncertainty model evaluated at the true stellar observables. Both the true $q_\mathrm{truth}$ and observed quantities $q_\mathrm{obs}$, as well as their associated uncertainties, are retained in the catalogs, allowing alternative realizations of the measurement errors.

The astrometric uncertainties are modeled as sky-averaged functions of $G$. In particular, the projected DR4 parallax uncertainty is given by
\begin{equation}
\begin{split}
    \sigma_\varpi(G) &= 0.749\times \left( 40+800z+30z^2\right)^{1/2}~\mu{\rm as}, \\
    \zeta_\mathrm{error}&=\max\left[10^{0.4(13-15)},10^{0.4(G-15)}\right],
    \end{split}
    \label{eq:sigma_plx}
\end{equation}
which includes a $10\%$ science margin and assumes a 60-month astrometric baseline. The parallax uncertainty is approximately $10~\mu{\rm as}$ for $G\leq 13$ and increases to $0.11$~mas and $0.46$~mas at $G=18$ and $20$, respectively. The uncertainties in the remaining astrometric quantities are related to the parallax uncertainty by
\begin{equation}
  \begin{gathered}
    \sigma_{\alpha*} = 0.80\,\sigma_\varpi, \quad \sigma_\delta = 0.70\,\sigma_\varpi, \\
    \sigma_{\mu_{\alpha*}} = 0.58\,\sigma_\varpi\,{\rm yr}^{-1}, \quad \sigma_{\mu_\delta} = 0.50\,\sigma_\varpi\,{\rm yr}^{-1}.
    \end{gathered}
\end{equation}
Relative to DR3, these prescriptions correspond to reductions of approximately $25\%$ and $58\%$ in the parallax and proper-motion uncertainties, respectively. We neglect the dependence of the astrometric uncertainties on the {\em Gaia} scanning law, correlations between the astrometric parameters, and systematic uncertainties such as the parallax zero-point~\citep{2021A&A...649A...4L}.

For the photometric uncertainties, we adopt the DR3 magnitude-dependent uncertainty model implemented in \textsc{PyGaia}, evaluated at the expected numbers of observations for DR4. The uncertainty in $G$ increases from $0.2$~mmag at $G=15$ to $3.4$~mmag at $G=20$, while the uncertainties in $G_{\rm BP}$ and $G_{\rm RP}$ increase more rapidly toward fainter magnitudes. Outside the magnitude range over which the model is defined, we fix the bright-end uncertainties to their values at magnitude 4 and extrapolate the faint-end uncertainties to magnitude 23, beyond which they are held constant. We impose the magnitude selection $3\leq G_{\rm obs}\leq 21$ after applying the measurement errors. Given the relatively small uncertainties in $G$, this changes the total number of stars by less than $0.1\%$ relative to the selection on the true extinguished magnitudes, yielding $2.65\times10^9$ and $4.88\times10^9$ stars for \texttt{h277} and \texttt{m12i}, respectively.

Unlike the astrometric and photometric quantities, radial velocity measurements are available only for a subset of the stellar population. We determine the availability and uncertainty of $v_{\rm los}$ using the DR4 RVS model implemented in \textsc{PyGaia}, which depends on $G_{\rm RVS}$, $T_{\rm eff}$, and $\log g$. We assign radial velocity measurements to stars within the $(T_{\rm eff},\log g)$ grid of \citet{2023A&A...674A...5K} satisfying $G_{\rm RVS}\leq16$, with a more restrictive magnitude limit of $G_{\rm RVS}\leq12$ for stars with $T_{\rm eff}>7000$~K \citep{2023A&A...674A...7B}. For a dwarf with $T_{\rm eff}=5000$~K, the predicted radial velocity uncertainty increases from $0.2$~km/s at $G_{\rm RVS}=10$ to $17$~km/s at $G_{\rm RVS}=16$. Under this prescription, approximately $6\%$ of the stars in each mock catalog have radial velocity measurements, corresponding to $1.53\times10^8$ stars in \texttt{h277} and $2.99\times10^8$ stars in \texttt{m12i}. We do not incorporate measurement uncertainties in [Fe/H], [M/H], or stellar age in this work.

The observed stellar phase-space coordinates are then reconstructed from the perturbed observables according to
\begin{equation}
    (\mathbf{x}_{\rm obs},\mathbf{v}_{\rm obs}) = \mathcal{T}(\mathbf{q}_{\rm obs}), \qquad d_{\rm obs}=\frac{1}{\varpi_{\rm obs}},
    \label{eq:observed_phase_space}
\end{equation}
where $\mathcal{T}$ denotes the transformation to Galactocentric coordinates. Although the measurement errors in Eq.~(\ref{eq:sigma_plx}) are assumed to be independent and Gaussian, the resulting uncertainties in the reconstructed positions and velocities are neither. In particular, the parallax uncertainty propagates into both the inferred distance and the transverse velocity, introducing correlations between the reconstructed spatial and velocity coordinates. Furthermore, the nonlinear dependence of $d_{\rm obs}$ on $\varpi_{\rm obs}$ gives rise to increasingly asymmetric distance uncertainties as the fractional parallax uncertainty increases~\citep{2015PASP..127..994B}. We do not adopt a distance prior in this work and instead impose cuts on the measured parallaxes and their associated uncertainties where appropriate.

\section{Results} \label{sec:results}

Here we show the final {\it Gaia} DR4 mock catalogs after our full pipeline has been applied.

\begin{figure*}[tp]
\centering
    \includegraphics[width=\linewidth]{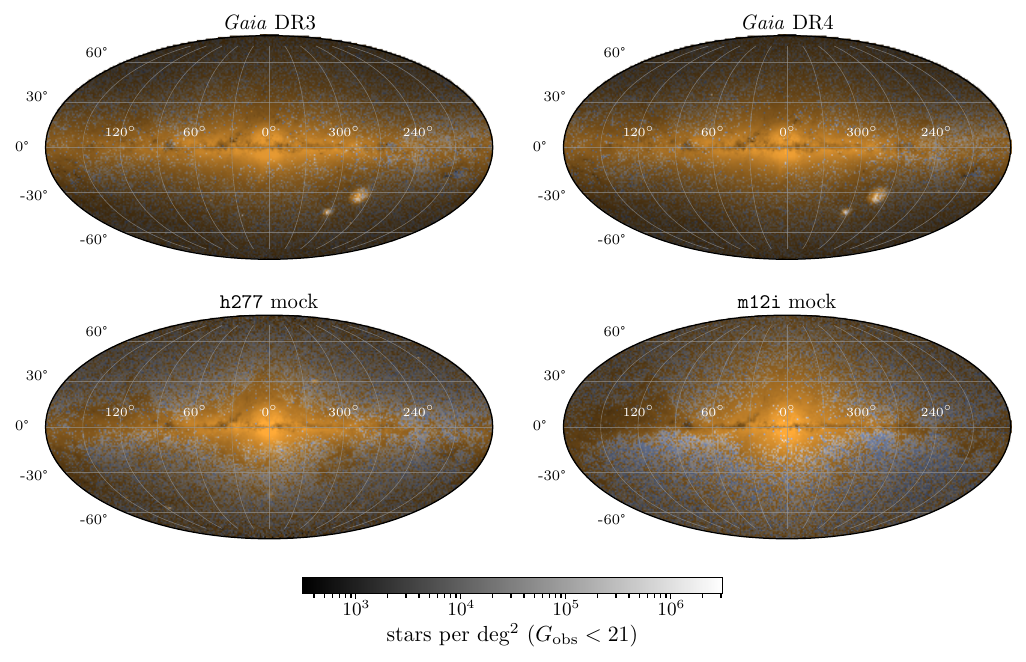}
\caption{All-sky star counts in Galactic coordinates, as seen from the mock observer, compared with {\em Gaia}. Top: {\em Gaia} DR3 (left) and DR4 (right) sources with $G<21$. Bottom: every star of the upsampled \texttt{h277} (left) and \texttt{m12i} (right) catalogs with dust extinction and DR4 measurement errors, $G_{\rm obs} < 21$, at its measured position and brightness. All panels share one logarithmic scale of stars per square degree; the hue is the integrated $G_{BP}-G_{RP}$ color of each pixel, as in Fig.~\ref{fig:nbody_mass_density}.
}\label{fig:sky_data}
\end{figure*}

The stellar distributions that would be observed by {\it Gaia} are shown in the right panels of Figs.~\ref{fig:dust_mass_density}--\ref{fig:dust_colormag}, next to the versions with dust but without measurement errors for ease of comparison. In the right panels of Fig.~\ref{fig:dust_mass_density}, the effects of parallax uncertainties are particularly apparent in the projected surface mass densities, where the stellar distributions are smeared along the lines of sight from the Solar observer. Only stars with $\varpi_{\rm obs}>0$ are included. In contrast, the angular uncertainties are sufficiently small that their effects on the all-sky distributions are negligible; Fig.~\ref{fig:sky_data} shows the all-sky distribution of the final catalogs, every star with $G_{\rm obs}<21$ at its measured position and brightness, alongside the {\em Gaia} DR3 and DR4 source counts on a common scale. The effect of parallax uncertainties is also apparent in the color--magnitude diagrams in the right panels of Fig.~\ref{fig:dust_colormag}, where the main sequence and giant branch are broadened by the uncertainties in the inferred absolute magnitudes.

In the second and fourth rows of Fig.~\ref{fig:dust_velocities}, we show the distributions of $(v_R,v_\phi,v_z)$ for stars with radial velocity measurements satisfying $\varpi_{\rm obs}>3\sigma_\varpi$ and $d_{\rm obs}<2$~kpc. In comparing with the dust-only distributions (first and third rows of Fig.~\ref{fig:dust_velocities}), it is important to distinguish between the effects of measurement errors and those of observational selection. In particular, the requirement of a radial velocity measurement preferentially selects intrinsically luminous and nearby stars, such that the velocity distributions of the selected populations need not coincide with those of the underlying stellar populations even in the absence of measurement errors. The distributions of the true and reconstructed heliocentric distances at the various stages of the mock catalog construction are compared in Fig.~\ref{fig:distances}.

\begin{figure*}[tph!]
\centering    
    \includegraphics[width=\linewidth]{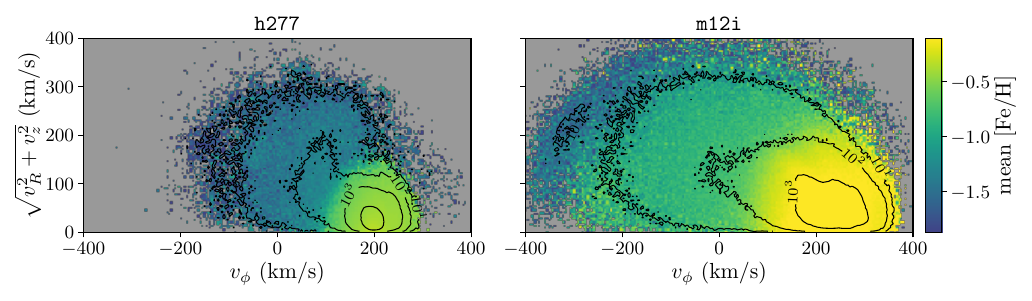}
\caption{Toomre diagrams of the solar volume for \texttt{h277} (left) and \texttt{m12i} (right): upsampled stars with dust extinction and DR4 errors that pass the quality cuts, have a DR4 radial velocity, and lie within $1/\varpi_{\rm obs} < 3$~kpc, with Galactocentric velocities computed from their measured 6D phase space. The color shows the mean [Fe/H] of the upsampled stars in each bin, taken directly from the catalog since no measurement error is applied to [Fe/H], and the black contours show the number of stars per bin, one contour per decade from 10 upward. Both galaxies share the same velocity ranges and color scale; gray marks bins without stars.}\label{fig:toomre}
\end{figure*}

Finally, in Fig.~\ref{fig:toomre}, we show the Toomre diagrams for the two mock catalogs, following the analysis of the {\em Gaia} DR2 stellar population in \citet{2018A&A...616A..10G}. As in that analysis, we impose the quality cuts
\begin{equation}
    \frac{\sigma_\varpi}{\varpi_{\rm obs}}<0.1, \qquad \varpi_{\rm obs}>0,
\end{equation}
\begin{equation}
    \sigma_G<0.022~{\rm mag}, \qquad \sigma_{BP},\sigma_{RP}<0.054~{\rm mag},
\end{equation}
and
\begin{equation}
    E(B-V)=\frac{A_0}{3.1}<0.015,
\end{equation}
where the extinction cut is applied using the true extinction of each star. These cuts yield $6.7\times10^6$ and $5.6\times10^6$ stars in \texttt{h277} and \texttt{m12i}, respectively, of which $3.9\times10^6$ and $4.2\times10^6$ have radial velocity measurements and satisfy $d_{\rm obs}<3$~kpc. Despite the differences between the two simulated galaxies, both catalogs exhibit the separation between a kinematically cold, metal-rich disk population and a kinematically hot, metal-poor halo population. The persistence of this structure after the inclusion of observational effects is particularly relevant for studies that rely on kinematic and chemical selections to identify stellar tracers of the dark matter distribution. These distributions can be compared against the measured Milky Way distribution \citep{2018A&A...616A..10G,2018Natur.563...85H}; \texttt{m12i} for example is notably more prograde and hotter.

We emphasize that the measurement model adopted here is intended to capture the leading statistical uncertainties expected for DR4 rather than to reproduce the full {\em Gaia} selection function and astrometric solution. In particular, we do not account for crowding-induced incompleteness, spatial variations in the measurement uncertainties, or systematic uncertainties in the astrometric observables. The absence of crowding-induced incompleteness may contribute to the larger number of stars in our mock catalogs relative to DR3, particularly toward the inner Galaxy~\citep{2021A&A...649A...5F}. Since the DR4 uncertainty models are based on projected rather than measured performance, the measurement errors can be updated once the corresponding observational data become available.

\section{Conclusions} \label{sec:conclusions}
We introduce two algorithms -- \textsc{GalaxyFlow2.0} and \textsc{StarBrush} -- which together create a pipeline to turn hydrodynamical $N$-body simulations of Milky Way-like galaxies into realistic {\it Gaia} mock catalogs. 
\textsc{GalaxyFlow2.0} uses a CFM model to learn the joint distribution of star particles from the cosmological simulation in a nine-dimensional space: six phase space coordinates, age, and two metallicities. The trained CFM model is used to upsample the star particles into stars following the same distribution. Then the standalone \textsc{StarBrush} package takes these idealized stars and uses standard astrophysics (initial mass functions, isochrones, dust maps, \dots) to paint on realistic photometry as would be observed by {\it Gaia}, including the effect of dust and measurement error. Included with \textsc{GalaxyFlow2.0} is also a custom ML-based rejection sampling method that makes creating a {\em Gaia} mock catalog more computationally affordable. A full upsampling of all stars in a galaxy is also possible given sufficient GPU hours and data storage.

We demonstrate this pipeline on two galaxies: $N$-Body Shop's \texttt{h277} and FIRE's \texttt{m12i}, creating synthetic surveys that mimic {\em Gaia} DR4. We show that the stars in these synthetic surveys reproduce the star particles of the underlying simulations to  a high degree of fidelity, reflecting the dynamics and evolutionary history of the simulation itself, and without any residual clumpiness or other artifacts in phase space coming from the discreteness of the underlying star particles.
Our upsampling has limitations: there are no binaries, the dust is taken from the Milky Way, nearest-node isochrone painting results in striping in color-magnitude space, the observational impact of crowding or scanning law is not modeled, and the errors are uncorrelated. We add dust extinction to the upsampled stars, using dust maps of the Milky Way galaxy rather than from the simulations themselves. These dust maps are smoothed to remove the hard edges from pixels. After dust extinction is applied to each star, we then add realistic measurement errors based on the {\em Gaia} DR4 projections. Our errors are uncorrelated, and we do not include crowding or scanning effects. 

The pipeline for the flow training, upsampling of stars including visibility selection, dust smoothing, and error calculations is available on GitHub. It can be applied to other simulated galaxies to create further smooth synthetic star populations and realistic observational effects. The simulated datasets can be used to test measurements of Galaxy dynamics and searches for anomalous structures within the Milky Way in a system where the ground truth is known. 

\section{Data availability} \label{sec:availability}

The \texttt{h277} galaxy is provided by $N$-Body Shop at https://nbody.shop/data.html, and \texttt{m12i} is taken from the FIRE-2 public data release \citep{Wetzel:2022man}. The upsampled {\em Gaia} mock datasets produced in this work
are hosted at \href{https://eputney.io/dr4mocks/}{https://eputney.io/dr4mocks/} through Rutgers Box.
This mock dataset release consists of several sets of Apache Parquet files, each of which consist of $1000+$ individual chunks that represent an unbiased random subsample of their respective complete catalog.
This webpage includes a brief interactive notebook tutorial for interfacing with all three mock datasets, as well as a simple helper script `dr4mocks.py` that automates the streaming process from Box.
Alternatively, one can use \href{https://eputney.io/dr4mocks/}{manifest.json} to navigate and download the dataset manually, although this is not the recommended path, as Box limits the connection time for these links to 15 minutes.

We currently distribute two datasets per mock galaxy.
First, is the distribution of stars before application of dust extinction and observational errors.
This represents the ``idealized" view of the galaxy by \emph{Gaia}.
We refer to this as the \texttt{nodust} dataset in Table~\ref{tab:views}.
Second, is the distribution of stars after dust extinction and \emph{Gaia} observational errors. We also provide ``truth" level values for the stars after dust, but before errors.
We refer to these as the \texttt{dr4} datasets in Table~\ref{tab:views}.

In Table~\ref{tab:columns}, we document the columns provided for each dataset. The \texttt{nodust} and \texttt{dr4} views provide truth-level 6D astrometry, photometry, spectroscopic magnitudes, and stellar properties. Both \texttt{nodust} and \texttt{dr4} provide extinctions, although \texttt{nodust} does not apply them to the provided photometric magnitudes. \texttt{dr4} additionally provides the error-smeared 6D astrometry and photometry.

\begin{table*}
  \centering
  \begin{tabular}{lllrrr}
  \hline
  View & Contents & Selection & \texttt{h277} & \texttt{m12i} & \texttt{Gaia} \\
  \hline
  \texttt{nodust} & true values & $3 \le G_0 \le 21$ & 9,388,505,259 & 13,030,586,946 & \textit{N/A} \\
  \texttt{dr4} & dust, DR4 errors, and true values & $3 \le G_\mathrm{obs} \le
  21$ & 2,646,148,890 & 4,884,273,656 & 1,833,716,835 \\
  \quad with radial velocity & & \texttt{has\_rv} & 152,892,663 & 298,749,872 & 84,325,712
  \\
  \hline
  Chunks & & & 1284 & 3294 \\
  \hline
  \end{tabular}
  \caption{Catalog views.
  Each chunk of each view is one file,
  \texttt{observed\_none\_none\_NNNNN.parquet} (\texttt{nodust}) or
  \texttt{observed\_wang25\_adaptive\_dr4\_NNNNN.parquet} (\texttt{dr4}); the
  helper exposes them as the SQL views \texttt{<galaxy>\_nodust} and
  \texttt{<galaxy>\_dr4}.
  $G_0$ is the dust-free and $G_\mathrm{obs}$ the measured magnitude. For comparison, we provide the relevant comparison statistics from \emph{Gaia} DR4 \citep{gaiacollaboration2026gaiadatarelease4}.}
  \label{tab:views}
\end{table*}

\begin{table*}
  \centering
  \begin{tabular}{llp{0.48\textwidth}cc}
  \hline
  Column & Unit & Description & \texttt{nodust} & \texttt{dr4} \\
  \hline
  \texttt{A0}, \texttt{A\_G}, \texttt{A\_BP}, \texttt{A\_RP} & mag &
  extinction at 541.4~nm and in the three {\em Gaia} bands; zero in
  \texttt{nodust} & $\checkmark$ & $\checkmark$ \\
  \texttt{beyond\_max\_d} & & star beyond the dust map's distance range
  (Combined19 used) & & $\checkmark$ \\
  \texttt{dist} & kpc & true heliocentric distance & $\checkmark$ &
  $\checkmark$ \\
  \texttt{ebv\_sigma} & mag & dust-map scatter in $E(440{-}550)$ at the star &
  & $\checkmark$ \\
  \texttt{g\_rvs} & mag & true $G_\mathrm{RVS}$ from $G$ and $G_{RP}$
  {\citep{2023A&A...674A...6S}} & $\checkmark$ & $\checkmark$ \\
  \texttt{has\_rv} & & DR4 radial velocity available & & $\checkmark$ \\
  \texttt{index} & & star identifier within its chunk; with the chunk number,
  joins the two views & $\checkmark$ & $\checkmark$ \\
  \texttt{l}, \texttt{b} & deg & true Galactic coordinates & $\checkmark$ &
  $\checkmark$ \\
  \texttt{logg} & & $\log_{10}(g/\mathrm{cm\,s^{-2}})$ & $\checkmark$ &
  $\checkmark$ \\
  \texttt{logTe} & & $\log_{10}(T_\mathrm{eff}/\mathrm{K})$ & $\checkmark$ &
  $\checkmark$ \\
  \texttt{mass} & $M_\odot$ & initial stellar mass, drawn from the IMF &
  $\checkmark$ & $\checkmark$ \\
  \texttt{parallax} & mas & true parallax, $\varpi = 1/d$ & $\checkmark$ &
  $\checkmark$ \\
  \texttt{parallax\_obs} & mas & measured parallax & & $\checkmark$ \\
  \texttt{parallax\_error} & mas & parallax uncertainty & & $\checkmark$ \\
  \texttt{phot\_\{g,bp,rp\}\_mean\_mag} & mag & true $G$, $G_{BP}$, $G_{RP}$:
  dust-free in \texttt{nodust}, extinguished in \texttt{dr4} & $\checkmark$ &
  $\checkmark$ \\
  \texttt{phot\_\{g,bp,rp\}\_mean\_mag\_obs} & mag & measured $G$, $G_{BP}$,
  $G_{RP}$ & & $\checkmark$ \\
  \texttt{phot\_\{g,bp,rp\}\_mean\_mag\_error} & mag & uncertainties in $G$,
  $G_{BP}$, $G_{RP}$ & & $\checkmark$ \\
  \texttt{pmra}, \texttt{pmdec} & mas\,yr$^{-1}$ & true proper motion,
  $\mu_{\alpha*} = \mu_\alpha\cos\delta$ and $\mu_\delta$ & $\checkmark$ &
  $\checkmark$ \\
  \texttt{pmra\_obs}, \texttt{pmdec\_obs} & mas\,yr$^{-1}$ & measured proper
  motion & & $\checkmark$ \\
  \texttt{pmra\_error}, \texttt{pmdec\_error} & mas\,yr$^{-1}$ & proper-motion
  uncertainties & & $\checkmark$ \\
  \texttt{ra}, \texttt{dec} & deg & true ICRS position & $\checkmark$ &
  $\checkmark$ \\
  \texttt{ra\_obs}, \texttt{dec\_obs} & deg & measured position & &
  $\checkmark$ \\
  \texttt{ra\_error}, \texttt{dec\_error} & mas & position uncertainties;
  \texttt{ra\_error} in $\alpha*$ & & $\checkmark$ \\
  \texttt{radial\_velocity} & km\,s$^{-1}$ & true line-of-sight velocity &
  $\checkmark$ & $\checkmark$ \\
  \texttt{radial\_velocity\_obs} & km\,s$^{-1}$ & measured line-of-sight
  velocity; NaN unless \texttt{has\_rv} & & $\checkmark$ \\
  \texttt{radial\_velocity\_error} & km\,s$^{-1}$ & line-of-sight velocity
  uncertainty; NaN unless \texttt{has\_rv} & & $\checkmark$ \\
  \texttt{weight} & & stars per row, constant: 1.00003 (\texttt{h277}), 1
  (\texttt{m12i}) & $\checkmark$ & $\checkmark$ \\
  \hline
  \end{tabular}
  \caption{Columns of the Parquet files, and the views that contain them.
  Floats are 32-bit except \texttt{ra}, \texttt{dec}, \texttt{ra\_obs} and \texttt{dec\_obs} (64-bit).
  \texttt{has\_rv} is only explicitly labeled in \texttt{dr4} using the prerelease DR4 error model.
  \texttt{weight} is constant and is close to $1$ in \texttt{h277}, and is equal to $1$ in \texttt{m12i}.
  The chunk number is not stored; the helper adds it as \texttt{chunk}.}
  \label{tab:columns}
\end{table*}

We release all of the \texttt{h277} and \texttt{m12i} mock catalogs under the Creative Commons Attributions 4.0 (CC BY 4.0) license, and request that users cite this paper. These mock catalogs are derived from the \texttt{h277} and \texttt{m12i} simulation outputs of the $N$-Body Shop (\url{https://nbody.shop/data.html}) and FIRE (\url{https://fire.northwestern.edu/}) collaborations. Users of the mock catalogs should also cite the original simulation papers: \citep{2012ApJ...761...71Z,2012ApJ...758L..23L,Wetzel:2022man,2015MNRAS.450...53H,2018MNRAS.480..800H,2016ApJ...827L..23W}. The code used to train the flows, sample and paint the stars, and apply dust extinction and measurement errors will be made available.

 \section*{Acknowledgments}

This work made use of PyGaia \url{https://github.com/agabrown/PyGaia}, developed by Anthony Brown and contributors. We thank the Gaia Project Scientist Support Team and the Gaia Data Processing and Analysis Consortium (DPAC) for their publicly available data and analysis tools. We thank Agni Purani for a valuable discussion. 

The \textsc{ClearPotential} collaboration is supported by the DOE under Award Number DE-SC0010008. SPS acknowledges support from the Alexander von Humboldt foundation as a Feodor Lynen Fellow. This research used resources of the National Energy Research
Scientific Computing Center, a DOE Office of Science User Facility
supported by the Office of Science of the U.S. Department of Energy
under Contract No. DE-AC02-05CH11231 using NERSC award
HEP-ERCAP0036658.
The work of SHL was also supported by IBS under the project codes, IBS-R018\_ys-2026-a00 and IBS-R018-D1.
This research was supported in part by grant NSF PHY-2309135 to the Kavli Institute for Theoretical Physics (KITP).

The authors acknowledge the Office of Advanced Research Computing (OARC) at Rutgers, The State University of New Jersey for providing access to the Amarel cluster and associated research computing resources that have contributed to the results reported here. (URL: \url{https://it.rutgers.edu/research-computing})

The code used in this work was created with assistance of Anthropic's Claude LLM. The paper text was not generated using LLMs.

\section*{Contribution Statements}

AMB contributed to the isochrone and stellar evolution methodology and the hydrodynamical simulation resources. 
MRB was responsible for simulation upsampling, wrote the code for the visibility function, and the first draft.
SCTH was responsible for simulation preprocessing; isochrones, measurement errors, and the pipeline in \textsc{StarBrush}, and contributed to the writing.
HL contributed to upsampling, dust extinction calculations, and writing. 
SHL developed an early prototype of \textsc{GalaxyFlow2.0}.
SPS developed the machine learning pipeline of \textsc{GalaxyFlow2.0} and contributed to upsampling and writing.
YP contributed to upsampling and writing.
RWP contributed to technical discussions, and reviewed the manuscript.  
GP reviewed the manuscript.
EP gave technical and conceptual advice, contributed to \textsc{StarBrush}, draft editing, and handled public dataset curation and hosting.
CR contributed to the isochrone and stellar evolution methodology.
DS conceived and initiated the project, supervised the research, gave technical and conceptual advice, and contributed to the writing of the manuscript.

\bibliography{reference}
\end{document}